\documentclass[a4paper,11pt]{article}
\pdfoutput=1
\usepackage{jheppub}

\usepackage{amssymb,amsmath,amsfonts}
\usepackage[normalem]{ulem}
\usepackage[utf8x]{inputenc}
\usepackage{slashed}
\usepackage{graphicx}
\usepackage{tabularx}
\usepackage{here}
\usepackage{color}
\usepackage{csquotes} 
\usepackage{comment}
\usepackage{mathrsfs}
\usepackage{float}
\usepackage{ascmac}
\usepackage{multirow}
\usepackage{longtable}
\usepackage{bm}
\usepackage{ulem}
\usepackage{caption}
\usepackage{nicematrix}

\usepackage[italicdiff]{physics}
\usepackage{tikz}
\usepackage[compat=1.1.0]{tikz-feynhand}
\let\Re\relax
\DeclareMathOperator{\Re}{Re}
\let\Im\relax
\DeclareMathOperator{\Im}{Im}

\makeatletter
\newcommand*\rel@kern[1]{\kern#1\dimexpr\macc@kerna}
\newcommand*\widebar[1]{%
  \begingroup
  \def\mathaccent##1##2{%
    \rel@kern{0.8}%
    \overline{\rel@kern{-0.8}\macc@nucleus\rel@kern{0.2}}%
    \rel@kern{-0.2}%
  }%
  \macc@depth\@ne
  \let\math@bgroup\@empty \let\math@egroup\macc@set@skewchar
  \mathsurround\z@ \frozen@everymath{\mathgroup\macc@group\relax}%
  \macc@set@skewchar\relax
  \let\mathaccentV\macc@nested@a
  \macc@nested@a\relax111{#1}%
  \endgroup
}
\makeatother

\numberwithin{equation}{section}

\preprint{
\begin{minipage}{5cm}
\small
\flushright
EPHOU-26-14\\ 
KYUSHU-HET-399
\end{minipage}}

\title{
Arithmetic Structure of Type IIB Flux Vacua: Complex Multiplication, Hecke Correspondences and Farey Structures
}

\author{Tatsuo Kobayashi$^1$,} 
\author{Tomoyasu Kori$^1$,}
\author{Shuhei Miyamoto$^1$,} 
\author{Ryusei Nishida$^1$, and } 
\author{Hajime Otsuka$^{2,3}$}
\affiliation{
$^1$Department of Physics, Hokkaido University, Sapporo 060-0810, Japan\\
$^2$Department of Physics, Kyushu University, 744 Motooka, Nishi-ku, Fukuoka 819-0395, Japan
\\
$^3$Quantum and Spacetime Research Institute (QuaSR), Kyushu University, 744 Motooka, Nishi-ku, Fukuoka 819-0395, Japan
}

\emailAdd{kobayashi@particle.sci.hokudai.ac.jp}
\emailAdd{t-kori@particle.sci.hokudai.ac.jp}
\emailAdd{s-miyamoto@particle.sci.hokudai.ac.jp}
\emailAdd{r-nishida@particle.sci.hokudai.ac.jp}
\emailAdd{otsuka.hajime@phys.kyushu-u.ac.jp}

\abstract{ 
We study moduli stabilization by flux compactification in type IIB string theory. 
We consider the $T^6/(\mathbb{Z}_2\times \mathbb{Z}'_2)$ orientifold model as well as a simple Calabi-Yau model. 
For $W=0$, the stabilized values of the complex structure modulus and axio-dilaton are related by a M\"obius transformation and they belong to the imaginary quadratic field $\mathbb{Q}(\sqrt{D})$. 
The imaginary part of moduli corresponds to the Farey sequence and its modifications.
The vacua with the same discriminant $D$ are related by the Hecke correspondence.
Such a correspondence includes the cyclic symmetry induced by the Gauss composition, and it includes the CP transformation.
}

\makeatletter
\gdef\@fpheader{}
\makeatother

\begin{document}

\maketitle

\section{Introduction}

Moduli fields are characteristic modes in four-dimensional (4D) low energy effective field theories derived from string compactifications.
Their vacuum expectation values describe geometrical features of compact space.
On top of that, coupling constants in 4D low energy effective field theory depend on moduli values.
Thus, moduli stabilization is important, although they are massless without their potential.

Moduli stabilization due to 3-form fluxes is well-established \cite{Giddings:2001yu}.\footnote{Also, see e.g. Refs.~\cite{Grana:2000jj,Dasgupta:1999ss,Becker:1996gj}.}
See for review Refs.~\cite{Grana:2005jc,Douglas:2006es,McAllister:2025qwq}.
Within the framework of IIB theory, background Ramond-Ramond (RR) and Neveu-Schwarz (NS) 3-form fluxes generate a superpotential for the axio-dilaton $s$ and complex structure moduli $u^i$ \cite{Gukov:1999ya}, $W$.
Then, they are stabilized at supersymmetric vacua, although K\"ahler moduli remain massless at this stage.
K\"ahler moduli can be stabilized by further effects such as quantum effects and non-perturbative effects like gaugino condensation and D-brane instanton effects \cite{Kachru:2003aw,Becker:2002nn,Balasubramanian:2004uy,Balasubramanian:2005zx,McAllister:2024lnt}.
Finally, supersymmetry may be broken.

Since coupling constants are functions of moduli 
as mentioned above \cite{Ibanez:2012zz}, moduli stabilization is also important in particle physics and cosmology.
That is, gauge couplings and Yukawa couplings as well as 
other constants in 4D low energy effective field theory are fixed by moduli stabilization.
For example, holomorphic Yukawa couplings correspond to modular forms in heterotic orbifold models \cite{Ferrara:1989qb,Lerche:1989cs,Lauer:1989ax,Lauer:1990tm} and magnetized compactification of type IIB theory \cite{Kobayashi:2018rad,Kobayashi:2018bff,Ohki:2020bpo,Kikuchi:2020frp,Kikuchi:2020nxn,
Kikuchi:2021ogn,Almumin:2021fbk}.
Inspired by this aspect, modular flavor models have been studied extensively.
(See Refs.~\cite{Feruglio:2017spp,Kobayashi:2018vbk,Penedo:2018nmg,Criado:2018thu,Kobayashi:2018scp,Novichkov:2018ovf,Novichkov:2018nkm,deAnda:2018ecu,Okada:2018yrn,Kobayashi:2018wkl,Novichkov:2018yse} for earlier works and Refs.~\cite{Kobayashi:2023zzc,Ding:2023htn} for reviews.)
Thus, we can derive realistic masses, mixing angles and CP phases of quarks and leptons by choosing proper values of moduli.
That is, we need a proper moduli stabilization.

Moduli stabilization also plays a role in CP violation.
String theory itself is CP symmetric \cite{Green:1987mn,Strominger:1985ku}.
That is favorable from the viewpoint of solving the strong CP problem \cite{Dine:1992ya,Choi:1992xp}.
Generic compactification violates CP symmetry, under which moduli $m$ transform as $m \to -\bar m$.
Indeed, generic background 3-form fluxes violate CP symmetry.
However, spontaneous CP violation is an interesting alternative scenario.
We start with a CP-symmetric moduli potential.
Then, we examine whether the potential minimum of moduli preserves or violates CP symmetry.
For example, spontaneous CP violation by flux compactification was studied in Refs.~\cite{Kobayashi:2020uaj,Ishiguro:2020nuf}, where $|W|^2$ is invariant under the CP transformation.
In most of these models, CP symmetric vacua are realized as potential minima.

Also, in Refs.~\cite{Ashok:2003gk,Douglas:2003um,Denef:2004ze,DeWolfe:2004ns,Cole:2019enn,Cole:2021nnt,Dubey:2023dvu,Ebelt:2023clh,Chauhan:2025rdj}, it was studied how moduli values determined by background fluxes, i.e., flux vacua, are distributed.
Flux vacua are discrete, because background fluxes are quantized.
Flux vacua show a specific pattern, e.g., void structures.
In particular, the statistics of flux vacua was studied.
Such analyses were applied to modular flavor models in Ref.~\cite{Ishiguro:2020tmo}.

Furthermore, arithmetic structure of flux vacua was studied in Ref.~\cite{Furuta:2026dch}, where 
for simplicity we focused on the truncated complex-structure sector and introduced only RR fluxes, but not NS fluxes.
Vacua of complex structure modulus show specific patterns like Farey sequence and modified ones.
The modulus vacua are related by discrete Abelian symmetries generated by the Gauss composition law.
The void structure appears around modulus vacua with high degeneracies, and the void area is correlated with the degree of degeneracy.
The purpose of this paper is to extend these analyses to models with axio-dilaton and complex structure moduli by moduli stabilization due to both RR and NS background fluxes.

This paper is organized as follows. 
In section \ref{sec:2}, we give a brief review of moduli stabilization in type IIB string theory.
In section \ref{sec:orientifold}, we study the $T^6/(\mathbb{Z}_2\times \mathbb{Z}'_2)$ orientifold model.
In section \ref{sec:CY}, we extend our analysis to a simple Calabi-Yau model.
In section \ref{sec:Wneq0}, we consider the case with $W\neq 0$.
Section \ref{sec:conclusion} is devoted to conclusions.
In Appendix \ref{app:RR_review}, we give a brief review of the results in Ref.~\cite{Furuta:2026dch}.
In Appendix \ref{app:W0}, we comment on the condition $W=0$ for a generic Calabi-Yau threefold.
In Appendix \ref{app:Nflux}, we show the flux-induced D3-brane charge $N_{\rm flux}$, which is obtained in the $T^6/(\mathbb{Z}_2 \times \mathbb{Z}'_2)$ model.
In Appendix \ref{app:hecke}, we discuss the relation between $\Gamma_0(p)$ and the Hecke correspondence and show that the full Hecke orbit of a CM point consists of all CM points belonging to the same imaginary quadratic field.
In Appendix~\ref{app:Resultant}, we present the derivation of the holomorphic sextic equation for the complex structure modulus $u$ by eliminating $\bar{u}$ from the two SUSY vacuum conditions using the resultant and the Sylvester matrix.
In Appendix \ref{app:starscapes}, we show number-theoretical aspects, which are relevant to our results.

\section{Moduli stabilization}
\label{sec:2}

Here, we give a brief review on moduli stabilization due to background 3-form fluxes in order to explain our setup.
Our framework is type IIB theory. 
A generic theory includes the axio-dilaton $s$, complex structure moduli $u^a$, and  K\"ahler moduli $t^\alpha$.
Their K\"ahler potential is given by 
\begin{equation}
    K = - \ln \left( -i \int  \Omega \wedge \bar{\Omega} \right) - \ln (-i(s - \bar{s})) - 2 \ln \left( \frac16 \int J \wedge J \wedge J \right),
\end{equation}
where $\Omega$ denotes the holomorphic 3-form depending on $u^i$ and $J$ denotes the K\"ahler 2-form depending on $t^\alpha$.
In what follows, we focus on the axio-dilaton and complex structure moduli, and do not discuss the stabilization of the K\"ahler moduli.\footnote{K\"ahler moduli can be stabilized at the next stage, e.g. by non-perturbative effects. Such effects may include $s$ and $u^i$ and shift their vacuum expectation values, which are stabilized already by background 3-form fluxes. However, those corrections on values of $s$ and $u^i$ are very much suppressed if the energy scale of non-perturbative corrections is small enough compared with masses of $s$ and $u^i$, which are generated by background 3-form fluxes \cite{Abe:2006xi}.}
The first term of K\"ahler potential is written explicitly in terms of $u^i$ as
\begin{align}
    - \ln \left( -i \int  \Omega \wedge \bar{\Omega} \right)=-\ln\left(\frac{i}{3 !} \kappa_{ijk} (u^i-\bar u^i)(u^j - \bar u^j) (u^k -\bar u^k)\right),
\end{align}
where $\kappa_{ijk}$ denote the triple intersection numbers.

Now we introduce background NS and RR 3-form fluxes, $H_3$ and $F_3$.
They induce the Gukov-Vafa-Witten superpotential \cite{Gukov:1999ya},
\begin{equation}
    W(u,s) = \int (F_3 - sH_3) \wedge \Omega(u) = P(u) + s Q(u)
\end{equation}
where
\begin{align}
    P(u) &= e_0 + e_i u^i + \frac12 \kappa_{ijk} m^i u^j u^k + \frac16 \kappa_{ijk} m_0 u^i u^j u^k, \\
    Q(u) &= e'_0 + e'_i u^i + \frac12 \kappa_{ijk} m'^i u^j u^k + \frac16 \kappa_{ijk} m'_0 u^i u^j u^k.
\end{align}
These fluxes generate mass terms of axio-dilaton and complex structure moduli and they are stabilized.
In addition, 3-form fluxes carry effective D3-brane charges and act as a source for the RR field, and their contribution can be written by 
\begin{equation}
    N_{\rm flux} = \int F_3 \wedge H_3.
\end{equation}

The scalar potential is written by
\begin{equation}
    V = e^K K^{I\bar{J}} D_I W \overline{D_J W}, \quad D_I W = W_I + K_IW,
\end{equation}
where $I,J$ denote $s$ and $u^i$.
We have used the no-scale structure of the K\"ahler potential of K\"ahler moduli.
The potential minimum is realized at $D_IW=0$.
That is the F-flat condition, where supersymmetry (SUSY) is preserved.
We examine such minima in what follows.
In addition, we impose the condition $W=0$, which is equivalent to $G_3$ being a $(2,1)$-form (see Appendix \ref{app:W0}), and investigate potential minima for
$T^6/(\mathbb{Z}_2\times \mathbb{Z}_2')$ orientifold model in section 
\ref{sec:orientifold} and a simple Calabi-Yau model in section \ref{sec:CY}.
Furthermore, in section \ref{sec:Wneq0}, we study $T^6/(\mathbb{Z}_2\times \mathbb{Z}_2')$ orientifold model with $W \neq 0$.

\section{$T^6/(\mathbb{Z}_2\times \mathbb{Z}_2')$ orientifold model}
\label{sec:orientifold}

Here we study  $T^6/(\mathbb{Z}_2\times \mathbb{Z}_2')$ orientifold model.
We focus on the overall complex structure modulus, i.e.,
$u^1 = u^2 = u^3 = u$.
The K\"ahler potential is written by
\begin{equation}
    K = - \ln i(u-\bar{u})^3 - \ln (-i(s - \bar{s})).
\end{equation}
We introduce the background 3-form fluxes and they induce the following superpotential,
\begin{equation}
    W(u,s) = P(u) + s Q(u),
\end{equation}
where
\begin{align}
    P(u) &= e_0 + 3eu + 3mu^2 + m_0 u^3, \label{eq:P}\\
    Q(u) &= e'_0 + 3e'u + 3m'u^2 + m'_0 u^3.\label{eq:Q}
\end{align}

\subsection{Vacuum conditions}

Now, let us examine the SUSY conditions,
\begin{align}
    D_s W = 0, \quad D_u W = 0.
\end{align}
In addition we assume $W = 0$.
The SUSY condition for $s$ becomes
\begin{align}
    D_s W = W_s = Q(u) = 0.  
\end{align}
Hence, 
\begin{align}
    P(u) = Q(u) = 0.
\end{align}
On the other hand, the SUSY condition for $u$ is written by
\begin{align}
    D_u W = W_u = P_u + s Q_u = 0.
\end{align}
Then, the vacuum expectation value of $s$ is obtained as 
\begin{align}
     s = - \frac{P_u}{Q_u}.
\end{align}
If we require $P=0$ or $Q=0$, then $W=0$ necessarily. This is because
\begin{equation}
    D_sW = Q + K_s (P+sQ) = K_sP + (1+sK_s) Q = 0.
\end{equation}
Thus $P = 0$ and $Q = 0$ are equivalent assuming $K_s \neq 0$ and $1 + s K_s \neq 0$. Consequently, we find 
\begin{equation}
    D_u W = D_s W = 0, \quad W(u,s) = 0 \quad \Longleftrightarrow \quad P(u) = Q(u) = 0, \quad s = - \frac{P_u}{Q_u}.
    \label{eq:susy_condition}
\end{equation}

Since $P(u)$ and $Q(u)$ must vanish simultaneously, we eliminate their cubic terms by taking the following combination:
\begin{align}
    R(u) \equiv m'_0 P(u) - m_0 Q(u) = A u^2 + B u + C,
    \label{eq:R_quad}
\end{align}
where the coefficients are given by
\begin{align}
    A = 3(m'_0m - m_0m'), \quad
    B = 3(m'_0e - m_0e'), \quad
    C = m'_0e_0 - m_0e'_0.
    \label{eq:ABC_def}
\end{align}
Note that $A$, $B$, and $C$ are integers, and $A$ and $B$ are multiples of $3$.
Any common root of $P(u)$ and $Q(u)$ is also a root of $R(u)$.
Let $u_*$ be such a common root with $\Im u_* > 0$.
Since $P(u)$ and $Q(u)$ have real coefficients, $\bar{u}_*$ is also a common root.
Hence both $P(u)$ and $Q(u)$ are divisible by $(u - u_*)(u - \bar{u}_*)$, which is proportional to $R(u)$ for $A \neq 0$.
We can therefore write
\begin{align}
    P(u) &= (a u + b) R(u), \label{eq:RR_factorized}\\
    Q(u) &= (c u + d) R(u), \label{eq:NSNS_factorized}
\end{align}
with rational numbers $a$, $b$, $c$, and $d$.
Expanding the right-hand sides gives
\begin{align}
    P(u) &= Aa\,u^3 + (Ba + Ab)u^2 + (Ca + Bb) u + Cb, \label{eq:P_with_abcd} \\
    Q(u) &= Ac\,u^3 + (Bc + Ad)u^2 + (Cc + Bd) u + Cd. \label{eq:Q_with_abcd}
\end{align}
Comparing the coefficients with Eqs.~\eqref{eq:P} and \eqref{eq:Q}, we obtain
\begin{align}
    \begin{cases}
        Aa = m_0, \\
        Ba + Ab = 3m, \\
        Ca + Bb = 3e, \\
        Cb = e_0,
    \end{cases}
    \qq{and}
    \begin{cases}
        Ac = m'_0, \\
        Bc + Ad = 3m', \\
        Cc + Bd = 3e', \\
        Cd = e'_0.
    \end{cases}
    \label{eq:coeffs_and_fluxes_cond}
\end{align}
The first and fourth equations in each set fix $a$, $b$, $c$, and $d$ in terms of the fluxes,
\begin{align}
    a = \frac{m_0}{A}, \quad
    b = \frac{e_0}{C}, \quad
    c = \frac{m'_0}{A}, \quad
    d = \frac{e'_0}{C}.
    \label{eq:factorize_coeffs}
\end{align}
Substituting them into the second and third equations, we find that the fluxes must satisfy
\begin{align}
    \begin{cases}
        BC m_0 + A^2 e_0 = 3AC m, \\
        C^2 m_0 + AB e_0 = 3AC e,
    \end{cases}
    \qq{and}
    \begin{cases}
        BC m'_0 + A^2 e'_0 = 3AC m', \\
        C^2 m'_0 + AB e'_0 = 3AC e'.
    \end{cases}
    \label{eq:flux_relations}
\end{align}
These relations are not satisfied for generic fluxes.
Conversely, if they hold, $P(u)$ and $Q(u)$ factorize as in Eqs.~\eqref{eq:RR_factorized} and \eqref{eq:NSNS_factorized}.
To summarize, $P(u) = Q(u) = 0$ holds if and only if
\begin{align}
    Au^2 + Bu + C = 0
    \qq{and}
    \begin{cases}
        BC m_0 + A^2 e_0 = 3AC m, \\
        C^2 m_0 + AB e_0 = 3AC e, \\
        BC m'_0 + A^2 e'_0 = 3AC m', \\
        C^2 m'_0 + AB e'_0 = 3AC e'.
    \end{cases}
    \label{eq:four_conditions}
\end{align}
The vacuum value of the complex structure modulus is then
\begin{align}
    u = \frac{-B + i\sqrt{-D}}{2A},
\end{align}
where $D \equiv B^2 - 4AC < 0$ is the discriminant,
and we have chosen the sign of the imaginary part so that $\Im u > 0$.
Since $u$ is a root of a quadratic equation with integer coefficients and negative discriminant,
it belongs to the imaginary quadratic field $\mathbb{Q}(\sqrt{D})$ \cite{DeWolfe:2004ns,Furuta:2026dch}.

We briefly explain how to put the quadratic equation for $u$ in primitive form. Using the second and fourth lines in \eqref{eq:four_conditions}, we can express $C^2$ as follows.
\begin{align}
    C^2 = 3A(e_0e' - e_0'e).
\end{align}
Thus, $C$, like $A$ and $B$, is divisible by $3$. Dividing $Au^2 + Bu + C = 0$ by $\gcd(A,B,C)$ gives a quadratic equation for $u$ with coprime integer coefficients. We can therefore treat both Gauss composition and meromorphic modular forms in exactly the same way as in Ref.~\cite{Furuta:2026dch}.

Substituting Eqs.~\eqref{eq:RR_factorized}, \eqref{eq:NSNS_factorized}, and \eqref{eq:factorize_coeffs} into $s = -P_u/Q_u$ and using $R(u) = 0$,
we find that $s$ is given by a M\"obius transformation of $u$,
\begin{align}
    s = -\frac{Cm_0u + Ae_0}{Cm'_0u + Ae'_0}.
    \label{eq:u_to_s}
\end{align}
The determinant of this transformation is $-AC(m'_0e_0 - m_0e'_0) = -AC^2$, so that
\begin{align}
    \Im s = \frac{AC^2 \, \Im u}{|Cm'_0 u + Ae'_0|^2}.
\end{align}
Therefore, $\Im u > 0$ and $\Im s > 0$ require $A > 0$.
Since $D < 0$, this also implies $C > 0$.
Moreover, since the coefficients of Eq.~\eqref{eq:u_to_s} are integers and its determinant does not vanish, $s$ belongs to the same imaginary quadratic field as $u$, i.e., $s \in \mathbb{Q}(\sqrt{D})$.

The inverse transformation of Eq.~\eqref{eq:u_to_s} is
\begin{align}
    u = -\frac{A(e'_0 s + e_0)}{C(m'_0 s + m_0)}.
\end{align}
Substituting it into $R(u) = 0$, we find that $s$ satisfies the quadratic equation
\begin{align}
    \widetilde{A} s^2 + \widetilde{B} s + \widetilde{C} = 0,
    \label{eq:s_quad}
\end{align}
where
\begin{align}
    \widetilde{A} &= C^3 m'^2_0 - ABC\, m'_0 e'_0 + A^3 e'^2_0, \\
    \widetilde{B} &= 2C^3 m_0 m'_0 - ABC\,(m_0 e'_0 + m'_0 e_0) + 2A^3 e_0 e'_0, \\
    \widetilde{C} &= C^3 m_0^2 - ABC\, m_0 e_0 + A^3 e_0^2.
\end{align}
Its discriminant is $\widetilde{B}^2 - 4\widetilde{A}\widetilde{C} = A^2 C^4 D$,
which explicitly shows that $s$ belongs to the same imaginary quadratic field $\mathbb{Q}(\sqrt{D})$ as $u$.
The vacuum value of $s$ is
\begin{align}
    s = \frac{-\widetilde{B} + i AC^2\sqrt{-D}}{2\widetilde{A}}.
\end{align}

Next, we compute the flux-induced D3-brane charge $N_{\rm flux}$,
\begin{align}
    N_{\rm flux} = \int F_3 \wedge H_3 = (m'_0 e_0 - m_0 e'_0) + 3(me' - m'e).
\end{align}
The first term is exactly $C$.
For the second term, Eq.~\eqref{eq:coeffs_and_fluxes_cond} gives
\begin{align}
    9(me' - m'e) = (Ba+Ab)(Cc+Bd) - (Bc+Ad)(Ca+Bb) = (AC - B^2)(bc - ad),
\end{align}
and Eq.~\eqref{eq:factorize_coeffs} gives $bc - ad = (m'_0e_0 - m_0e'_0)/(AC) = 1/A$.
Thus we obtain
\begin{align}
    N_{\rm flux} = C + \frac{AC - B^2}{3A} = \frac{4AC - B^2}{3A} = -\frac{D}{3A}
    = \frac{4A}{3} (\Im u)^2 .
\end{align}
Because $A > 0$, the flux-induced D3-brane charge is always positive, $N_{\rm flux} > 0$.

\subsection{CP symmetry}
\label{sec:CP_orientifold}

Here we discuss the CP symmetry of the vacua.
The CP transformation acts on the moduli as
\begin{align}
    (u, s) \quad \longmapsto \quad (-\bar{u}, -\bar{s}).
\end{align}
Under this transformation, the superpotential becomes
\begin{align}
    W(-\bar{u}, -\bar{s}) = P(-\bar{u}) - \bar{s}\, Q(-\bar{u}),
\end{align}
where
\begin{align}
    P(-\bar{u}) &= e_0 - 3e\bar{u} + 3m\bar{u}^2 - m_0\bar{u}^3, \\
    Q(-\bar{u}) &= e'_0 - 3e'\bar{u} + 3m'\bar{u}^2 - m'_0\bar{u}^3.
\end{align}
Denoting the superpotential with the flux configuration
$F = (m_0, m, e, e_0, m'_0, m', e', e'_0)$ by $W_F$, this can be written as
\begin{align}
    W_F(-\bar{u}, -\bar{s}) = \overline{W_{F^{\rm CP}}(u, s)}, \quad
    F^{\rm CP} = (-m_0, m, -e, e_0, m'_0, -m', e', -e'_0).
\end{align}
That is, the CP transformation is equivalent to a sign flip of a part of the fluxes.
Since the K\"ahler potential is invariant under the CP transformation,
the scalar potential is CP invariant if $W_F = \pm W_{F^{\rm CP}}$, i.e., $F = \pm F^{\rm CP}$.
Thus the CP-invariant flux configurations are
\begin{align}
    m_0 = e = m' = e'_0 = 0 \quad (\textrm{CP even})
    \qq{or}
    m = e_0 = m'_0 = e' = 0 \quad (\textrm{CP odd}).
    \label{eq:CP_preserving_flux}
\end{align}
In both cases, we have $B = \widetilde{B} = 0$,
so that the vacuum values of $u$ and $s$ are both pure imaginary, $\Re u = \Re s = 0$,
and CP is not broken spontaneously.

On the other hand, when the fluxes violate CP, $\Re u$ and $\Re s$ do not vanish in general.
Interestingly, there exist vacua where the axio-dilaton is CP-conserving, $\Re s = 0$,
while the complex structure modulus violates CP, $\Re u \neq 0$.
They are realized by the fluxes satisfying
\begin{align}
    \widetilde{B} = 2C^3 m_0 m'_0 - ABC\,(m_0 e'_0 + m'_0 e_0) + 2A^3 e_0 e'_0 = 0,
    \quad
    B = 3(m'_0 e - m_0 e') \neq 0.
\end{align}

In certain type IIB models, the gauge kinetic functions $f$ depend on the axio-dilaton as well as K\"ahler moduli.
If ${\rm Re}\,s=0 $ in models with $f=ks$, the QCD phase $\theta$ vanishes at tree level.
On the other hand, Yukawa couplings depend on the complex structure modulus $u$.
If ${\rm Re}\,u \neq 0$, we may be able to realize the weak CP phase.
However, by chiral anomaly, we have corrections due to quark masses, $M_u$ and $M_d$, where $M_u$ and $M_d$ denote up-sector and down-sector mass matrices, respectively.
If ${\det}(M_uM_d)$ is real and positive, such corrections also vanish.
In certain textures, we can realize 
$\det (M_uM_d)=$ real \cite{Tanimoto:2024nwm,Tanimoto:2025fnj,Liang:2025dkm,Kobayashi:2025thd,Kobayashi:2025rpx}.
In addition, we may have threshold corrections depending on the complex structure modulus \cite{Dixon:1990pc}.
That may lead to another problem.
(See Ref.~\cite{Kobayashi:2020oji} for an analysis including such threshold corrections.)

\subsection{Farey structure under box truncation}
\label{sec:Farey_orientifold}

In this subsection, we study the vacuum values of the moduli
under the box truncation of the fluxes,
\begin{align}\label{eq:box}
    -N \le m_0, m, e, e_0, m'_0, m', e', e'_0 \le N.
\end{align}
We denote the set of positive rational numbers whose numerator and denominator
do not exceed $N$ by
\begin{align}
    \mathcal{F}_N \equiv \left\{ \frac{p}{q} \;\middle|\; p, q \in \{1, \dots, N\} \right\},
\end{align}
which is the union of the Farey sequence of order $N$ and its inverse.
In the model with only RR fluxes, the values of $(\Im u)^2$ on the CP-invariant line $\Re u = 0$
are exactly given by $\mathcal{F}_N$ \cite{Furuta:2026dch} (see also Appendix~\ref{app:RR_review}).
We show that this structure is modified in the presence of the axio-dilaton.

\paragraph{CP-invariant line $\Re u = 0$.}
Since $\Re u = -B/2A$, the condition $\Re u = 0$ is equivalent to $B = 0$.
Then the flux relations \eqref{eq:flux_relations} reduce to
\begin{align}
    A e_0 = 3C m, \quad
    C m_0 = 3A e, \quad
    A e'_0 = 3C m', \quad
    C m'_0 = 3A e',
\end{align}
and the vacuum value of $u$ satisfies $(\Im u)^2 = |u|^2 = C/A$.
Recall that $A, C > 0$.
Since $C = m'_0 e_0 - m_0 e'_0 \neq 0$,
at least one of the pairs $(e_0, m'_0)$ and $(m_0, e'_0)$ is nonzero, and we obtain
\begin{align}
    (\Im u)^2 = \frac{C}{A} = \frac{e_0}{3m} = \frac{3e'}{m'_0}
    \qq{or}
    (\Im u)^2 = \frac{C}{A} = \frac{3e}{m_0} = \frac{e'_0}{3m'},
\end{align}
where the expressions with vanishing denominators are omitted.
In either case, $(\Im u)^2$ belongs to both $\frac13\mathcal{F}_N$ and $3\mathcal{F}_N$.
Conversely, any element of $\frac13\mathcal{F}_N \cap 3\mathcal{F}_N$ is realized,
e.g., by the CP-even fluxes in Eq.~\eqref{eq:CP_preserving_flux},
where $e_0/(3m)$ and $3e'/m'_0$ can be chosen independently.
Therefore, we find 
\begin{align}
    \{ (\Im u)^2 \mid \Re u = 0 \} = \frac13 \mathcal{F}_N \cap 3 \mathcal{F}_N .
    \label{eq:Imu_Farey_orientifold}
\end{align}
We have confirmed Eq.~\eqref{eq:Imu_Farey_orientifold} numerically for $N \le 15$,
as shown in Table~\ref{tab:Imu_Farey_orientifold}.
Compared with the RR-only case shown in Appendix~\ref{app:RR_review}, the set is restricted by the factors of $3$
in Eqs.~\eqref{eq:P} and \eqref{eq:Q}.
For example, there is no vacuum on $\Re u = 0$ for $N \le 2$,
only $(\Im u)^2 = 1$ for $3 \le N \le 5$,
and $(\Im u)^2 = \frac12, 1, 2$ for $6 \le N \le 8$.
On this line, the flux-induced D3-brane charge is simply
\begin{align}
    N_{\rm flux} = \frac{4A}{3}(\Im u)^2 = \frac{4C}{3}.
\end{align}

\begin{longtable}{rp{0.88\linewidth}}
    \caption{Values of $(\Im u)^2$ on the line $\Re u = 0$ under the box truncation $-N \le m_0, m, e, e_0, m'_0, m', e', e'_0 \le N$. The subscripts denote the degeneracies, i.e., the numbers of flux configurations giving the value.}
    \label{tab:Imu_Farey_orientifold}\\ \hline
    $N$ & $(\Im u)^2~(\Re u = 0)$ \\ \hline
    \endfirsthead
    \hline
    $N$ & $(\Im u)^2~(\Re u = 0)$ \\ \hline
    \endhead
    \hline
    \endlastfoot
    $1$ & $\varnothing$ \\
    $2$ & $\varnothing$ \\
    $3$ & $1_{(24)}$ \\
    $4$ & $1_{(24)}$ \\
    $5$ & $1_{(24)}$ \\
    $6$ & $\frac{1}{2}_{(80)}$, $1_{(248)}$, $2_{(80)}$ \\
    $7$ & $\frac{1}{2}_{(80)}$, $1_{(248)}$, $2_{(80)}$ \\
    $8$ & $\frac{1}{2}_{(80)}$, $1_{(248)}$, $2_{(80)}$ \\
    $9$ & $\frac{1}{3}_{(1368)}$, $\frac{3}{8}_{(24)}$, $\frac{3}{7}_{(24)}$, $\frac{1}{2}_{(168)}$, $\frac{3}{5}_{(24)}$, $\frac{2}{3}_{(288)}$, $\frac{3}{4}_{(80)}$, $1_{(1056)}$, $\frac{4}{3}_{(80)}$, $\frac{3}{2}_{(288)}$, $\frac{5}{3}_{(24)}$, $2_{(168)}$, $\frac{7}{3}_{(24)}$, $\frac{8}{3}_{(24)}$, $3_{(1368)}$ \\
    $10$ & $\frac{3}{10}_{(24)}$, $\frac{1}{3}_{(1680)}$, $\frac{3}{8}_{(24)}$, $\frac{3}{7}_{(24)}$, $\frac{1}{2}_{(168)}$, $\frac{3}{5}_{(80)}$, $\frac{2}{3}_{(440)}$, $\frac{3}{4}_{(80)}$, $1_{(1056)}$, $\frac{4}{3}_{(80)}$, $\frac{3}{2}_{(440)}$, $\frac{5}{3}_{(80)}$, $2_{(168)}$, $\frac{7}{3}_{(24)}$, $\frac{8}{3}_{(24)}$, $3_{(1680)}$, $\frac{10}{3}_{(24)}$ \\
    $11$ & $\frac{3}{11}_{(24)}$, $\frac{3}{10}_{(24)}$, $\frac{1}{3}_{(2024)}$, $\frac{3}{8}_{(24)}$, $\frac{3}{7}_{(24)}$, $\frac{1}{2}_{(168)}$, $\frac{3}{5}_{(80)}$, $\frac{2}{3}_{(440)}$, $\frac{3}{4}_{(80)}$, $1_{(1056)}$, $\frac{4}{3}_{(80)}$, $\frac{3}{2}_{(440)}$, $\frac{5}{3}_{(80)}$, $2_{(168)}$, $\frac{7}{3}_{(24)}$, $\frac{8}{3}_{(24)}$, $3_{(2024)}$, $\frac{10}{3}_{(24)}$, $\frac{11}{3}_{(24)}$ \\
    $12$ & $\frac{1}{4}_{(168)}$, $\frac{3}{11}_{(24)}$, $\frac{3}{10}_{(24)}$, $\frac{1}{3}_{(2400)}$, $\frac{3}{8}_{(24)}$, $\frac{3}{7}_{(24)}$, $\frac{1}{2}_{(880)}$, $\frac{3}{5}_{(80)}$, $\frac{2}{3}_{(624)}$, $\frac{3}{4}_{(168)}$, $1_{(3008)}$, $\frac{4}{3}_{(168)}$, $\frac{3}{2}_{(624)}$, $\frac{5}{3}_{(80)}$, $2_{(880)}$, $\frac{7}{3}_{(24)}$, $\frac{8}{3}_{(24)}$, $3_{(2400)}$, $\frac{10}{3}_{(24)}$, $\frac{11}{3}_{(24)}$, $4_{(168)}$ \\
    $13$ & $\frac{3}{13}_{(24)}$, $\frac{1}{4}_{(168)}$, $\frac{3}{11}_{(24)}$, $\frac{3}{10}_{(24)}$, $\frac{1}{3}_{(2808)}$, $\frac{3}{8}_{(24)}$, $\frac{3}{7}_{(24)}$, $\frac{1}{2}_{(880)}$, $\frac{3}{5}_{(80)}$, $\frac{2}{3}_{(624)}$, $\frac{3}{4}_{(168)}$, $1_{(3008)}$, $\frac{4}{3}_{(168)}$, $\frac{3}{2}_{(624)}$, $\frac{5}{3}_{(80)}$, $2_{(880)}$, $\frac{7}{3}_{(24)}$, $\frac{8}{3}_{(24)}$, $3_{(2808)}$, $\frac{10}{3}_{(24)}$, $\frac{11}{3}_{(24)}$, $4_{(168)}$, $\frac{13}{3}_{(24)}$ \\
    $14$ & $\frac{3}{14}_{(24)}$, $\frac{3}{13}_{(24)}$, $\frac{1}{4}_{(168)}$, $\frac{3}{11}_{(24)}$, $\frac{3}{10}_{(24)}$, $\frac{1}{3}_{(3248)}$, $\frac{3}{8}_{(24)}$, $\frac{3}{7}_{(80)}$, $\frac{1}{2}_{(880)}$, $\frac{3}{5}_{(80)}$, $\frac{2}{3}_{(840)}$, $\frac{3}{4}_{(168)}$, $1_{(3008)}$, $\frac{4}{3}_{(168)}$, $\frac{3}{2}_{(840)}$, $\frac{5}{3}_{(80)}$, $2_{(880)}$, $\frac{7}{3}_{(80)}$, $\frac{8}{3}_{(24)}$, $3_{(3248)}$, $\frac{10}{3}_{(24)}$, $\frac{11}{3}_{(24)}$, $4_{(168)}$, $\frac{13}{3}_{(24)}$, $\frac{14}{3}_{(24)}$ \\
    $15$ & $\frac{1}{5}_{(168)}$, $\frac{3}{14}_{(24)}$, $\frac{3}{13}_{(24)}$, $\frac{1}{4}_{(168)}$, $\frac{3}{11}_{(24)}$, $\frac{3}{10}_{(24)}$, $\frac{1}{3}_{(3720)}$, $\frac{3}{8}_{(24)}$, $\frac{2}{5}_{(80)}$, $\frac{3}{7}_{(80)}$, $\frac{1}{2}_{(1344)}$, $\frac{3}{5}_{(168)}$, $\frac{2}{3}_{(840)}$, $\frac{3}{4}_{(168)}$, $\frac{4}{5}_{(24)}$, $1_{(6904)}$, $\frac{5}{4}_{(24)}$, $\frac{4}{3}_{(168)}$, $\frac{3}{2}_{(840)}$, $\frac{5}{3}_{(168)}$, $2_{(1344)}$, $\frac{7}{3}_{(80)}$, $\frac{5}{2}_{(80)}$, $\frac{8}{3}_{(24)}$, $3_{(3720)}$, $\frac{10}{3}_{(24)}$, $\frac{11}{3}_{(24)}$, $4_{(168)}$, $\frac{13}{3}_{(24)}$, $\frac{14}{3}_{(24)}$, $5_{(168)}$ \\
\end{longtable}

\paragraph{Axio-dilaton for CP-invariant fluxes.}
For the CP-invariant fluxes \eqref{eq:CP_preserving_flux},
the M\"obius transformation \eqref{eq:u_to_s} reduces to
\begin{align}
    s = -\frac{A}{C}\frac{e_0}{m'_0}\frac{1}{u} \quad (\textrm{CP even}),
    \qquad
    s = -\frac{C}{A}\frac{m_0}{e'_0}\, u \quad (\textrm{CP odd}).
\end{align}
Since $\Re u = \Re s = 0$ and $(\Im u)^2 = C/A$, we obtain
\begin{align}
    \Im s \cdot (\Im u)^3 = \left| \frac{e_0}{m'_0} \right| \quad (\textrm{CP even}),
    \qquad
    \Im s \cdot (\Im u)^{-3} = \left| \frac{m_0}{e'_0} \right| \quad (\textrm{CP odd}).
    \label{eq:ImS_Imu3}
\end{align}
Hence the vacua with a fixed flux ratio lie on the curves
$\Im s \propto (\Im u)^{\mp 3}$ in the $(\Im u, \Im s)$ plane.
The right-hand sides belong to $\mathcal{F}_N$, but do not cover all of it.
In the CP-even case, the remaining flux relation is $9 m e' = e_0 m'_0$.
Writing $e_0/m'_0 = p/q$ with $\gcd(p,q) = 1$, $e_0 = gp$, and $m'_0 = gq$,
we need $|m e'| = g^2 pq/9$.
This is realized by $g = 1$ if $pq \equiv 0 \pmod 9$,
and otherwise requires $g \equiv 0 \pmod 3$, which is realized by $g = 3$ for $p, q \le N/3$.
The CP-odd case is the same, and we obtain
\begin{align}
    \{ \Im s \cdot (\Im u)^3 \}_{\textrm{CP even}}
    = \{ \Im s \cdot (\Im u)^{-3} \}_{\textrm{CP odd}}
    = \left\{ \frac{p}{q} \in \mathcal{F}_N \;\middle|\; pq \equiv 0 \pmod 9 \right\}
    \cup \mathcal{F}_{\lfloor N/3 \rfloor}.
\end{align}
The values for $N \le 15$ are shown in Table~\ref{tab:ImS_Imu3_orientifold}.

\begin{longtable}{rp{0.88\linewidth}}
    \caption{Values of $\Im s \cdot (\Im u)^3$ for the CP-even fluxes, which coincide with those of $\Im s \cdot (\Im u)^{-3}$ for the CP-odd fluxes, under the box truncation.}
    \label{tab:ImS_Imu3_orientifold}\\ \hline
    $N$ & $\Im s \cdot (\Im u)^{\pm 3}$ \\ \hline
    \endfirsthead
    \hline
    $N$ & $\Im s \cdot (\Im u)^{\pm 3}$ \\ \hline
    \endhead
    \hline
    \endlastfoot
    $1$ & $\varnothing$ \\
    $2$ & $\varnothing$ \\
    $3$ & $1$ \\
    $4$ & $1$ \\
    $5$ & $1$ \\
    $6$ & $\frac{1}{2}$, $1$, $2$ \\
    $7$ & $\frac{1}{2}$, $1$, $2$ \\
    $8$ & $\frac{1}{2}$, $1$, $2$ \\
    $9$ & $\frac{1}{9}$, $\frac{2}{9}$, $\frac{1}{3}$, $\frac{4}{9}$, $\frac{1}{2}$, $\frac{5}{9}$, $\frac{2}{3}$, $\frac{7}{9}$, $\frac{8}{9}$, $1$, $\frac{9}{8}$, $\frac{9}{7}$, $\frac{3}{2}$, $\frac{9}{5}$, $2$, $\frac{9}{4}$, $3$, $\frac{9}{2}$, $9$ \\
    $10$ & $\frac{1}{9}$, $\frac{2}{9}$, $\frac{1}{3}$, $\frac{4}{9}$, $\frac{1}{2}$, $\frac{5}{9}$, $\frac{2}{3}$, $\frac{7}{9}$, $\frac{8}{9}$, $\frac{9}{10}$, $1$, $\frac{10}{9}$, $\frac{9}{8}$, $\frac{9}{7}$, $\frac{3}{2}$, $\frac{9}{5}$, $2$, $\frac{9}{4}$, $3$, $\frac{9}{2}$, $9$ \\
    $11$ & $\frac{1}{9}$, $\frac{2}{9}$, $\frac{1}{3}$, $\frac{4}{9}$, $\frac{1}{2}$, $\frac{5}{9}$, $\frac{2}{3}$, $\frac{7}{9}$, $\frac{9}{11}$, $\frac{8}{9}$, $\frac{9}{10}$, $1$, $\frac{10}{9}$, $\frac{9}{8}$, $\frac{11}{9}$, $\frac{9}{7}$, $\frac{3}{2}$, $\frac{9}{5}$, $2$, $\frac{9}{4}$, $3$, $\frac{9}{2}$, $9$ \\
    $12$ & $\frac{1}{9}$, $\frac{2}{9}$, $\frac{1}{4}$, $\frac{1}{3}$, $\frac{4}{9}$, $\frac{1}{2}$, $\frac{5}{9}$, $\frac{2}{3}$, $\frac{3}{4}$, $\frac{7}{9}$, $\frac{9}{11}$, $\frac{8}{9}$, $\frac{9}{10}$, $1$, $\frac{10}{9}$, $\frac{9}{8}$, $\frac{11}{9}$, $\frac{9}{7}$, $\frac{4}{3}$, $\frac{3}{2}$, $\frac{9}{5}$, $2$, $\frac{9}{4}$, $3$, $4$, $\frac{9}{2}$, $9$ \\
    $13$ & $\frac{1}{9}$, $\frac{2}{9}$, $\frac{1}{4}$, $\frac{1}{3}$, $\frac{4}{9}$, $\frac{1}{2}$, $\frac{5}{9}$, $\frac{2}{3}$, $\frac{9}{13}$, $\frac{3}{4}$, $\frac{7}{9}$, $\frac{9}{11}$, $\frac{8}{9}$, $\frac{9}{10}$, $1$, $\frac{10}{9}$, $\frac{9}{8}$, $\frac{11}{9}$, $\frac{9}{7}$, $\frac{4}{3}$, $\frac{13}{9}$, $\frac{3}{2}$, $\frac{9}{5}$, $2$, $\frac{9}{4}$, $3$, $4$, $\frac{9}{2}$, $9$ \\
    $14$ & $\frac{1}{9}$, $\frac{2}{9}$, $\frac{1}{4}$, $\frac{1}{3}$, $\frac{4}{9}$, $\frac{1}{2}$, $\frac{5}{9}$, $\frac{9}{14}$, $\frac{2}{3}$, $\frac{9}{13}$, $\frac{3}{4}$, $\frac{7}{9}$, $\frac{9}{11}$, $\frac{8}{9}$, $\frac{9}{10}$, $1$, $\frac{10}{9}$, $\frac{9}{8}$, $\frac{11}{9}$, $\frac{9}{7}$, $\frac{4}{3}$, $\frac{13}{9}$, $\frac{3}{2}$, $\frac{14}{9}$, $\frac{9}{5}$, $2$, $\frac{9}{4}$, $3$, $4$, $\frac{9}{2}$, $9$ \\
    $15$ & $\frac{1}{9}$, $\frac{1}{5}$, $\frac{2}{9}$, $\frac{1}{4}$, $\frac{1}{3}$, $\frac{2}{5}$, $\frac{4}{9}$, $\frac{1}{2}$, $\frac{5}{9}$, $\frac{3}{5}$, $\frac{9}{14}$, $\frac{2}{3}$, $\frac{9}{13}$, $\frac{3}{4}$, $\frac{7}{9}$, $\frac{4}{5}$, $\frac{9}{11}$, $\frac{8}{9}$, $\frac{9}{10}$, $1$, $\frac{10}{9}$, $\frac{9}{8}$, $\frac{11}{9}$, $\frac{5}{4}$, $\frac{9}{7}$, $\frac{4}{3}$, $\frac{13}{9}$, $\frac{3}{2}$, $\frac{14}{9}$, $\frac{5}{3}$, $\frac{9}{5}$, $2$, $\frac{9}{4}$, $\frac{5}{2}$, $3$, $4$, $\frac{9}{2}$, $5$, $9$ \\
\end{longtable}

\paragraph{The line $\Re u = 1/2$.}
Similarly, $\Re u = 1/2$ corresponds to $B = -A$, and $(\Im u)^2 = C/A - 1/4$.
Setting $x \equiv C/A$, the flux relations \eqref{eq:flux_relations} become
\begin{align}
    (3m + m_0)\, x = e_0, \quad m_0 x^2 - 3e x - e_0 = 0,
\end{align}
and the same equations for the primed fluxes.
The first equation shows $x \in \mathbb{Q}$.
Writing $x = k/l$ with $\gcd(k,l) = 1$, the rational root theorem gives
$m_0 = l\alpha$ and $e_0 = k\beta$ with integers $\alpha$ and $\beta$,
and then $3m = l(\beta - \alpha)$ and $3e = \alpha k - \beta l$.
Thus we find $k, l \le N$, and
\begin{align}
    (\Im u)^2 \in \mathcal{F}_N - \frac14 ,
\end{align}
with the additional constraint from the integrality of $m$ and $e$:
$\alpha \equiv \beta \equiv 0 \pmod 3$ or $k \equiv l \pmod 3$ for $l \not\equiv 0 \pmod 3$,
and $\alpha \equiv 0 \pmod 3$ for $l \equiv 0 \pmod 3$.
The same constraints apply to the primed fluxes.

\subsection{Axio-dilaton plots and lattice index}

\begin{figure}
    \centering
    \begin{minipage}{0.48\linewidth}
        \centering
        \includegraphics[width=\linewidth]{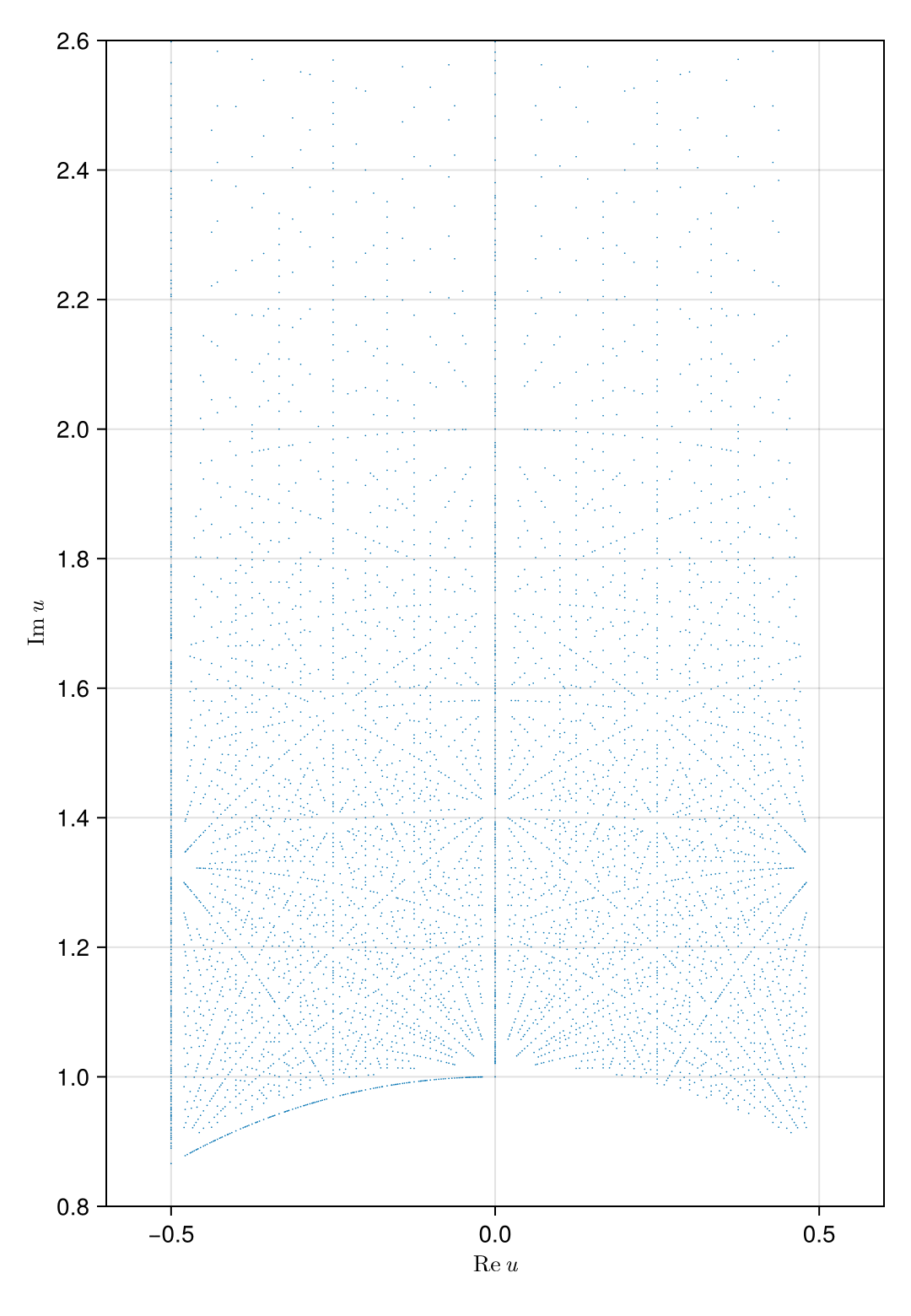}\\
        (a) Complex structure modulus $u$.
    \end{minipage}
    \hfill
    \begin{minipage}{0.48\linewidth}
        \centering
        \includegraphics[width=\linewidth]{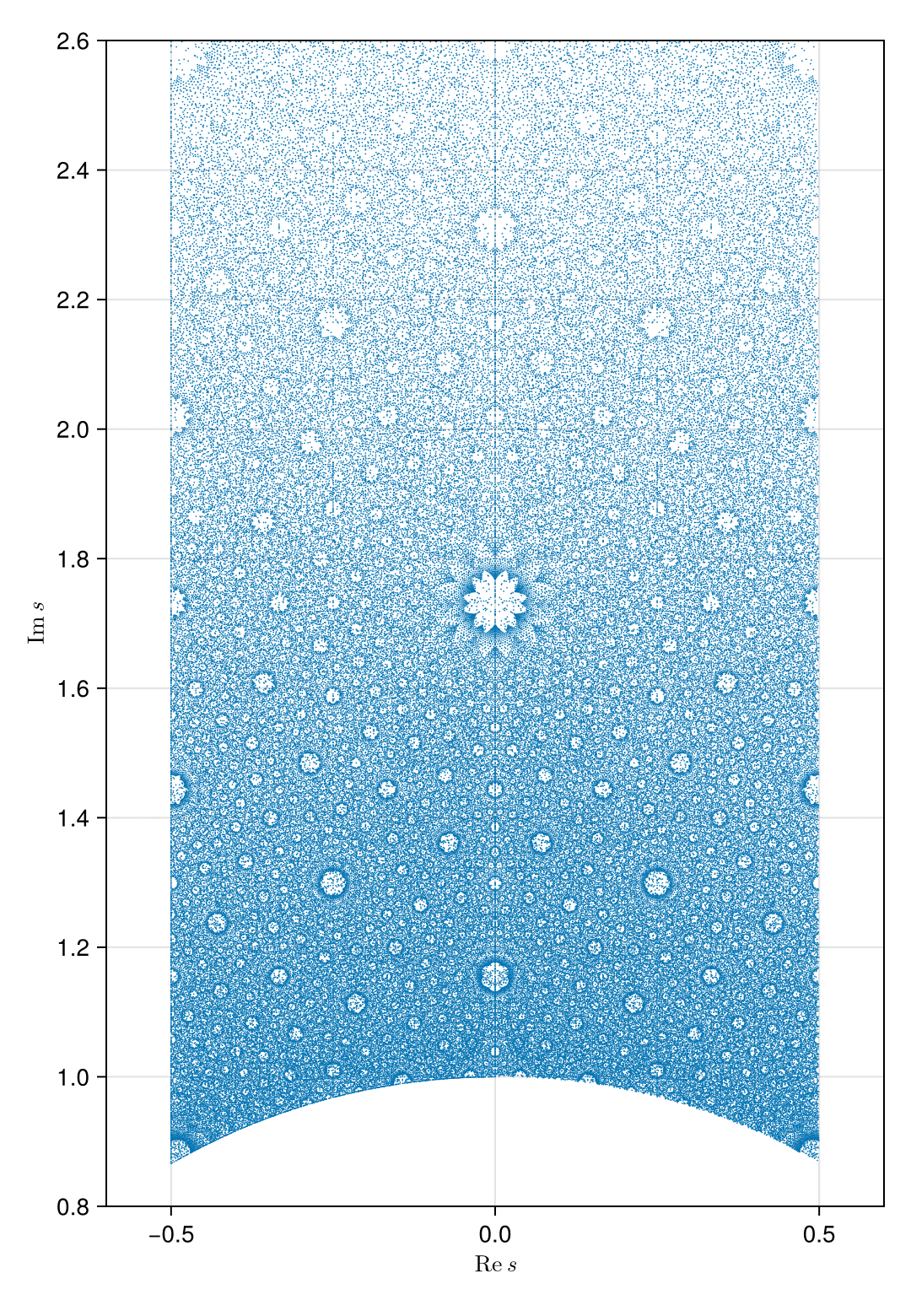}\\
        (b) Axio-dilaton $s$.
    \end{minipage}
    \caption{Vacuum values of (a) the complex structure modulus $u$, i.e., the roots of $R(u) = 0$, and (b) the axio-dilaton $s$, mapped to the fundamental domain of $SL(2,\mathbb{Z})$. Each flux ranges from $-50$ to $+50$. In this and the following scatter plots, unless stated otherwise, all points are drawn in the same color; the apparent variation in shade reflects the density of points.}
    \label{fig:box_50_us_distribution_orbifold}
\end{figure}

Figure~\ref{fig:box_50_us_distribution_orbifold}(a) shows the vacuum values of $u$, i.e., the roots of $R(u) = 0$,
and Fig.~\ref{fig:box_50_us_distribution_orbifold}(b) shows the corresponding values of $s$
given by the M\"obius transformation \eqref{eq:u_to_s},
where each flux ranges from $-50$ to $50$.
They resemble the roots of integer quadratic equations and their M\"obius images in Figs.~\ref{fig:starscape_roots_fund} and~\ref{fig:starscape_M2Z_orbit_fund}(b).

The axio-dilaton exhibits a distinctive distribution, with voids surrounding certain points. It has been shown in previous research \cite{Denef:2004ze,Furuta:2026dch} that the points at the centers of these voids are highly degenerate. In this subsection, we discuss which values of the axio-dilaton $s$ tend to occur more frequently in the flux scan.

For this purpose, it is convenient to normalize the common quadratic factor of $P(u)$ and $Q(u)$ to be primitive.
In this subsection, by abuse of notation, we denote by $A$, $B$, and $C$ the coefficients in Eq.~\eqref{eq:ABC_def} divided by $\gcd(A,B,C)$,
so that $R(u) = Au^2 + Bu + C$ with $\gcd(A,B,C) = 1$.
This normalization changes $D = B^2 - 4AC$ only by a square factor and does not change the field $\mathbb{Q}(\sqrt{D})$.
Since $R(u)$ is primitive, Gauss's lemma implies that $a$, $b$, $c$, and $d$ in Eqs.~\eqref{eq:RR_factorized} and \eqref{eq:NSNS_factorized} are integers,
and Eq.~\eqref{eq:coeffs_and_fluxes_cond} gives
\begin{align}
    (m_0, m, e, e_0) = \Big(Aa, \frac{Ba+Ab}{3}, \frac{Ca+Bb}{3}, Cb\Big).
\end{align}
Since $m$ and $e$ take integer values, the following conditions must hold.
\begin{align}
  \begin{pmatrix}
      B & A\\
      C & B
  \end{pmatrix}
  \begin{pmatrix}a\\b\end{pmatrix}
  \equiv\begin{pmatrix}0\\0\end{pmatrix}\pmod{3}.
\end{align}
The determinant of this matrix is given by
\begin{align}
  \det
  \begin{pmatrix}
      B & A\\
      C & B
  \end{pmatrix}
  =B^2-AC\equiv B^2-4AC=D\pmod{3}.
\end{align}
Since $\gcd(A,B,C) = 1$, at least one of $A,B,C$ is nonzero modulo 3. Hence the matrix has rank at least one. We consider the following two cases.
\begin{enumerate}
    \item[Case 1.] \textbf{$3\mid D$}\\
    In this case, the determinant vanishes and the matrix has rank one. Hence, by applying suitable elementary operations, we can bring the matrix to the form
    \begin{align}
        \begin{pmatrix}
            \alpha & \beta\\
            0 & 0
        \end{pmatrix}
        \begin{pmatrix}
            a\\
            b
        \end{pmatrix}
        \equiv
        \begin{pmatrix}
            0 \\
            0
        \end{pmatrix}\pmod3, \quad \alpha, \beta\in \{ 1,2\}.
    \end{align}
    Therefore, $(a,b)$ must be a pair of integers satisfying the following equation.
    \begin{align}
        \alpha a + \beta b \equiv 0\pmod3.
    \end{align}
    \item[Case 2.] \textbf{$3\nmid D$}\\
    In this case, the determinant has nonzero value and the matrix has rank two. Hence applying suitable elementary operations, we can bring the matrix to the form
    \begin{align}
        \begin{pmatrix}
            \alpha & 0\\
            0 & \beta
        \end{pmatrix}
        \begin{pmatrix}
            a\\
            b
        \end{pmatrix}
        \equiv
        \begin{pmatrix}
            0 \\
            0
        \end{pmatrix}\pmod3, \quad \alpha, \beta\in \{ 1,2\}.
    \end{align}
    Therefore, both $a$ and $b$ must be multiples of $3$.
\end{enumerate}
The condition on $(a,b)$ in Case 2 is more restrictive than that in Case 1. This suggests that points whose discriminant $D$ is divisible by $3$ should occur more frequently in the flux scan. Since $u$ and $s$ are related by a M\"obius transformation with rational coefficients, they generate the same imaginary quadratic field. Thus, if $u$ lies in $\mathbb{Q}(\sqrt{-3})$ or $\mathbb{Q}(\sqrt{-6})$, for example, so does the corresponding value of $s$. Indeed, such values of $s$ are concentrated at the centers of the voids. This observation is consistent with the fact that the closer a point lies to the center of a void, the greater its degeneracy. To quantify the difference between the two cases, we compare the indices of the two sublattices of $\mathbb{Z}^2$ defined by the respective conditions on $(a,b)$.

Let $\Lambda_R$ denote the set of integer pairs $(a,b)$ satisfying the conditions $C_1(a,b), ..., C_n(a,b)$, that is,
\begin{align}
    \Lambda_R = \{ (a,b)\in \mathbb{Z}^2\ |\ C_i(a,b){\rm \ holds\ for\ all\ } i = 1,...,n \}.
\end{align}
Since $\Lambda_R$ is a subgroup of $\mathbb{Z}^2$, its index in $\mathbb{Z}^2$ is well defined and is denoted by $[\mathbb{Z}^2 : \Lambda_R]$. If the congruence conditions on $(a,b)$ impose $r$ linearly independent constraints modulo $3$, then $[\mathbb{Z}^2 : \Lambda_R] = 3^r$. Thus in the two cases considered above, we obtain
\begin{align}
  [\mathbb{Z}^2:\Lambda_R]
  =\begin{cases}
    3,&3\mid D,\\
    9,&3\nmid D.
  \end{cases}
\end{align}
The smaller lattice index in Case 1 reflects the weaker constraint on $(a,b)$. The density of admissible integer pairs is therefore higher in Case 1 than in Case 2, suggesting that the corresponding points occur more frequently in the plot. Note that this comparison of densities is independent of the chosen flux range, although the actual number of occurrences depends on that range. A similar argument applies to Eqs.~\eqref{eq:NSNS_factorized} and~\eqref{eq:Q}.

\begin{figure}
    \centering
    \includegraphics[width=0.95\linewidth]{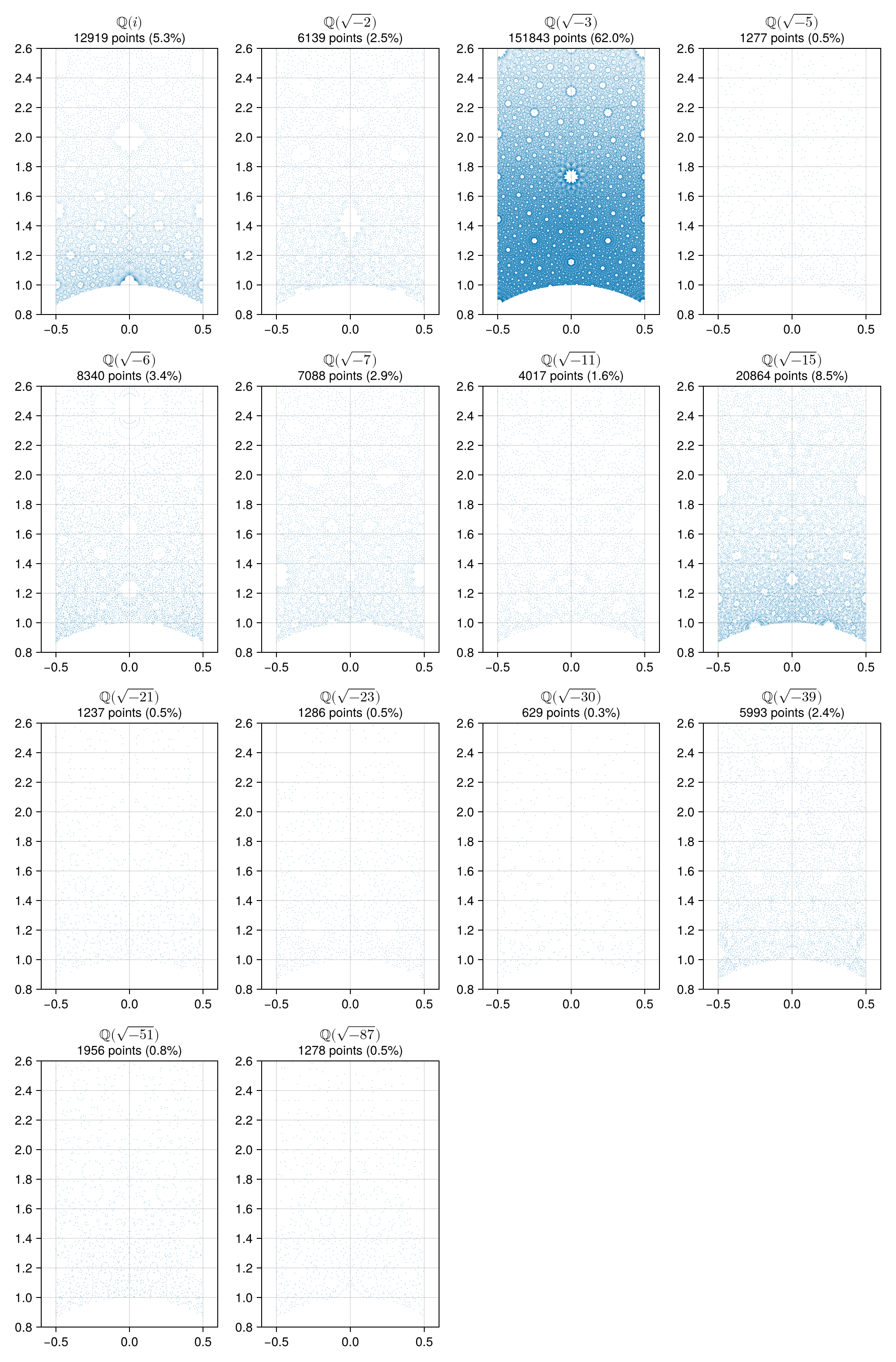}
    \caption{Values of the axio-dilaton $s$ in Fig.~\ref{fig:box_50_us_distribution_orbifold}(b), sorted by the imaginary quadratic field $\mathbb{Q}(\sqrt{-m})$ they belong to. Each panel shows the number of points and its fraction of all values of $s$.}
    \label{fig:box_50_quadratic_fields}
\end{figure}

Figure~\ref{fig:box_50_quadratic_fields} shows the points in each imaginary quadratic field, including $\mathbb{Q}(\sqrt{-3})$, $\mathbb{Q}(\sqrt{-5})$, and $\mathbb{Q}(\sqrt{-6})$, plotted under the same condition as in Fig.~\ref{fig:box_50_us_distribution_orbifold}(b). Comparing these figures, we see that the points in $\mathbb{Q}(\sqrt{-3})$ indeed largely determine the overall shape of the axio-dilaton distribution and points in $\mathbb{Q}(\sqrt{-6})$ are more prominent than those in $\mathbb{Q}(\sqrt{-5})$.
Each panel collects the points of all discriminants $D = f^2 d_K$ in the field. For the patterns generated from a single base point, see Fig.~\ref{fig:starscape_M2Z_orbit_fund_CM}.
Quantitatively, $\mathbb{Q}(\sqrt{-3})$ accounts for about 60\% of the points under both truncations, followed by $\mathbb{Q}(\sqrt{-15})$, another field with $3 \mid D$ (Table~\ref{tab:s_fields_ratio}).

In section \ref{sec:Hecke} and Appendix~\ref{app:hecke} we  show that all the vacua with a fixed $D$ of $\mathbb{Q}(D)$ can be related by the Hecke correspondence.

\subsection{$N_{\rm flux}$ truncation }

So far, we have analyzed the vacuum structure using the box truncation \eqref{eq:box}.
It is convenient to study mathematical structure such as the Farey sequence.
On the other hand, it is reasonable to truncate by $N_{\rm flux}$ from the viewpoint of the tadpole cancellation condition.
Here, we study the truncation by $N_{\rm flux}$.

In terms of the primitive $R(u)$ used in the previous subsection, the flux-induced D3-brane charge reads
\begin{align}
    N_{\rm flux} = \frac{(bc - ad)\,|D|}{3}.
\end{align}
Since $N_{\rm flux}$ is invariant under $SL(2,\mathbb{Z})_u \times SL(2,\mathbb{Z})_s$, we count the vacua modulo these dualities:
we take $u$ in the fundamental domain and the matrix $\spmqty{-a & -b \\ c & d}$ in the upper triangular form $\spmqty{a' & b' \\ 0 & d'}$ with $0 \leq b' < d'$, as in Appendix~\ref{app:starscapes}.
This truncation is thus a determinant cutoff weighted by $|D|$.

\begin{figure}
    \centering
    \begin{minipage}{0.48\linewidth}
        \centering
        \includegraphics[width=\linewidth]{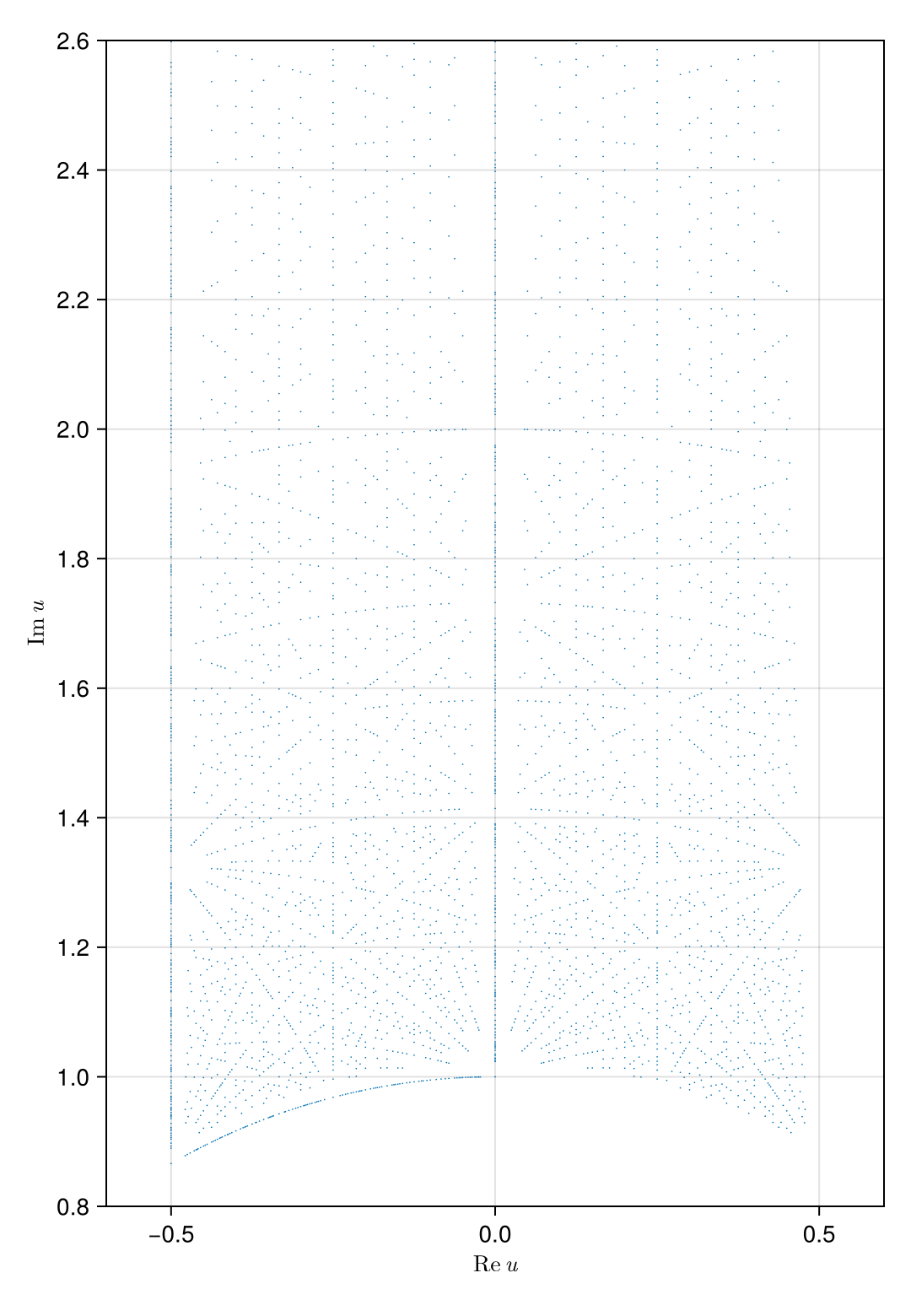}\\
        (a) Complex structure modulus $u$.
    \end{minipage}
    \hfill
    \begin{minipage}{0.48\linewidth}
        \centering
        \includegraphics[width=\linewidth]{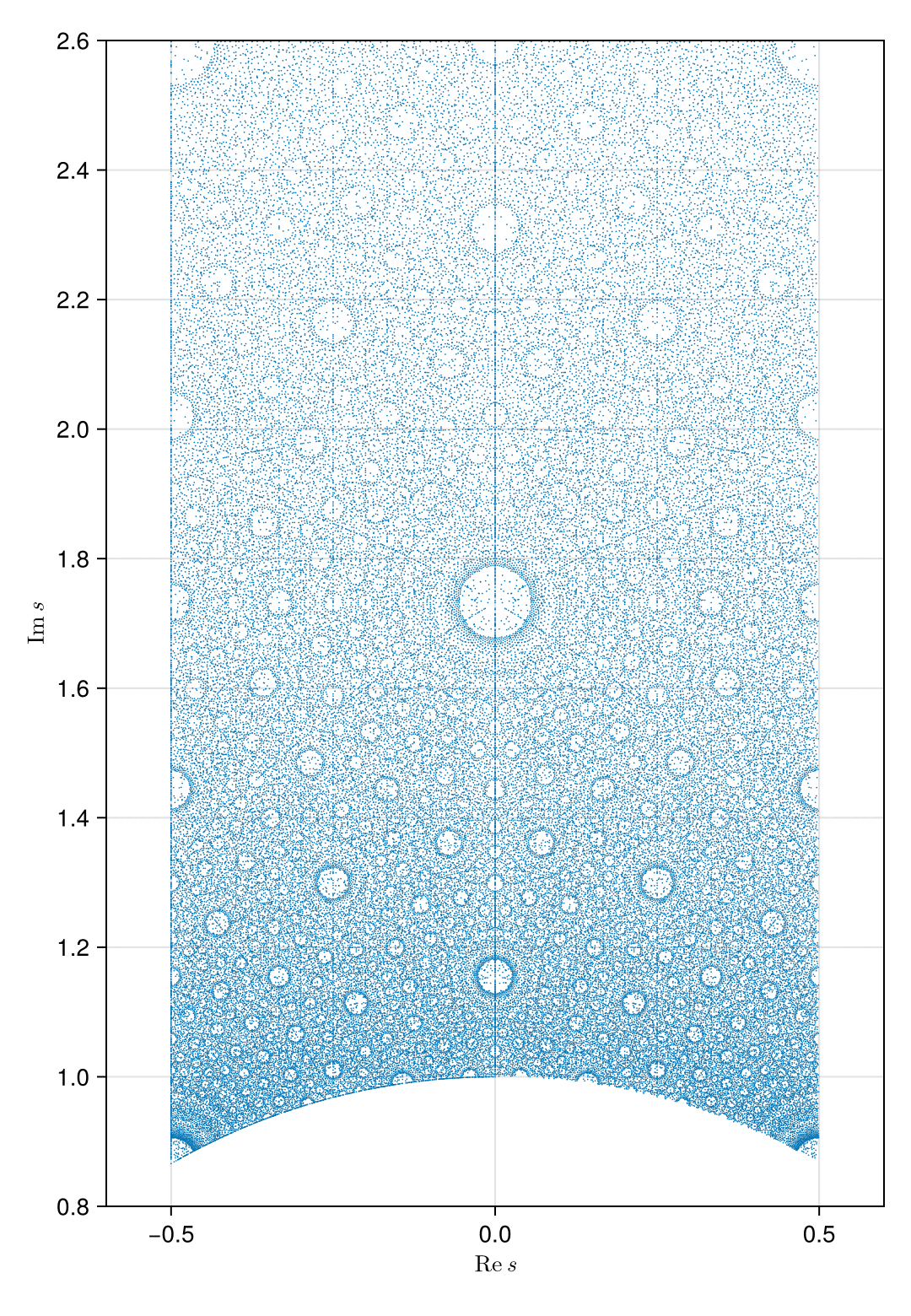}\\
        (b) Axio-dilaton $s$.
    \end{minipage}
    \caption{Vacuum values of (a) the complex structure modulus $u$, i.e., the roots of $R(u) = 0$, and (b) the axio-dilaton $s$, mapped to the fundamental domain of $SL(2,\mathbb{Z})$. The fluxes satisfy $N_{\rm flux} \le 2000$ and are counted modulo $SL(2,\mathbb{Z})_u \times SL(2,\mathbb{Z})_s$.}
    \label{fig:Nflux_2000_us_distribution_orbifold}
\end{figure}

\begin{figure}
    \centering
    \includegraphics[width=0.95\linewidth]{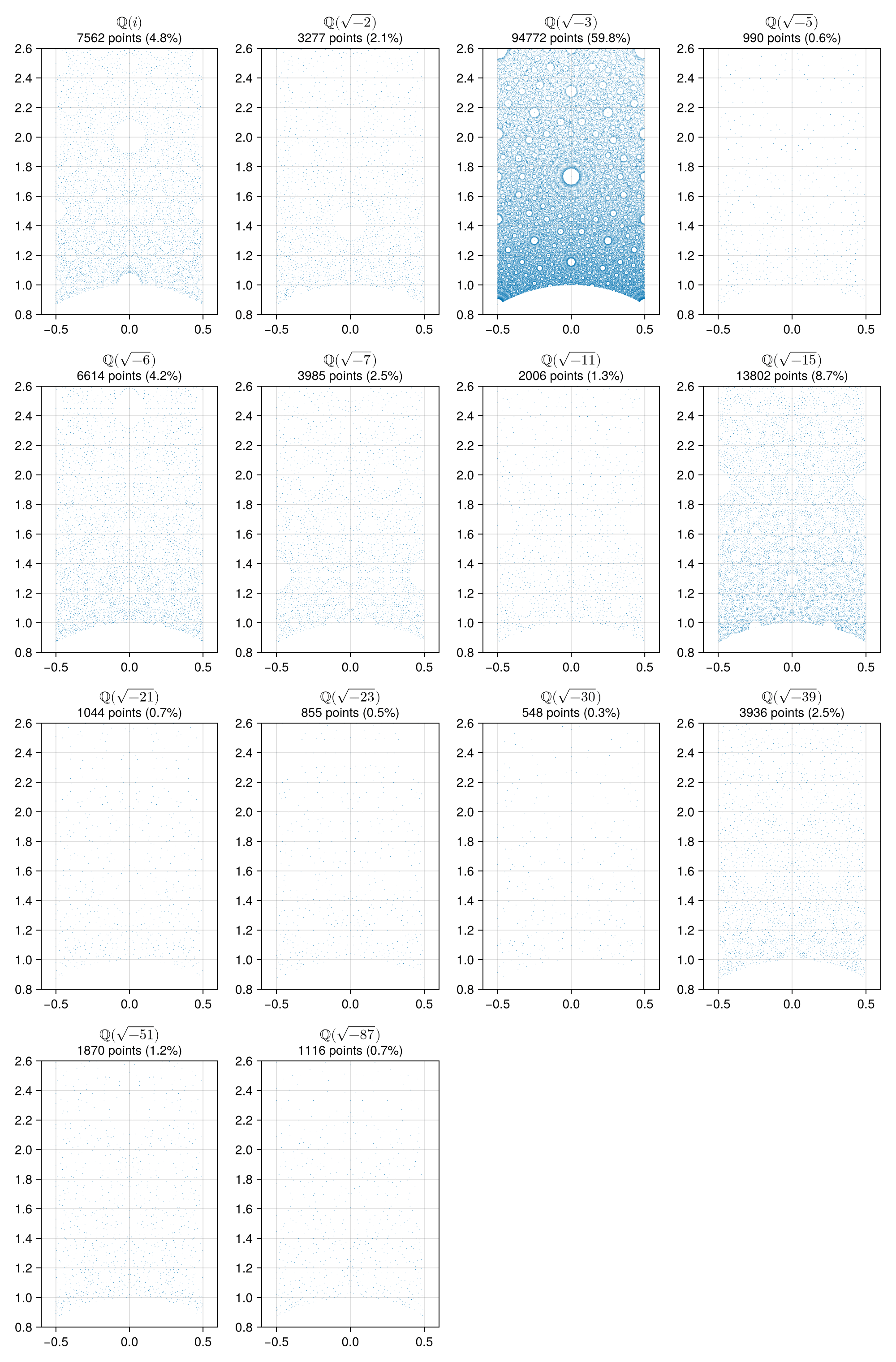}
    \caption{Values of the axio-dilaton $s$ in Fig.~\ref{fig:Nflux_2000_us_distribution_orbifold}(b), sorted by the imaginary quadratic field $\mathbb{Q}(\sqrt{-m})$ they belong to. Each panel shows the number of points and its fraction of all values of $s$.}
    \label{fig:Nflux_2000_quadratic_fields}
\end{figure}

Figures~\ref{fig:Nflux_2000_us_distribution_orbifold} and \ref{fig:Nflux_2000_quadratic_fields} show the vacuum values with $N_{\rm flux} \leq 2000$, chosen so that the numbers of points are comparable to those obtained with the box truncation with $N = 50$.
The voids appear around the same points as in Fig.~\ref{fig:box_50_us_distribution_orbifold}(b), and the points in $\mathbb{Q}(\sqrt{-6})$ are again more prominent than those in $\mathbb{Q}(\sqrt{-5})$,
which confirms that the lattice-index argument does not depend on the truncation.
The voids are rounder than in the box truncation, as in the determinant cutoff of Fig.~\ref{fig:starscape_hecke_fund}(b).

Table~\ref{tab:N_flux_degeneracy_orientifold} shows values of $N_{\rm flux}$ and degeneracies, which are obtained by the box truncation for ${\rm Re }u=0$ and $N\leq 9$.
As an example, let us examine the case with $N=9$.
The largest value, $N_{\rm flux}=216$ is obtained when $({\rm Im}~u)^2=1/3, 1, 3$.
Note that $(\Im u)^2=1/3$ and 3 are minimum and maximum when $N=9$.
In addition, when $({\rm Im}~u)^2=1$, the highest degeneracy is realized.
The second-largest value, $N_{\rm flux}=204$ is obtained when $({\rm Im}~u)^2=1/3$ and 3.
The third-largest value, $N_{\rm flux}=192$ is obtained when 
$({\rm Im}~u)^2=1/3,3/8,2/3,3/4,4/3,3/2,8/3,3$.
That suggests a behavior truncated by $N_{\rm flux}$.
Some combinations of fluxes leading to larger and smaller values of $(\Im u)^2$ can be truncated.
That can be expected.
In addition, some combinations of fluxes leading to values $({\rm Im}~u)^2$ with higher degeneracies and values near those tend to be truncated. 
Similar behaviors can be seen for $N>9$ as shown in Appendix \ref{app:Nflux}.

\begin{longtable}{ccp{0.8\linewidth}}
    \caption{Values of $N_{\rm flux}$ and their degeneracies for each value of $(\Im u)^2$, among the non-degenerate solutions with $\Re u = 0$.}
    \label{tab:N_flux_degeneracy_orientifold}\\ \hline
    $N$ & $(\Im u)^2$ & $N_{\rm flux}$ (degeneracy) \\ \hline
    \endfirsthead
    \hline
    $N$ & $(\Im u)^2$ & $N_{\rm flux}$ (degeneracy) \\ \hline
    \endhead
    \hline
    \endlastfoot
    1 & \(\varnothing\) & \\
    2 & \(\varnothing\) & \\
    3 & \(1\) & \(12_{(20)}\), \(24_{(4)}\) \\
    4 & \(1\) & \(12_{(20)}\), \(24_{(4)}\) \\
    5 & \(1\) & \(12_{(20)}\), \(24_{(4)}\) \\
    6 & \(\frac{1}{2}\) & \(24_{(36)}\), \(48_{(32)}\), \(72_{(8)}\),
    \(96_{(4)}\) \\
    6 & \(1\) & \(12_{(52)}\), \(24_{(92)}\), \(36_{(24)}\), \(48_{(52)}\),
    \(60_{(8)}\), \(72_{(16)}\), \(96_{(4)}\) \\
    6 & \(2\) & \(24_{(36)}\), \(48_{(32)}\), \(72_{(8)}\), \(96_{(4)}\) \\
    7 & \(\frac{1}{2}\) & \(24_{(36)}\), \(48_{(32)}\), \(72_{(8)}\),
    \(96_{(4)}\) \\
    7 & \(1\) & \(12_{(52)}\), \(24_{(92)}\), \(36_{(24)}\), \(48_{(52)}\),
    \(60_{(8)}\), \(72_{(16)}\), \(96_{(4)}\) \\
    7 & \(2\) & \(24_{(36)}\), \(48_{(32)}\), \(72_{(8)}\), \(96_{(4)}\) \\
    8 & \(\frac{1}{2}\) & \(24_{(36)}\), \(48_{(32)}\), \(72_{(8)}\),
    \(96_{(4)}\) \\
    8 & \(1\) & \(12_{(52)}\), \(24_{(92)}\), \(36_{(24)}\), \(48_{(52)}\),
    \(60_{(8)}\), \(72_{(16)}\), \(96_{(4)}\) \\
    8 & \(2\) & \(24_{(36)}\), \(48_{(32)}\), \(72_{(8)}\), \(96_{(4)}\) \\
    9 & \(\frac{1}{3}\) & \(12_{(148)}\), \(24_{(144)}\), \(36_{(140)}\),
    \(48_{(136)}\), \(60_{(132)}\), \(72_{(128)}\), \(84_{(124)}\),
    \(96_{(120)}\), \(108_{(116)}\), \(120_{(36)}\), \(132_{(32)}\),
    \(144_{(28)}\), \(156_{(24)}\), \(168_{(20)}\), \(180_{(16)}\),
    \(192_{(12)}\), \(204_{(8)}\), \(216_{(4)}\) \\
    9 & \(\frac{3}{8}\) & \(96_{(20)}\), \(192_{(4)}\) \\
    9 & \(\frac{3}{7}\) & \(84_{(20)}\), \(168_{(4)}\) \\
    9 & \(\frac{1}{2}\) & \(24_{(52)}\), \(48_{(48)}\), \(72_{(44)}\),
    \(96_{(12)}\), \(120_{(8)}\), \(144_{(4)}\) \\
    9 & \(\frac{3}{5}\) & \(60_{(20)}\), \(120_{(4)}\) \\
    9 & \(\frac{2}{3}\) & \(24_{(68)}\), \(48_{(64)}\), \(72_{(60)}\),
    \(96_{(56)}\), \(120_{(16)}\), \(144_{(12)}\), \(168_{(8)}\),
    \(192_{(4)}\) \\
    9 & \(\frac{3}{4}\) & \(48_{(36)}\), \(96_{(32)}\), \(144_{(8)}\),
    \(192_{(4)}\) \\
    9 & \(1\) & \(12_{(116)}\), \(24_{(156)}\), \(36_{(176)}\),
    \(48_{(116)}\), \(60_{(64)}\), \(72_{(152)}\), \(84_{(48)}\),
    \(96_{(44)}\), \(108_{(84)}\), \(120_{(24)}\), \(132_{(16)}\),
    \(144_{(32)}\), \(156_{(8)}\), \(180_{(16)}\), \(216_{(4)}\) \\
    9 & \(\frac{4}{3}\) & \(48_{(36)}\), \(96_{(32)}\), \(144_{(8)}\),
    \(192_{(4)}\) \\
    9 & \(\frac{3}{2}\) & \(24_{(68)}\), \(48_{(64)}\), \(72_{(60)}\),
    \(96_{(56)}\), \(120_{(16)}\), \(144_{(12)}\), \(168_{(8)}\),
    \(192_{(4)}\) \\
    9 & \(\frac{5}{3}\) & \(60_{(20)}\), \(120_{(4)}\) \\
    9 & \(2\) & \(24_{(52)}\), \(48_{(48)}\), \(72_{(44)}\), \(96_{(12)}\),
    \(120_{(8)}\), \(144_{(4)}\) \\
    9 & \(\frac{7}{3}\) & \(84_{(20)}\), \(168_{(4)}\) \\
    9 & \(\frac{8}{3}\) & \(96_{(20)}\), \(192_{(4)}\) \\
    9 & \(3\) & \(12_{(148)}\), \(24_{(144)}\), \(36_{(140)}\),
    \(48_{(136)}\), \(60_{(132)}\), \(72_{(128)}\), \(84_{(124)}\),
    \(96_{(120)}\), \(108_{(116)}\), \(120_{(36)}\), \(132_{(32)}\),
    \(144_{(28)}\), \(156_{(24)}\), \(168_{(20)}\), \(180_{(16)}\),
    \(192_{(12)}\), \(204_{(8)}\), \(216_{(4)}\) \\
\end{longtable}

\subsection{Hecke correspondence}
\label{sec:Hecke}

In Ref.~\cite{Furuta:2026dch}, we have shown that the modulus vacua are related by the Gauss composition laws and they have $\mathbb{Z}_N$ symmetries.
Here, we extend such analysis to the Hecke correspondence.

Let $p$ be a prime number. The Hecke correspondence $T_p$ associates to each point $[u]$ in the fundamental domain the $p+1$ points 
\begin{align}
    [pu],\ \Big[\frac{u}{p}\Big],\ \Big[\frac{u+1}{p}\Big],\ ...,\ \Big[\frac{u+p-1}{p}\Big]
\end{align}
counted with multiplicity. Here, $[z]$ denotes the equivalence class of $z$ in the upper half-plane under the action of modular transformation. Suppose that $u$ satisfies the following primitive quadratic equation:
\begin{align}
    Au^2 + Bu + C = 0,
\end{align}
where $\gcd(A,B,C) = 1$,
and let $D$ denote its discriminant.
\begin{align}
 D = B^2 - 4AC.
\end{align}
Each image of $[u]$ under the Hecke correspondence $T_p$ has discriminant $D$, $p^2D$, or $D/p^2$. For example, $v=pu$ satisfies
\begin{align}
    A\Big(\frac{v}{p}\Big)^2 + B\Big(\frac{v}{p}\Big) + C = 0.
\end{align}
Multiplying by the least power of $p$ needed to clear the denominators yields a primitive quadratic equation for $v$. Its discriminant is given by the following cases:
\begin{align}
  \begin{cases}
    D, \quad {\rm if\ } p\mid A {\ \rm and\ } (p^2\nmid A {\ \rm or \ } p\nmid B),\\
    p^2D, \quad {\rm if\ } p\nmid A,\\
    D/p^2, \quad {\rm if\ } p^2\mid A{\ \rm and\ } p\mid B.
  \end{cases}
\end{align}

\subsubsection{$p$-Hecke orbit}
The $p$-Hecke orbit of $[u]$ consists of $[u]$ and all points reachable from it by repeated application of $T_p$. Although the discriminant generally varies along a $p$-Hecke orbit, one can restrict to branches that preserve a fixed discriminant $D$. Under Gauss composition, the iterates of the chosen discriminant-preserving branch correspond to the elements of a cyclic subgroup of ${\rm Cl}(D)$.
\begin{align}
  [u] \xrightarrow{p} [u'] \xrightarrow{p} \cdots \xrightarrow{p} [u] \xrightarrow{p} \cdots .
\end{align}
As shown in Ref.~\cite{Furuta:2026dch}, 
the Gauss composition shows that a class group can contain distinct complex multiplication (CM) points related by a CP transformation of modulus $u \leftrightarrow -\bar u$ through the replacement $[A,B,C] \leftrightarrow [A,-B,C]$.
We therefore expect some Hecke orbits at fixed discriminant to contain such CP-conjugate pairs.

\begin{figure}
  \centering
  \includegraphics[width=0.8\linewidth]{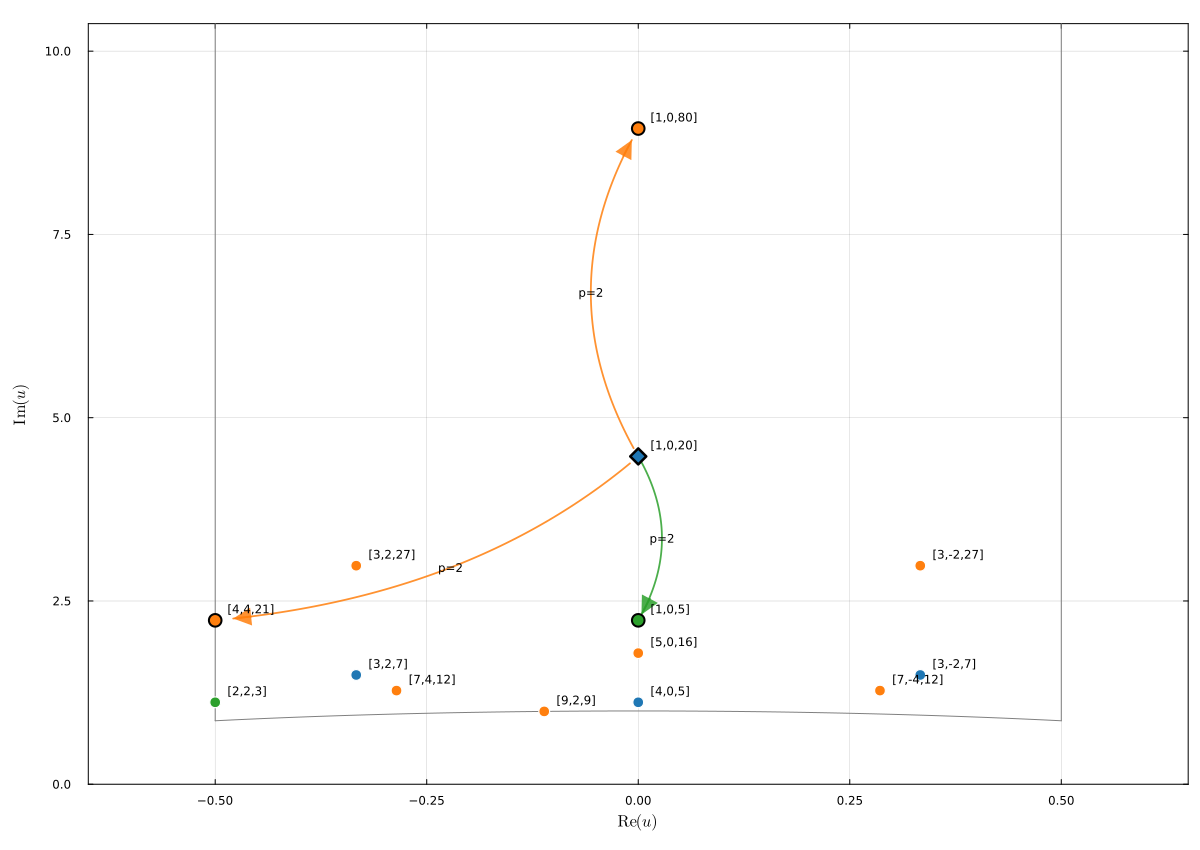}
  \caption{Plot of the images of the CM point $[1,0,20]$ under one step of the Hecke correspondence $T_2$, along with the points in corresponding class groups, displayed in a single fundamental domain.}
  \label{fig:hecke_orbit_overlay}
\end{figure}

\begin{figure}
  \centering
  \includegraphics[width=1\linewidth]{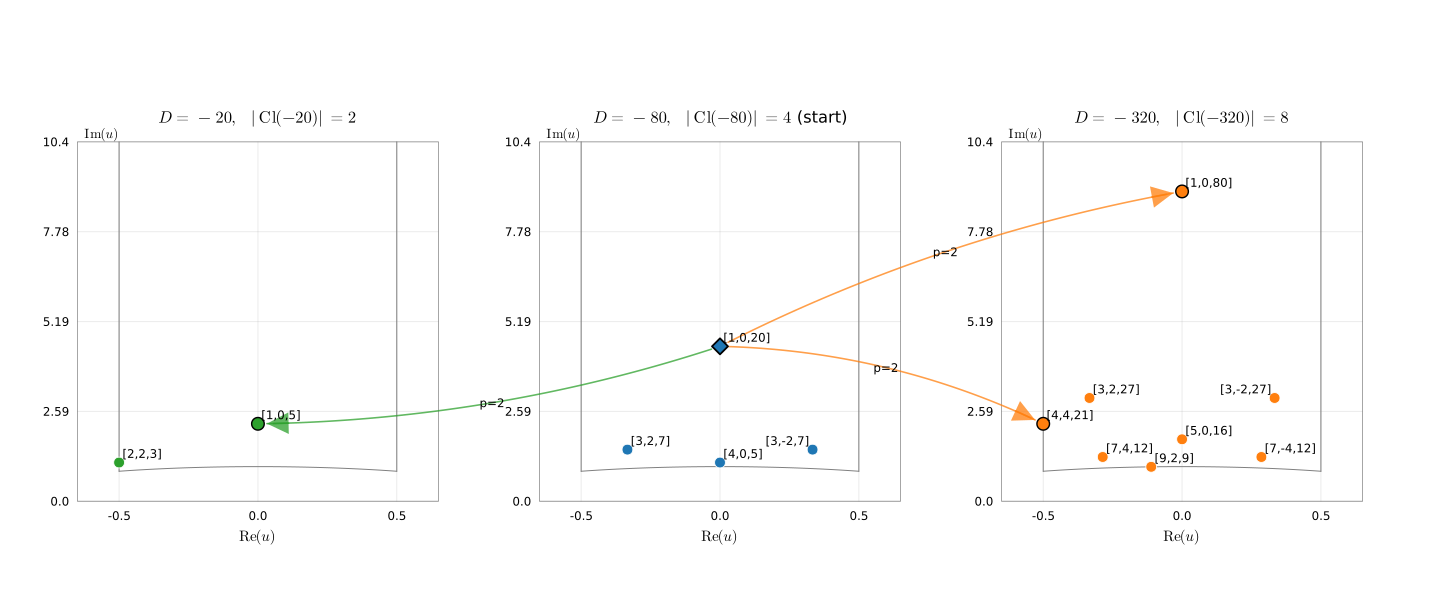}
  \caption{Plot of the images of the CM point $[1,0,20]$ under one step of the Hecke correspondence $T_2$, along with the points in corresponding class groups, displayed in separate panels for each discriminant.}
  \label{fig:hecke_orbit_panels}
\end{figure}

Figures \ref{fig:hecke_orbit_overlay} and \ref{fig:hecke_orbit_panels}  show the CM points reached in one step from the CM point associated with the quadratic form $[A,B,C]=[1,0,20]$ of discriminant $D=-80$, in both the ascending and descending directions of the Hecke correspondence $T_2$.

As a supplementary discussion, we present the relation between $\Gamma_0(p)$ and the Hecke correspondence in Appendix~\ref{app:hecke}.
In Appendix~\ref{app:hecke} we also show that all the vacua with a fixed $D$ of $\mathbb{Q}(D)$ can be related by the Hecke correspondence.

\section{Calabi-Yau compactifications}
\label{sec:CY}

Here we study a simple Calabi-Yau model with a single complex structure modulus $u$.
As an illustrative example, we consider the mirror manifold of a complete intersection Calabi-Yau threefold with $h^{1,1}=1$.
The K\"ahler potential in the large complex structure regime is given by
\begin{equation}
    K = - \ln \left( \frac{i \kappa_{111}}{6} (u-\bar{u})^3 \right) - \ln (-i(s - \bar{s})),
\end{equation}
and the flux-induced superpotential is $W(u,s) =\kappa_{111} (P(u) + sQ(u))$ with
\begin{align}
    P(u) &= e_0 + e u + \frac12 m u^2 + \frac16 m_0 u^3, \label{eq:P_CY}\\
    Q(u) &= e'_0 + e' u + \frac12 m' u^2 + \frac16 m'_0 u^3. \label{eq:Q_CY}
\end{align}
There are several complete intersection Calabi-Yau threefolds with the triple intersection numbers, e.g., $\kappa_{111}=5,8,9,12, 16$ \cite{CICY}.
However, the value of $\kappa_{111}$ is irrelevant to our analysis.
We set $\kappa_{111}=1$.

The analysis proceeds in the same way as in the orientifold model.
The conditions $D_uW = D_sW = 0$ and $W = 0$ are again equivalent to
$P(u) = Q(u) = 0$ and $s = -P_u/Q_u$.
Eliminating the cubic terms, we obtain
\begin{align}
    R(u) \equiv m'_0 P(u) - m_0 Q(u) = \frac12 A u^2 + B u + C,
\end{align}
where
\begin{align}
    A = m'_0m - m_0m', \quad
    B = m'_0e - m_0e', \quad
    C = m'_0e_0 - m_0e'_0.
    \label{eq:ABC_def_CY}
\end{align}
In contrast to the orientifold model, $A$ and $B$ are not necessarily multiples of $3$,
while the coefficient of $u^2$ in $R(u)$ is halved.

Writing $P(u) = (au+b)R(u)$ and $Q(u) = (cu+d)R(u)$ and comparing the coefficients
with Eqs.~\eqref{eq:P_CY} and \eqref{eq:Q_CY}, we obtain
\begin{align}
    a = \frac{m_0}{3A}, \quad
    b = \frac{e_0}{C}, \quad
    c = \frac{m'_0}{3A}, \quad
    d = \frac{e'_0}{C},
\end{align}
and
\begin{align}
    \begin{cases}
        2Ba + Ab = m, \\
        Ca + Bb = e,
    \end{cases}
    \qq{and}
    \begin{cases}
        2Bc + Ad = m', \\
        Cc + Bd = e'.
    \end{cases}
    \label{eq:coeffs_and_fluxes_cond_CY}
\end{align}
Hence $P(u) = Q(u) = 0$ holds if and only if
\begin{align}
    \frac12 Au^2 + Bu + C = 0
    \qq{and}
    \begin{cases}
        2BC m_0 + 3A^2 e_0 = 3AC m, \\
        C^2 m_0 + 3AB e_0 = 3AC e, \\
        2BC m'_0 + 3A^2 e'_0 = 3AC m', \\
        C^2 m'_0 + 3AB e'_0 = 3AC e'.
    \end{cases}
\end{align}
The vacuum value of the complex structure modulus is
\begin{align}
    u = \frac{-B + i\sqrt{-D}}{A}, \quad D \equiv B^2 - 2AC < 0.
\end{align}

The relation between $s$ and $u$ is obtained from Eq.~\eqref{eq:u_to_s} by replacing $A \to 3A$,
\begin{align}
    s = -\frac{Cm_0u + 3Ae_0}{Cm'_0u + 3Ae'_0},
    \label{eq:u_to_s_CY}
\end{align}
whose determinant is $3AC^2$, so that
\begin{align}
    \Im s = \frac{3AC^2 \, \Im u}{|Cm'_0 u + 3Ae'_0|^2}.
\end{align}
Therefore, $\Im u > 0$ and $\Im s > 0$ require $A > 0$, and $D < 0$ implies $C > 0$.
Substituting the inverse transformation
$u = -3A(e'_0 s + e_0)/(C(m'_0 s + m_0))$ into $R(u) = 0$,
we find $\widetilde{A} s^2 + \widetilde{B} s + \widetilde{C} = 0$ with
\begin{align}
    \widetilde{A} &= 2C^3 m'^2_0 - 6ABC\, m'_0 e'_0 + 9A^3 e'^2_0, \\
    \widetilde{B} &= 2\left[2C^3 m_0 m'_0 - 3ABC\,(m_0 e'_0 + m'_0 e_0) + 9A^3 e_0 e'_0\right], \\
    \widetilde{C} &= 2C^3 m_0^2 - 6ABC\, m_0 e_0 + 9A^3 e_0^2.
\end{align}
Its discriminant is $\widetilde{B}^2 - 4\widetilde{A}\widetilde{C} = 36A^2C^4 D$,
and thus $u$ and $s$ belong to the same imaginary quadratic field $\mathbb{Q}(\sqrt{D})$
as in the orientifold model.

The flux-induced D3-brane charge $N_{\rm flux}$ is
\begin{align}
    N_{\rm flux} = (m'_0 e_0 - m_0 e'_0) + (me' - m'e).
\end{align}
Using Eq.~\eqref{eq:coeffs_and_fluxes_cond_CY} and $bc - ad = 1/(3A)$, we obtain
$me' - m'e = (AC - 2B^2)/(3A)$, and hence
\begin{align}
    N_{\rm flux} = C + \frac{AC - 2B^2}{3A} = -\frac{2D}{3A} = \frac{2A}{3}(\Im u)^2 > 0.
\end{align}

The CP transformation $(u,s) \to (-\bar{u}, -\bar{s})$ maps the fluxes
in the same way as in the orientifold model,
and the CP-invariant flux configurations are again given by Eq.~\eqref{eq:CP_preserving_flux}.
In both cases $B = \widetilde{B} = 0$, so that $u$ and $s$ are pure imaginary.

\paragraph{Farey structure.}
The analysis in Section~\ref{sec:Farey_orientifold} also applies to this model.
On the line $\Re u = 0$, i.e., $B = 0$, the flux relations give
\begin{align}
    \frac{C}{A} = \frac{e_0}{m} = \frac{3e}{m_0} = \frac{e'_0}{m'} = \frac{3e'}{m'_0},
\end{align}
where the expressions with vanishing denominators are omitted,
and the vacuum value of $u$ satisfies $(\Im u)^2 = |u|^2 = 2C/A$.
Thus, under the box truncation, we obtain
\begin{align}
    \{ (\Im u)^2 \mid \Re u = 0 \} = 2\left(\mathcal{F}_N \cap 3\mathcal{F}_N\right)
    = 2\mathcal{F}_N \cap 6\mathcal{F}_N ,
\end{align}
which we have confirmed numerically for $N \le 15$ as shown in  Table~\ref{tab:Imu_Farey_CY}. 
Note that Table~\ref{tab:Imu_Farey_CY} also includes solutions outside the large complex structure regime for the purpose of illustrating the Farey structure. The validity of these solutions beyond the large complex structure approximation is left for future work.
The flux-induced D3-brane charge $N_{\rm flux}$ on this line is again $N_{\rm flux} = 4C/3$.
For the CP-invariant fluxes, the relation \eqref{eq:u_to_s_CY} leads to
\begin{align}
    \Im s \cdot (\Im u)^3 = \left| \frac{6e_0}{m'_0} \right| \quad (\textrm{CP even}),
    \qquad
    \Im s \cdot (\Im u)^{-3} = \left| \frac{m_0}{6e'_0} \right| \quad (\textrm{CP odd}),
\end{align}
instead of Eq.~\eqref{eq:ImS_Imu3}.
In contrast to the orientifold model, the sets of these values for the CP-even and CP-odd fluxes
do not coincide.

\begin{longtable}{rp{0.88\linewidth}}
    \caption{Values of $(\Im u)^2$ on the line $\Re u = 0$ in the Calabi-Yau model under the box truncation $-N \le m_0, m, e, e_0, m'_0, m', e', e'_0 \le N$. The subscripts denote the degeneracies.}
    \label{tab:Imu_Farey_CY}\\ \hline
    $N$ & $(\Im u)^2~(\Re u = 0)$ \\ \hline
    \endfirsthead
    \hline
    $N$ & $(\Im u)^2~(\Re u = 0)$ \\ \hline
    \endhead
    \hline
    \endlastfoot
    $1$ & $\varnothing$ \\
    $2$ & $\varnothing$ \\
    $3$ & $2_{(168)}$, $3_{(24)}$, $4_{(24)}$, $6_{(168)}$ \\
    $4$ & $\frac{3}{2}_{(24)}$, $2_{(288)}$, $3_{(80)}$, $4_{(80)}$, $6_{(288)}$, $8_{(24)}$ \\
    $5$ & $\frac{6}{5}_{(24)}$, $\frac{3}{2}_{(24)}$, $2_{(440)}$, $3_{(80)}$, $4_{(80)}$, $6_{(440)}$, $8_{(24)}$, $10_{(24)}$ \\
    $6$ & $1_{(168)}$, $\frac{6}{5}_{(24)}$, $\frac{3}{2}_{(24)}$, $2_{(1896)}$, $\frac{12}{5}_{(24)}$, $3_{(520)}$, $4_{(520)}$, $5_{(24)}$, $6_{(1896)}$, $8_{(24)}$, $10_{(24)}$, $12_{(168)}$ \\
    $7$ & $\frac{6}{7}_{(24)}$, $1_{(168)}$, $\frac{6}{5}_{(24)}$, $\frac{3}{2}_{(24)}$, $\frac{12}{7}_{(24)}$, $2_{(2552)}$, $\frac{12}{5}_{(24)}$, $3_{(520)}$, $4_{(520)}$, $5_{(24)}$, $6_{(2552)}$, $7_{(24)}$, $8_{(24)}$, $10_{(24)}$, $12_{(168)}$, $14_{(24)}$ \\
    $8$ & $\frac{3}{4}_{(24)}$, $\frac{6}{7}_{(24)}$, $1_{(288)}$, $\frac{6}{5}_{(24)}$, $\frac{3}{2}_{(248)}$, $\frac{12}{7}_{(24)}$, $2_{(3296)}$, $\frac{12}{5}_{(24)}$, $3_{(880)}$, $4_{(880)}$, $5_{(24)}$, $6_{(3296)}$, $7_{(24)}$, $8_{(248)}$, $10_{(24)}$, $12_{(288)}$, $14_{(24)}$, $16_{(24)}$ \\
    $9$ & $\frac{2}{3}_{(168)}$, $\frac{3}{4}_{(24)}$, $\frac{6}{7}_{(24)}$, $1_{(288)}$, $\frac{6}{5}_{(24)}$, $\frac{4}{3}_{(168)}$, $\frac{3}{2}_{(248)}$, $\frac{12}{7}_{(24)}$, $2_{(8344)}$, $\frac{9}{4}_{(24)}$, $\frac{12}{5}_{(24)}$, $\frac{18}{7}_{(24)}$, $\frac{8}{3}_{(80)}$, $3_{(1792)}$, $\frac{10}{3}_{(24)}$, $\frac{18}{5}_{(24)}$, $4_{(1792)}$, $\frac{9}{2}_{(80)}$, $\frac{14}{3}_{(24)}$, $5_{(24)}$, $\frac{16}{3}_{(24)}$, $6_{(8344)}$, $7_{(24)}$, $8_{(248)}$, $9_{(168)}$, $10_{(24)}$, $12_{(288)}$, $14_{(24)}$, $16_{(24)}$, $18_{(168)}$ \\
    $10$ & $\frac{3}{5}_{(24)}$, $\frac{2}{3}_{(168)}$, $\frac{3}{4}_{(24)}$, $\frac{6}{7}_{(24)}$, $1_{(440)}$, $\frac{6}{5}_{(248)}$, $\frac{4}{3}_{(168)}$, $\frac{3}{2}_{(248)}$, $\frac{12}{7}_{(24)}$, $\frac{9}{5}_{(24)}$, $2_{(10232)}$, $\frac{9}{4}_{(24)}$, $\frac{12}{5}_{(80)}$, $\frac{18}{7}_{(24)}$, $\frac{8}{3}_{(80)}$, $3_{(2728)}$, $\frac{10}{3}_{(80)}$, $\frac{18}{5}_{(80)}$, $4_{(2728)}$, $\frac{9}{2}_{(80)}$, $\frac{14}{3}_{(24)}$, $5_{(80)}$, $\frac{16}{3}_{(24)}$, $6_{(10232)}$, $\frac{20}{3}_{(24)}$, $7_{(24)}$, $8_{(248)}$, $9_{(168)}$, $10_{(248)}$, $12_{(440)}$, $14_{(24)}$, $16_{(24)}$, $18_{(168)}$, $20_{(24)}$ \\
    $11$ & $\frac{6}{11}_{(24)}$, $\frac{3}{5}_{(24)}$, $\frac{2}{3}_{(168)}$, $\frac{3}{4}_{(24)}$, $\frac{6}{7}_{(24)}$, $1_{(440)}$, $\frac{12}{11}_{(24)}$, $\frac{6}{5}_{(248)}$, $\frac{4}{3}_{(168)}$, $\frac{3}{2}_{(248)}$, $\frac{18}{11}_{(24)}$, $\frac{12}{7}_{(24)}$, $\frac{9}{5}_{(24)}$, $2_{(12320)}$, $\frac{9}{4}_{(24)}$, $\frac{12}{5}_{(80)}$, $\frac{18}{7}_{(24)}$, $\frac{8}{3}_{(80)}$, $3_{(2728)}$, $\frac{10}{3}_{(80)}$, $\frac{18}{5}_{(80)}$, $4_{(2728)}$, $\frac{9}{2}_{(80)}$, $\frac{14}{3}_{(24)}$, $5_{(80)}$, $\frac{16}{3}_{(24)}$, $6_{(12320)}$, $\frac{20}{3}_{(24)}$, $7_{(24)}$, $\frac{22}{3}_{(24)}$, $8_{(248)}$, $9_{(168)}$, $10_{(248)}$, $11_{(24)}$, $12_{(440)}$, $14_{(24)}$, $16_{(24)}$, $18_{(168)}$, $20_{(24)}$, $22_{(24)}$ \\
    $12$ & $\frac{1}{2}_{(168)}$, $\frac{6}{11}_{(24)}$, $\frac{3}{5}_{(24)}$, $\frac{2}{3}_{(288)}$, $\frac{3}{4}_{(24)}$, $\frac{6}{7}_{(24)}$, $1_{(1896)}$, $\frac{12}{11}_{(24)}$, $\frac{6}{5}_{(248)}$, $\frac{4}{3}_{(288)}$, $\frac{3}{2}_{(1056)}$, $\frac{18}{11}_{(24)}$, $\frac{12}{7}_{(24)}$, $\frac{9}{5}_{(24)}$, $2_{(24368)}$, $\frac{24}{11}_{(24)}$, $\frac{9}{4}_{(24)}$, $\frac{12}{5}_{(248)}$, $\frac{5}{2}_{(80)}$, $\frac{18}{7}_{(24)}$, $\frac{8}{3}_{(168)}$, $3_{(6432)}$, $\frac{10}{3}_{(80)}$, $\frac{24}{7}_{(24)}$, $\frac{7}{2}_{(24)}$, $\frac{18}{5}_{(80)}$, $4_{(6432)}$, $\frac{9}{2}_{(168)}$, $\frac{14}{3}_{(24)}$, $\frac{24}{5}_{(80)}$, $5_{(248)}$, $\frac{16}{3}_{(24)}$, $\frac{11}{2}_{(24)}$, $6_{(24368)}$, $\frac{20}{3}_{(24)}$, $7_{(24)}$, $\frac{22}{3}_{(24)}$, $8_{(1056)}$, $9_{(288)}$, $10_{(248)}$, $11_{(24)}$, $12_{(1896)}$, $14_{(24)}$, $16_{(24)}$, $18_{(288)}$, $20_{(24)}$, $22_{(24)}$, $24_{(168)}$ \\
    $13$ & $\frac{6}{13}_{(24)}$, $\frac{1}{2}_{(168)}$, $\frac{6}{11}_{(24)}$, $\frac{3}{5}_{(24)}$, $\frac{2}{3}_{(288)}$, $\frac{3}{4}_{(24)}$, $\frac{6}{7}_{(24)}$, $\frac{12}{13}_{(24)}$, $1_{(1896)}$, $\frac{12}{11}_{(24)}$, $\frac{6}{5}_{(248)}$, $\frac{4}{3}_{(288)}$, $\frac{18}{13}_{(24)}$, $\frac{3}{2}_{(1056)}$, $\frac{18}{11}_{(24)}$, $\frac{12}{7}_{(24)}$, $\frac{9}{5}_{(24)}$, $\frac{24}{13}_{(24)}$, $2_{(28496)}$, $\frac{24}{11}_{(24)}$, $\frac{9}{4}_{(24)}$, $\frac{12}{5}_{(248)}$, $\frac{5}{2}_{(80)}$, $\frac{18}{7}_{(24)}$, $\frac{8}{3}_{(168)}$, $3_{(6432)}$, $\frac{10}{3}_{(80)}$, $\frac{24}{7}_{(24)}$, $\frac{7}{2}_{(24)}$, $\frac{18}{5}_{(80)}$, $4_{(6432)}$, $\frac{9}{2}_{(168)}$, $\frac{14}{3}_{(24)}$, $\frac{24}{5}_{(80)}$, $5_{(248)}$, $\frac{16}{3}_{(24)}$, $\frac{11}{2}_{(24)}$, $6_{(28496)}$, $\frac{13}{2}_{(24)}$, $\frac{20}{3}_{(24)}$, $7_{(24)}$, $\frac{22}{3}_{(24)}$, $8_{(1056)}$, $\frac{26}{3}_{(24)}$, $9_{(288)}$, $10_{(248)}$, $11_{(24)}$, $12_{(1896)}$, $13_{(24)}$, $14_{(24)}$, $16_{(24)}$, $18_{(288)}$, $20_{(24)}$, $22_{(24)}$, $24_{(168)}$, $26_{(24)}$ \\
    $14$ & $\frac{3}{7}_{(24)}$, $\frac{6}{13}_{(24)}$, $\frac{1}{2}_{(168)}$, $\frac{6}{11}_{(24)}$, $\frac{3}{5}_{(24)}$, $\frac{2}{3}_{(288)}$, $\frac{3}{4}_{(24)}$, $\frac{6}{7}_{(248)}$, $\frac{12}{13}_{(24)}$, $1_{(2552)}$, $\frac{12}{11}_{(24)}$, $\frac{6}{5}_{(248)}$, $\frac{9}{7}_{(24)}$, $\frac{4}{3}_{(288)}$, $\frac{18}{13}_{(24)}$, $\frac{3}{2}_{(1056)}$, $\frac{18}{11}_{(24)}$, $\frac{12}{7}_{(248)}$, $\frac{9}{5}_{(24)}$, $\frac{24}{13}_{(24)}$, $2_{(32928)}$, $\frac{24}{11}_{(24)}$, $\frac{9}{4}_{(24)}$, $\frac{12}{5}_{(248)}$, $\frac{5}{2}_{(80)}$, $\frac{18}{7}_{(80)}$, $\frac{8}{3}_{(168)}$, $3_{(8640)}$, $\frac{10}{3}_{(80)}$, $\frac{24}{7}_{(80)}$, $\frac{7}{2}_{(80)}$, $\frac{18}{5}_{(80)}$, $4_{(8640)}$, $\frac{9}{2}_{(168)}$, $\frac{14}{3}_{(80)}$, $\frac{24}{5}_{(80)}$, $5_{(248)}$, $\frac{16}{3}_{(24)}$, $\frac{11}{2}_{(24)}$, $6_{(32928)}$, $\frac{13}{2}_{(24)}$, $\frac{20}{3}_{(24)}$, $7_{(248)}$, $\frac{22}{3}_{(24)}$, $8_{(1056)}$, $\frac{26}{3}_{(24)}$, $9_{(288)}$, $\frac{28}{3}_{(24)}$, $10_{(248)}$, $11_{(24)}$, $12_{(2552)}$, $13_{(24)}$, $14_{(248)}$, $16_{(24)}$, $18_{(288)}$, $20_{(24)}$, $22_{(24)}$, $24_{(168)}$, $26_{(24)}$, $28_{(24)}$ \\
    $15$ & $\frac{2}{5}_{(168)}$, $\frac{3}{7}_{(24)}$, $\frac{6}{13}_{(24)}$, $\frac{1}{2}_{(168)}$, $\frac{6}{11}_{(24)}$, $\frac{3}{5}_{(24)}$, $\frac{2}{3}_{(440)}$, $\frac{3}{4}_{(24)}$, $\frac{4}{5}_{(168)}$, $\frac{6}{7}_{(248)}$, $\frac{12}{13}_{(24)}$, $1_{(2552)}$, $\frac{12}{11}_{(24)}$, $\frac{6}{5}_{(1056)}$, $\frac{9}{7}_{(24)}$, $\frac{4}{3}_{(440)}$, $\frac{18}{13}_{(24)}$, $\frac{3}{2}_{(1056)}$, $\frac{8}{5}_{(168)}$, $\frac{18}{11}_{(24)}$, $\frac{12}{7}_{(248)}$, $\frac{9}{5}_{(24)}$, $\frac{24}{13}_{(24)}$, $2_{(56664)}$, $\frac{15}{7}_{(24)}$, $\frac{24}{11}_{(24)}$, $\frac{9}{4}_{(24)}$, $\frac{30}{13}_{(24)}$, $\frac{12}{5}_{(520)}$, $\frac{5}{2}_{(168)}$, $\frac{18}{7}_{(80)}$, $\frac{8}{3}_{(168)}$, $\frac{30}{11}_{(24)}$, $\frac{14}{5}_{(80)}$, $3_{(13032)}$, $\frac{16}{5}_{(24)}$, $\frac{10}{3}_{(168)}$, $\frac{24}{7}_{(80)}$, $\frac{7}{2}_{(80)}$, $\frac{18}{5}_{(168)}$, $\frac{15}{4}_{(24)}$, $4_{(13032)}$, $\frac{30}{7}_{(80)}$, $\frac{22}{5}_{(24)}$, $\frac{9}{2}_{(168)}$, $\frac{14}{3}_{(80)}$, $\frac{24}{5}_{(168)}$, $5_{(520)}$, $\frac{26}{5}_{(24)}$, $\frac{16}{3}_{(24)}$, $\frac{11}{2}_{(24)}$, $\frac{28}{5}_{(24)}$, $6_{(56664)}$, $\frac{13}{2}_{(24)}$, $\frac{20}{3}_{(24)}$, $7_{(248)}$, $\frac{22}{3}_{(24)}$, $\frac{15}{2}_{(168)}$, $8_{(1056)}$, $\frac{26}{3}_{(24)}$, $9_{(440)}$, $\frac{28}{3}_{(24)}$, $10_{(1056)}$, $11_{(24)}$, $12_{(2552)}$, $13_{(24)}$, $14_{(248)}$, $15_{(168)}$, $16_{(24)}$, $18_{(440)}$, $20_{(24)}$, $22_{(24)}$, $24_{(168)}$, $26_{(24)}$, $28_{(24)}$, $30_{(168)}$ \\
\end{longtable}

\begin{figure}
    \centering
    \begin{minipage}[b]{0.69\linewidth}
        \centering
        \includegraphics[width=\linewidth]{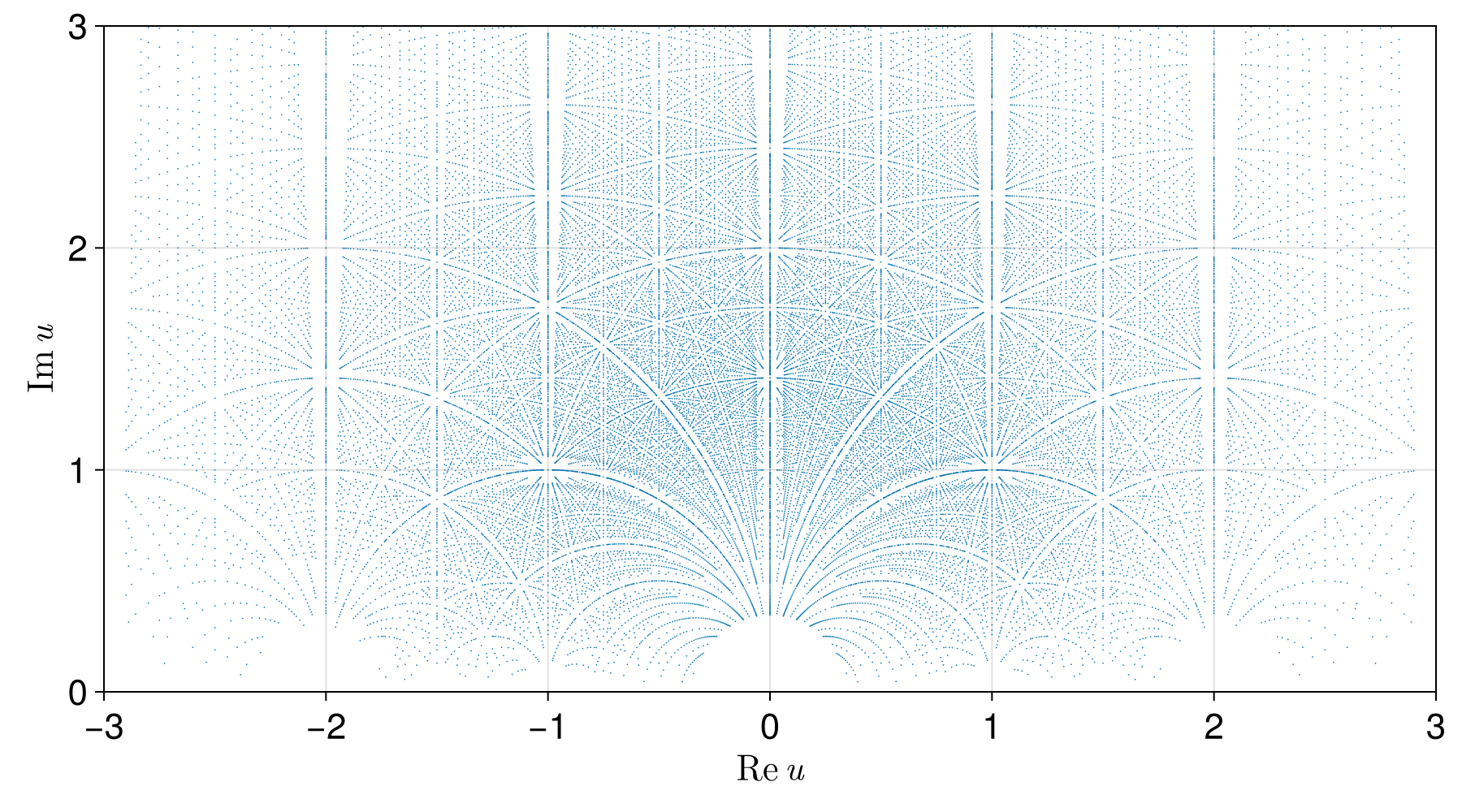}\\
        (a) Complex structure modulus $u$.
    \end{minipage}
    \hfill
    \begin{minipage}[b]{0.265\linewidth}
        \centering
        \includegraphics[width=\linewidth]{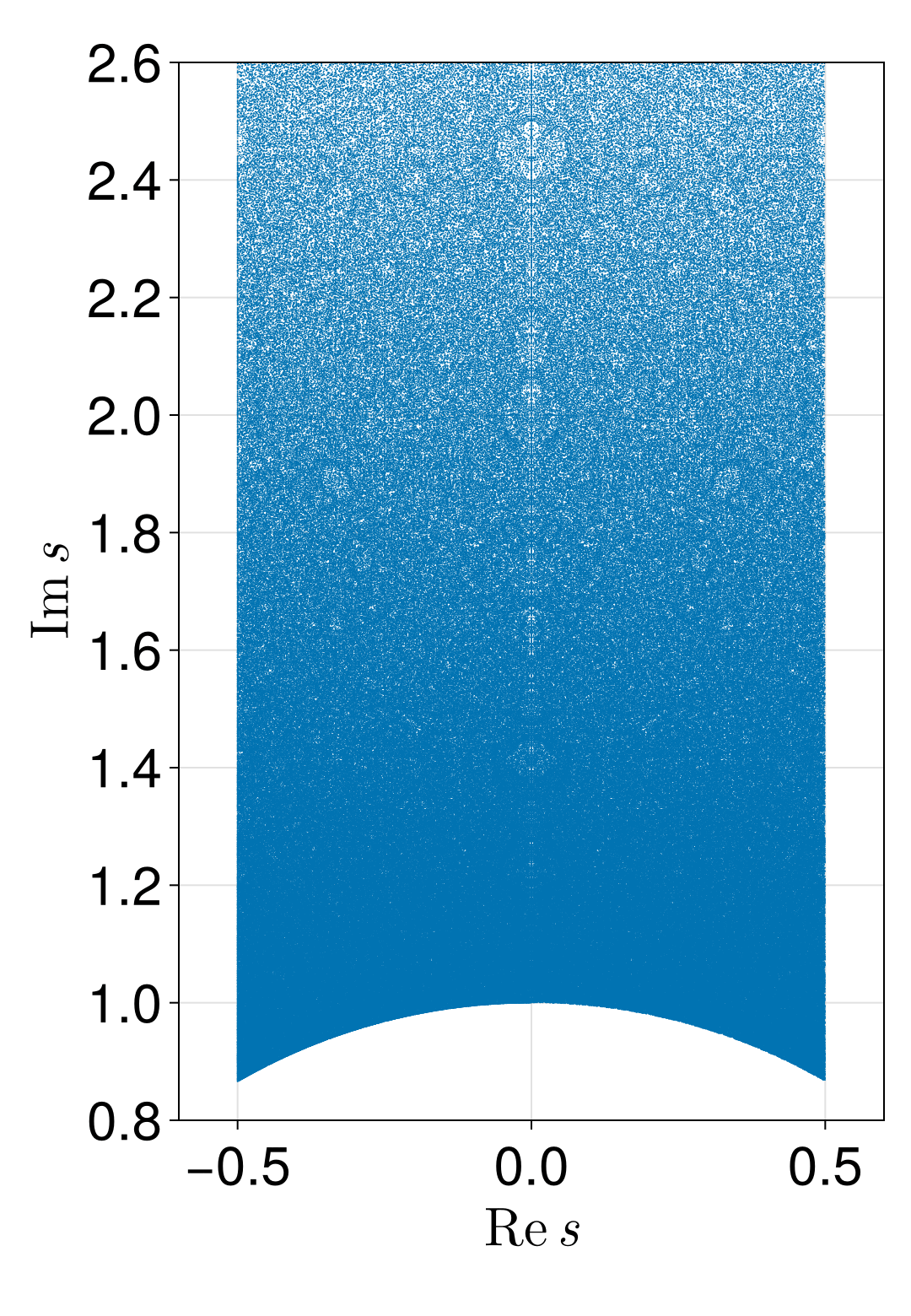}\\
        (b) Axio-dilaton $s$.
    \end{minipage}
    \caption{Vacuum values of (a) the complex structure modulus $u$ in $-3 \le \Re u < 3$, $\Im u \le 3$ and (b) the axio-dilaton $s$ mapped to the fundamental domain of $SL(2,\mathbb{Z})$ in the Calabi-Yau model. Each flux ranges from $-50$ to $+50$.}
    \label{fig:box_50_us_distribution_CY}
\end{figure}

\begin{figure}
    \centering
    \includegraphics[width=0.85\linewidth]{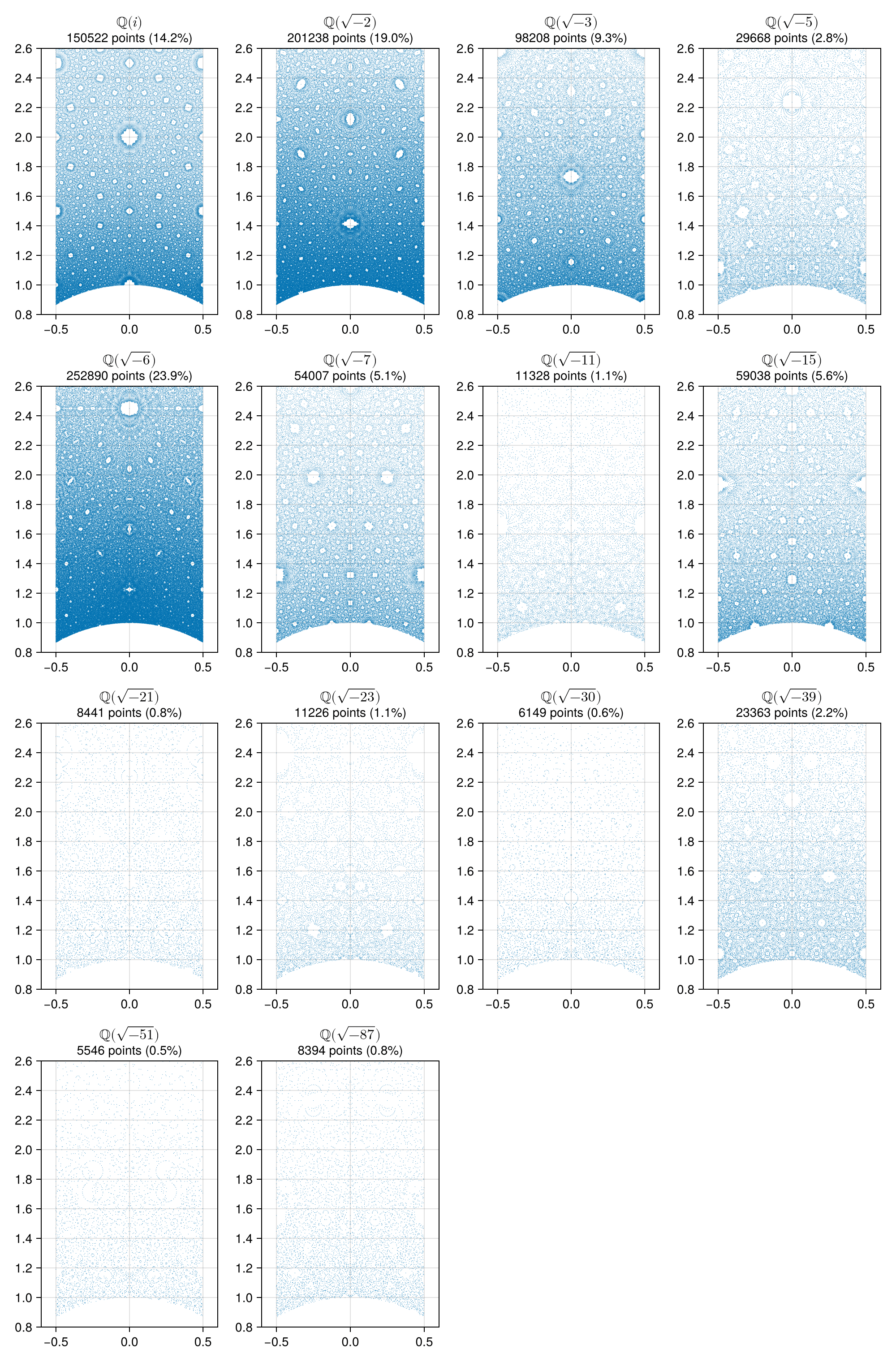}
    \caption{Values of the axio-dilaton $s$ in Fig.~\ref{fig:box_50_us_distribution_CY}(b), sorted by the imaginary quadratic field $\mathbb{Q}(\sqrt{-m})$ they belong to, as in Fig.~\ref{fig:box_50_quadratic_fields}.}
    \label{fig:box_50_quadratic_fields_CY}
\end{figure}

\begin{figure}
    \centering
    \begin{minipage}[b]{0.69\linewidth}
        \centering
        \includegraphics[width=\linewidth]{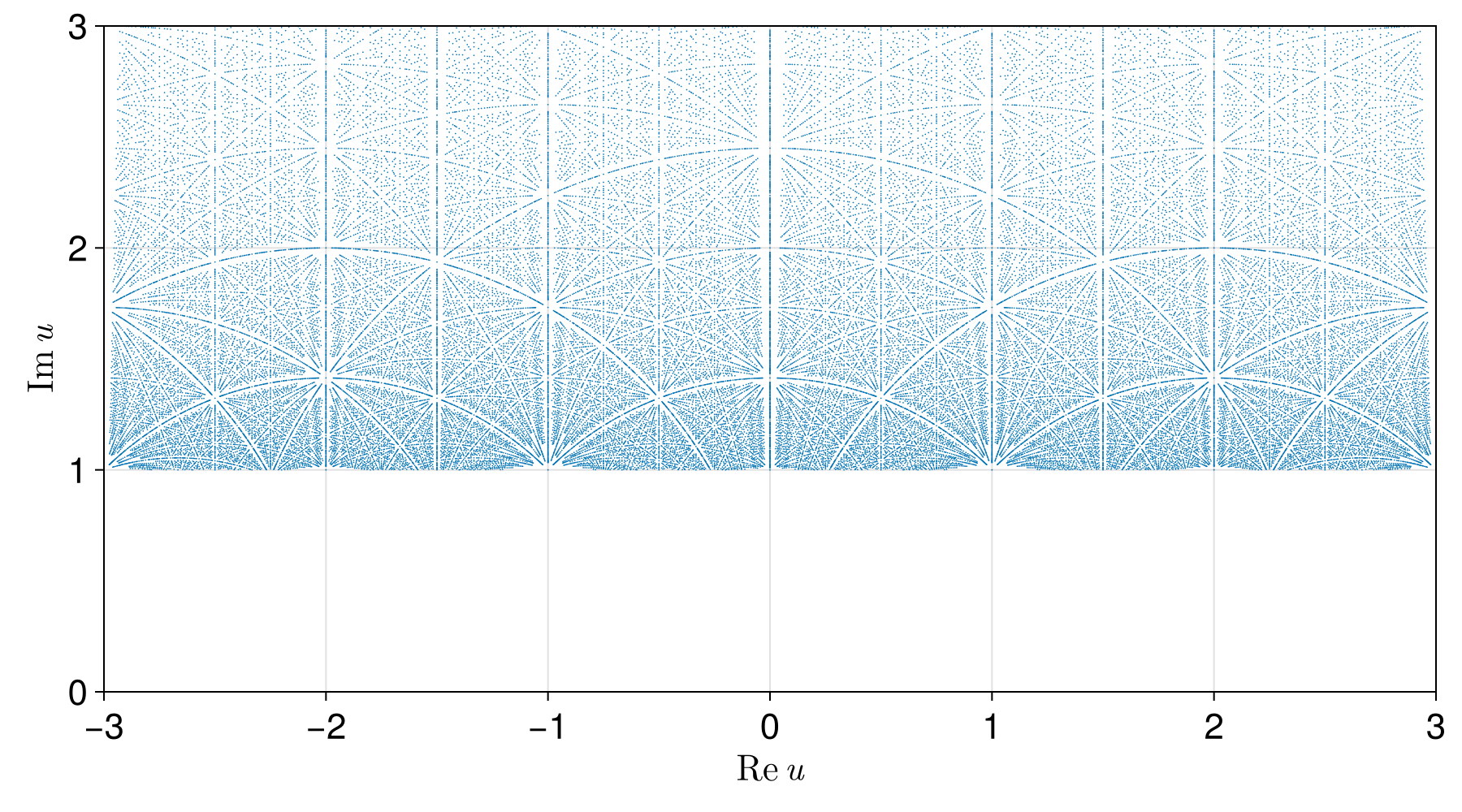}\\
        (a) Complex structure modulus $u$.
    \end{minipage}
    \hfill
    \begin{minipage}[b]{0.265\linewidth}
        \centering
        \includegraphics[width=\linewidth]{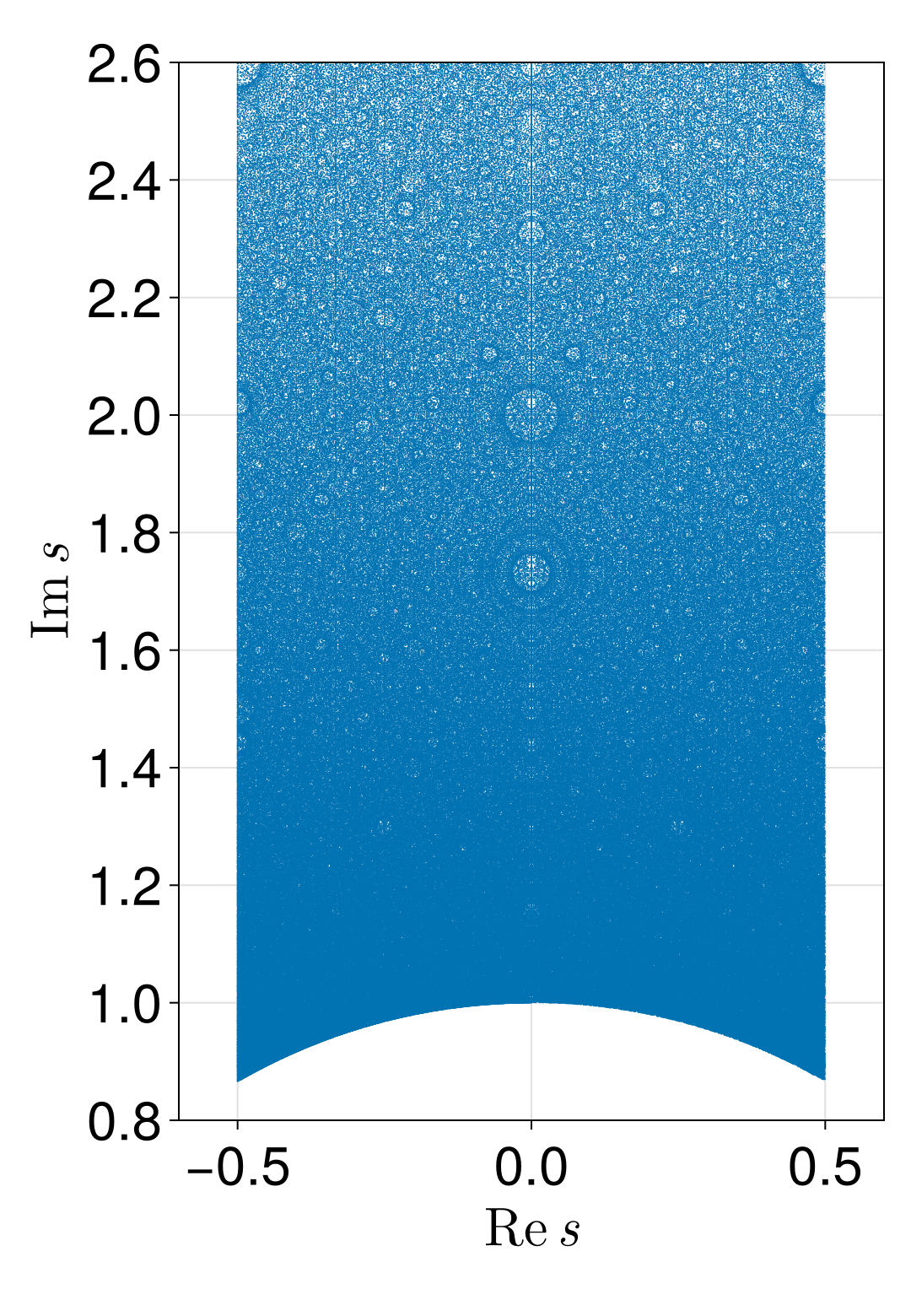}\\
        (b) Axio-dilaton $s$.
    \end{minipage}
    \caption{Vacuum values of (a) the complex structure modulus $u$ in $-3 \le \Re u < 3$, $\Im u \le 3$ and (b) the axio-dilaton $s$ mapped to the fundamental domain of $SL(2,\mathbb{Z})$ in the Calabi-Yau model. The fluxes satisfy $N_{\rm flux} \le 2000$ and $\Im u \ge 1$, counted modulo the dualities.}
    \label{fig:Nflux_2000_us_distribution_CY}
\end{figure}

\begin{figure}
    \centering
    \includegraphics[width=0.85\linewidth]{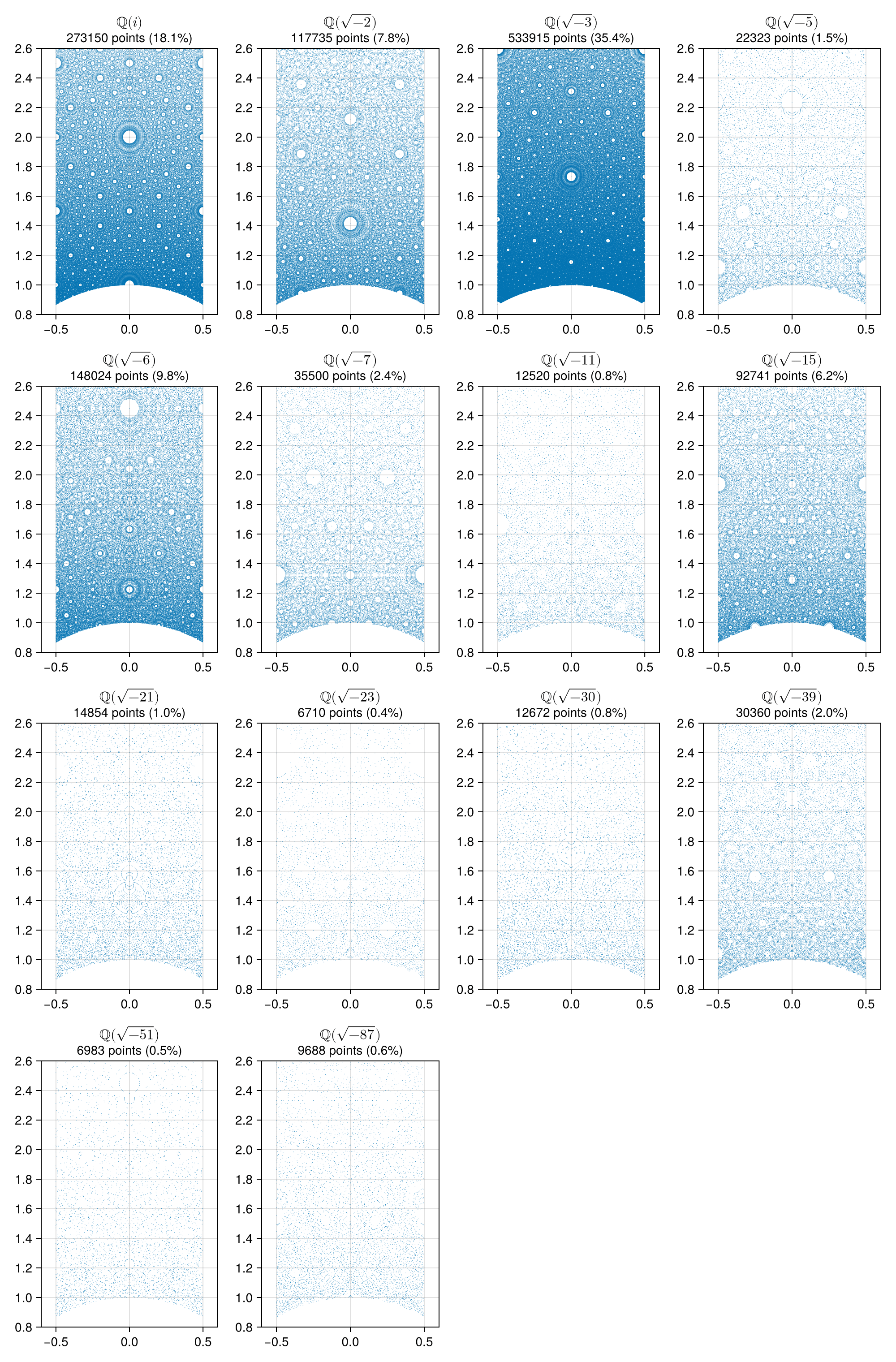}
    \caption{Values of the axio-dilaton $s$ in Fig.~\ref{fig:Nflux_2000_us_distribution_CY}(b), sorted by the imaginary quadratic field $\mathbb{Q}(\sqrt{-m})$ they belong to, as in Fig.~\ref{fig:Nflux_2000_quadratic_fields}.}
    \label{fig:Nflux_2000_quadratic_fields_CY}
\end{figure}

\paragraph{Vacuum distributions.}
As in the orientifold model, Figs.~\ref{fig:box_50_us_distribution_CY} and~\ref{fig:box_50_quadratic_fields_CY} show the vacuum values under the box truncation with $N = 50$, and Figs.~\ref{fig:Nflux_2000_us_distribution_CY} and~\ref{fig:Nflux_2000_quadratic_fields_CY} show those with $N_{\rm flux} \le 2000$.
As in Table~\ref{tab:Imu_Farey_CY}, the box truncation includes solutions outside the large complex structure regime.
For the $N_{\rm flux}$ truncation, we restrict to $\Im u \ge 1$, since there are infinitely many $R(u)$ with the same $|D|$ accumulating at $\Im u \to 0$.
Table~\ref{tab:s_fields_ratio} shows the fraction of each field.
In contrast to the orientifold model, $\mathbb{Q}(\sqrt{-3})$ does not dominate under the box truncation, where $\mathbb{Q}(\sqrt{-6})$, $\mathbb{Q}(\sqrt{-2})$, and $\mathbb{Q}(i)$ are the most frequent.

\begin{table}[H]
    \centering
    \caption{Fractions (\%) of the values of $s$ in each imaginary quadratic field $\mathbb{Q}(\sqrt{-m})$ under the box truncation with $N = 50$ and the $N_{\rm flux}$ truncation with $N_{\rm flux} \le 2000$.}
    \label{tab:s_fields_ratio}
    \begin{tabular}{crrrr}
        \hline
        & \multicolumn{2}{c}{Orientifold} & \multicolumn{2}{c}{Calabi-Yau} \\
        Field & Box & $N_{\rm flux}$ & Box & $N_{\rm flux}$ \\ \hline
        $\mathbb{Q}(\sqrt{-1})$ & 5.3 & 4.8 & 14.2 & 18.1 \\
        $\mathbb{Q}(\sqrt{-2})$ & 2.5 & 2.1 & 19.0 & 7.8 \\
        $\mathbb{Q}(\sqrt{-3})$ & 62.0 & 59.8 & 9.3 & 35.4 \\
        $\mathbb{Q}(\sqrt{-5})$ & 0.5 & 0.6 & 2.8 & 1.5 \\
        $\mathbb{Q}(\sqrt{-6})$ & 3.4 & 4.2 & 23.9 & 9.8 \\
        $\mathbb{Q}(\sqrt{-7})$ & 2.9 & 2.5 & 5.1 & 2.4 \\
        $\mathbb{Q}(\sqrt{-11})$ & 1.6 & 1.3 & 1.1 & 0.8 \\
        $\mathbb{Q}(\sqrt{-15})$ & 8.5 & 8.7 & 5.6 & 6.2 \\
        $\mathbb{Q}(\sqrt{-21})$ & 0.5 & 0.7 & 0.8 & 1.0 \\
        $\mathbb{Q}(\sqrt{-23})$ & 0.5 & 0.5 & 1.1 & 0.4 \\
        $\mathbb{Q}(\sqrt{-30})$ & 0.3 & 0.3 & 0.6 & 0.8 \\
        $\mathbb{Q}(\sqrt{-39})$ & 2.4 & 2.5 & 2.2 & 2.0 \\
        $\mathbb{Q}(\sqrt{-51})$ & 0.8 & 1.2 & 0.5 & 0.5 \\
        $\mathbb{Q}(\sqrt{-87})$ & 0.5 & 0.7 & 0.8 & 0.6 \\ \hline
    \end{tabular}
\end{table}

\section{Non-vanishing superpotential}
\label{sec:Wneq0}

In this section, we consider 3-form flux compactification in Type IIB string theory with a single complex structure modulus $u$ and the axio-dilaton $s$ when the vacuum expectation value of the superpotential is non-vanishing at the minimum, $W \neq 0$.
In the following, we consider Type IIB flux compactification on the $T^6/(\mathbb{Z}_2 \times \mathbb{Z}'_2)$ orbifold.

The K\"ahler potential and superpotential are given by 
\begin{align}
  &K=-\ln\Bigl[i(u-\bar{u})^3\Bigr]-\ln\Bigl[-i(s-\bar{s})\Bigr]
  \\
  &W=P(u)+sQ(u).
\end{align}
Here, the polynomials corresponding to the RR and NS fluxes are defined as in Eqs.~\eqref{eq:P},\eqref{eq:Q}.

The SUSY vacuum conditions for $u$ and $s$ are given by
\begin{equation}
    D_u W=0, \qquad D_s W=0.
\end{equation}
Using the K\"ahler potential and superpotential, these conditions can be expressed as 
\begin{align}
  &(u-\bar{u})\Bigl[P'(u)+sQ'(u)\Bigr]-3\Bigl[P(u)+sQ(u) \Bigr]=0
  \\
  &(s-\bar{s})Q(u)-\Bigl[ P(u)+sQ(u)\Bigr]=0.
\end{align}
Here, the primes denote derivatives with respect to $u$.

It is convenient to denote $u=x+iy$ and  $s=s_1+is_2$ in this section, i.e.,
\begin{align}
    {\rm Re}~u=x, \qquad {\rm Im}~u=y,\qquad {\rm Re}~s=s_1, \qquad {\rm Im}~s=s_2. 
\end{align}
Also, we decompose the flux polynomials into their real and imaginary parts as follows:
\begin{align}
  P=P_R+iP_I, \qquad Q&=Q_R+iQ_I \quad P'=P'_R+iP'_I \qquad Q'=Q'_R+iQ'_I,
\end{align}
where $x,y,s_1,s_2 \in \mathbb{R}$.

By separating the SUSY vacuum conditions into their real and imaginary parts, we obtain four real polynomial equations:
\begin{align}
  f_1
&=
-2y(P'_I+s_1Q'_I+s_2Q'_R)
-3(P_R+s_1Q_R-s_2Q_I),
\\
f_2
&=
2y(P'_R+s_1Q'_R-s_2Q'_I)
-3(P_I+s_1Q_I+s_2Q_R),
\\
f_3
&=
-P_R-s_1Q_R-s_2Q_I,
\\
f_4
&=
-P_I-s_1Q_I+s_2Q_R.
\end{align}
For $W \neq 0$, the SUSY vacuum condition $D_s W=0$ implies $Q(u)\neq0$.
Solving the simultaneous linear equations $f_3=f_4=0$ for $s_1$ and $s_2$, we obtain
\begin{equation}
  s_1(x,y)=-\frac{P_RQ_R+P_IQ_I}{Q_R^2+Q_I^2},
  \qquad
  s_2(x,y)=\frac{P_IQ_R-P_RQ_I}{Q_R^2+Q_I^2} .
\end{equation}
For simplicity, we introduce 
\begin{equation}
    D \equiv Q_R^2 + Q_I^2, \qquad A \equiv P_RQ_R+P_IQ_I, \qquad B \equiv P_IQ_R-P_RQ_I .
\end{equation}
Substituting $s_1=-\frac{A}{D}$ and $s_2=\frac{B}{D}$ into the remaining equations $f_1=f_2=0$ and clearing the denominators, we obtain two real polynomial equations depending only on $x$ and $y$:
\begin{align}
  f_1(x,y) &\equiv-2y\left(DP'_I-AQ'_I+BQ'_R\right)+6BQ_I=0,
  \\[0.3em]
  f_2(x,y)&\equiv2y\left(DP'_R-AQ'_R-BQ'_I\right)-6BQ_R=0 .
\end{align}
Since $f_1$ and $f_2$ originate from the same complex SUSY vacuum condition, they can be combined into a single complex equation, $f_2-if_1=0$.
For $Q(u) \neq 0$, this equation reduces to
\begin{equation}
  y(\bar{Q}P'-\bar{P}Q')-3(P_IQ_R-P_RQ_I)=0.
\end{equation}
To simplify the polynomial equations, we introduce the following combinations of integer fluxes:
\begin{align}
  a_0 &\equiv e'_0e-e'e_0,
  \notag\\[0.3em]
  a_1 &\equiv e'_0m-m'e_0,
  \notag\\[0.3em]
  a_2 &\equiv e'_0m_0-m'_0e_0+3(e'm-m'e),
  \\[0.3em]
  a_3 &\equiv e'm_0-m'_0e,
  \notag\\[0.3em]
  a_4 &\equiv m'm_0-m'_0m.
  \notag
\end{align}
Although the above discussion is based on flux compactification on the $T^6/(\mathbb{Z}_2 \times \mathbb{Z}'_2)$ orbifold, the following algebraic analysis is more general.
Once the flux combinations are expressed in terms of the coefficients $a_0, a_1, a_2, a_3$, and $a_4$, the analysis is applicable to any model in which the same polynomial equations are obtained.

By separating the complex equation into its real and imaginary parts and introducing $z \equiv y^2$, we obtain the following two real polynomial equations:
\begin{align}\label{eq:H1}
  H_1(x,z) &= a_1+a_2x+3a_3x^2+2a_4x^3+(a_3+2a_4x)z=0,
  \\
  \label{eq:H2}
  H_2(x,z) &= a_0+2a_1x+a_2x^2+2a_3x^3+a_4x^4-a_4z^2=0 .
\end{align}
Since $H_1$ is linear in $z$, we eliminate $z$ directly from the polynomial system. 
Assuming $a_3+2a_4 x\neq 0$, we obtain
\begin{equation}
  z(x)=-\frac{a_1+a_2x+3a_3x^2+2a_4x^3}{a_3+2a_4x} .
\end{equation}
Substituting this expression into $H_2(x,z)=0$, we obtain a polynomial equation of at most degree three in $x$:
\begin{equation}
  C_3x^3+C_2x^2+C_1x+C_0=0 .
\end{equation}
The coefficients are given by 
\begin{align}
C_3
&=
4a_1a_4^2-2a_2a_3a_4+2a_3^3,
\qquad
C_2
=
4a_0a_4^2+2a_1a_3a_4-a_2^2a_4+a_2a_3^2,
\\
C_1
&=
4a_0a_3a_4-2a_1a_2a_4+2a_1a_3^2,
\qquad
C_0
=
a_0a_3^2-a_1^2a_4.
\end{align}
For $C_3 \neq 0$, the cubic equation can be solved analytically using Cardano's formula. 
Once a real solution for $x$ is obtained, the remaining variables $y,~s_1~,s_2$ can be determined successively from the expressions derived above:
\begin{align}
 {\rm Re}~u= x &= -\frac{C_2}{3C_3}+\sqrt[3]{-\frac{q}{2}+\sqrt{\Delta}}+\sqrt[3]{-\frac{q}{2}-\sqrt{\Delta}},
  \\[1em]
{\rm Im}~u=  y &= \sqrt{-\frac{a_1+a_2x+3a_3x^2+2a_4x^3}{a_3+2a_4x}},
  \\[1em]
{\rm Re}~s=  s_1&= -\frac{P_R(x,y)Q_R(x,y)+P_I(x,y)Q_I(x,y)}{Q_R(x,y)^2+Q_I(x,y)^2},
  \\[1em]
{\rm Im}~s =  s_2 &= \frac{P_I(x,y)Q_R(x,y)-P_R(x,y)Q_I(x,y)}{Q_R(x,y)^2+Q_I(x,y)^2} .
\end{align}
The notation used in $x$ is defined as follows:
\begin{equation}
  p=\frac{3C_3C_1-C_2^2}{3C_3^2},
  \qquad
  q=\frac{2C_2^3-9C_3C_2C_1+27C_3^2C_0}{27C_3^3},
  \qquad
  \Delta=\left(\frac{q}{2}\right)^2+\left(\frac{p}{3}\right)^3 .
\end{equation}
For the numerical analysis, we return to flux compactification on the $T^6/(\mathbb{Z}_2 \times \mathbb{Z}'_2)$ orbifold and impose the box truncation given in Eq.~\eqref{eq:box}.

For example, Tables~\ref{tab:Complex_Structure_Imaginary_Axis} and \ref{tab:Axio_Dilaton_Imaginary_Axis} show the values of $(\Im u)^2$ and $(\Im s)^2$ for small values of $N$ when $\Re u=\Re s=0$.

\begin{longtable}{rp{0.88\linewidth}}
  \caption{Solutions for the squared imaginary part of the complex structure modulus for different integer flux ranges.}
  \label{tab:Complex_Structure_Imaginary_Axis}\\
  \hline
  $N$ & $(\Im u)^2~(\Re u=0)$ \\ \hline
  \endfirsthead
  \hline
  $N$ & $(\Im u)^2~(\Re u=0)$ \\ \hline
  \endhead
  \hline
  \endlastfoot
  $1$ & $1$ \\
  $2$ & $\frac{1}{2}$, $1$, $2$ \\
  $3$ & $\frac{1}{3}$, $\frac{1}{2}$,
  $\frac{2}{3}$, $1$, $\frac{3}{2}$, $2$, $3$ \\
  $4$ & $\frac{1}{4}$, $\frac{1}{3}$,
  $\frac{2}{5}$, $\frac{1}{2}$, $\frac{2}{3}$,
  $\frac{3}{4}$, $\frac{4}{5}$, $1$,
  $\frac{5}{4}$, $\frac{4}{3}$, $\frac{3}{2}$,
  $2$, $\frac{5}{2}$, $3$, $4$ \\
\end{longtable}

\begin{longtable}{rp{0.88\linewidth}}
  \caption{Solutions for the squared imaginary part of the axio-dilaton for different integer flux ranges.}
  \label{tab:Axio_Dilaton_Imaginary_Axis}\\
  \hline
  $N$ & $(\Im s)^2~(\Re s=0)$ \\ \hline
  \endfirsthead
  \hline
  $N$ & $(\Im s)^2~(\Re s=0)$ \\ \hline
  \endhead
  \hline
  \endlastfoot
  $1$ & $1$ \\
  $2$ & $\frac{1}{4}$, $\frac{1}{2}$,
  $1$, $2$, $4$ \\
  $3$ & $\frac{1}{9}$, $\frac{1}{4}$,
  $\frac{1}{3}$, $\frac{4}{9}$, $\frac{1}{2}$,
  $\frac{2}{3}$, $1$, $\frac{3}{2}$, $2$,
  $\frac{9}{4}$, $3$, $4$, $9$ \\
  $4$ & $\frac{1}{16}$, $\frac{1}{9}$,
  $\frac{1}{8}$, $\frac{1}{6}$, $\frac{2}{9}$,
  $\frac{1}{4}$, $\frac{1}{3}$, $\frac{3}{8}$,
  $\frac{4}{9}$, $\frac{1}{2}$, $\frac{9}{16}$,
  $\frac{2}{3}$, $\frac{3}{4}$, $\frac{8}{9}$,
  $1$, $\frac{9}{8}$, $\frac{4}{3}$,
  $\frac{3}{2}$, $\frac{16}{9}$, $2$,
  $\frac{9}{4}$, $\frac{8}{3}$, $3$, $4$,
  $\frac{9}{2}$, $6$, $8$, $9$, $16$ \\
\end{longtable}

The values of $(\Im u)^2$ exhibit a structure related to Farey sequences, and the values of $(\Im s)^2$ exhibit similar behavior.
We will investigate the mathematical structures of $u$ and $s$ for $W\neq 0$ in more detail elsewhere.

Furthermore, we can combine the two equations (\ref{eq:H1}) and (\ref{eq:H2}) to the following holomorphic equation:
\begin{align}
    A_6u^6+A_5u^5+A_4u^4+A_3u^3+A_2u^2+A_1u+A_0=0,
    \label{eq:holomorphic6}
\end{align}
where 
\begin{align}\label{eq:holomoric-6-A}
    A_6&= 2a_1a_4^2-a_2a_3a_4+a_3^3 ,\notag \\
    A_5&= 4a_0a_4^2+2a_1a_3a_4-a_2^2a_4+a_2a_3^2 ,\notag \\
    A_4&= 10a_0a_3a_4-5a_1a_2a_4+5a_1a_3^2 ,\notag \\
    A_3&= 10a_0a_3^2-10a_1^2a_4 ,\notag  \\
    A_2&= -10a_0a_1a_4+5a_0a_2a_3-5a_1^2a_3 ,\notag \\
    A_1&= -4a_0^2a_4-2a_0a_1a_3+a_0a_2^2-a_1^2a_2 ,\notag \\
    A_0&= -2a_0^2a_3+a_0a_1a_2-a_1^3    .
\end{align}
The derivation of (\ref{eq:holomorphic6}) is presented in Appendix \ref{app:Resultant}.

\section{Conclusions}
\label{sec:conclusion}

We have studied moduli stabilization by flux compactification in type IIB string theory with the complex structure modulus and the axio-dilaton.
We have considered the $T^6/(\mathbb{Z}_2 \times \mathbb{Z}_2')$ orientifold model and a simple Calabi-Yau model.
Stabilized values of $u$ and $s$ show specific patterns.
Indeed, they belong to the imaginary quadratic field $\mathbb{Q}(\sqrt{D})$.
Moreover, stabilized values of $u$
 and $s$ are related by the M\"obius transformation.
In the $T^6/(\mathbb{Z}_2\times \mathbb{Z}_2')$ orientifold model,
$\mathbb{Q}(\sqrt{-3})$ is dominant,
while other fields  $\mathbb{Q}(\sqrt{D})$ with $D=-1,-2,-3,-6$ are also dominant in the Calabi-Yau model, which we have studied.
The real parts of $u$ and $s$ are obtained as rational numbers $k/N$.
They can give rise to CP phases in coupling constants in 4D low-energy effective field theory.
Thus, our results are relevant to the study of these CP phases. 
We would study their implications in particle phenomenology elsewhere.
In addition, $({\rm Im}~s)^2$ as well as $({\rm Im}~u)^2$ correspond to a modified set of the Farey sequence.
We have mainly studied the models with $W=0$, but a similar behavior is realized in the models with $W \neq 0$. 
We leave a comprehensive study of the arithmetic structure of flux vacua with $W\neq 0$ for future work.

As mentioned above, the moduli values are written as the imaginary quadratic field $\mathbb{Q}(\sqrt{D})$.
The moduli vacua with the same discriminant $D$ can be related by the Hecke correspondence.
That also includes  the Gauss composition, which relates vacua by the cyclic group $\mathbb{Z}_N$.
Furthermore, that also includes the CP transformation, i.e., $u \leftrightarrow - \bar u$.

The imaginary quadratic field of the vacua determines where the voids of axio-dilaton appear; in the orientifold model, $\mathbb{Q}(\sqrt{-3})$ is favored and forms the void structure.
On the other hand, $\mathbb{Q}(\sqrt{D})$ with $D=-1,-2,-3,-6$ are also dominant in the Calabi-Yau model, which we have studied.
It is thus important to study which fields are favored in a given model.
The characteristic patterns found in previous works~\cite{Denef:2004ze,Ishiguro:2020tmo} may also be understood from the starscapes and the M\"obius images of CM points shown in Appendix~\ref{app:starscapes}.
These plots are strikingly beautiful, and their beauty hints at a rich arithmetic structure underlying the landscape of flux vacua.
We leave further study on these mathematical aspects for future work.

\acknowledgments

The authors used large language models (LLMs) to discuss the scientific content of this work and to refine the manuscript. The authors evaluated the models’ suggestions and take full responsibility for the final manuscript.
This work was supported by JSPS KAKENHI Grant Numbers JP23K03375 (T.K.), JP25H01539 (H.O.) and JP26K07087 (H.O.), and JST SPRING, Grant Number JPMJSP2119 (R.N.).

\appendix

\section{Analysis of the truncated complex structure sector}\label{app:RR_review}

In this appendix, we review the analysis of our previous work~\cite{Furuta:2026dch}.
We consider moduli stabilization in the $T^6/(\mathbb{Z}_2 \times \mathbb{Z}_2')$ orientifold with only background RR 3-form fluxes, restricting ourselves to the overall complex structure modulus $u$.

The K\"ahler potential and the superpotential are
\begin{equation}
    K = - \ln \kappa, \quad
    \kappa \equiv i(u - \bar{u})^3, \quad
    W(u) = e_0 + 3e u + 3m u^2 + m_0 u^3,
\end{equation}
where $e_0$, $e$, $m$, $m_0$ are integers. The SUSY condition
\begin{equation}
    D_u W = W_u + K_u W = W_u - \frac{\kappa_u}{\kappa} W = 0,
\end{equation}
or requiring $\kappa \neq 0$,
\begin{equation}
    \kappa W_u - \kappa_u W = 0,
\end{equation}
can be solved for $u$. The solution satisfies a quadratic equation
\begin{equation}
    A u^2 + B u + C = 0, \label{eq:RR_quad}
\end{equation}
where
\begin{equation}
    A = m^2 - m_0 e, \quad B = m e - m_0 e_0, \quad C = e^2 - m e_0.
\end{equation}
Requiring $\operatorname{Im} u > 0$, we need $D \equiv B^2 - 4AC < 0$, which automatically implies $A > 0$.
The vacuum is then
\begin{equation}
    u = \frac{-B + i\sqrt{-D}}{2A}.
\end{equation}
Since $A$, $B$, $C$ are integers, the vacuum $u$ is a root of a quadratic equation with integer coefficients and discriminant $D<0$, and hence belongs to the imaginary quadratic field $\mathbb{Q}(\sqrt{D})$.

Although not stated explicitly in Ref.~\cite{Furuta:2026dch}, the conditions $W = 0$ and $D_u W = 0$ cannot be satisfied simultaneously in this setup unless all the fluxes vanish. Indeed, since $D_u W = W_u + K_u W$, these conditions imply $W(u_*) = W_u(u_*) = 0$ at the vacuum $u_*$ with $\Im u_* > 0$, i.e., $u_*$ is a double root of $W$. As $W$ has real coefficients, $\bar{u}_* \neq u_*$ is also a double root, so the quartic $(u-u_*)^2(u-\bar{u}_*)^2$ divides the cubic $W$, which implies $W \equiv 0$, i.e., $e_0 = e = m = m_0 = 0$. The same argument applies to the Calabi-Yau case as long as $W$ is a cubic polynomial in $u$ with real coefficients.

Now we consider the box truncation of the fluxes, $-N \leq e_0, e, m, m_0 \leq N$, and focus on the CP-invariant line $\Re u = 0$. Since $\Re u = -B/2A$, the condition $\Re u = 0$ is equivalent to $B = 0$, i.e., $m e = m_0 e_0$. Using this relation, we find
\begin{align}
    e_0 A &= e_0 m^2 - m_0 e e_0 = e_0 m^2 - m e^2 = -mC, \\
    m_0 C &= m_0 e^2 - m m_0 e_0 = m_0 e^2 - m^2 e = -eA,
\end{align}
and hence
\begin{align}
    (\Im u)^2 = \frac{C}{A} = -\frac{e_0}{m} = -\frac{e}{m_0},
\end{align}
where at least one of $m$ and $m_0$ is nonzero since $A > 0$. Thus $(\Im u)^2$ is a positive rational number $p/q$ with $1 \le p, q \le N$. Conversely, any such ratio is realized by $e = m_0 = 0$, for which $W = e_0 + 3mu^2$ and $u^2 = -e_0/m$. Therefore,
\begin{align}
    \{ (\Im u)^2 \mid \Re u = 0 \}
    = {\cal F}_N \equiv \left\{ \frac{p}{q} \;\middle|\; p, q \in \{1, \dots, N\} \right\},
\end{align}
which is the union of the Farey sequence of order $N$ and its inverse as shown in Table~\ref{tab:RR_Farey}.

\begin{longtable}{cl}
    \caption{$(\Im u)^2$ sequence with $\Re u = 0$ for \(-N \leq e_0, e, m, m_0 \leq N\). }
    \label{tab:RR_Farey}\\ \hline
    $N$ & $(\Im u)^2~(\Re u=0)$ \\ \hline
    \endfirsthead
    \hline
    $N$ & $(\Im u)^2~(\Re u=0)$ \\ \hline
    \endhead
    \hline
    \endfoot
    \hline
    \endlastfoot
    \(1\) & \(\frac{1}{1}\) \\
 \(2\) & \(\frac{1}{2}\), \(\frac{1}{1}\),
 \(\frac{2}{1}\) \\
 \(3\) & \(\frac{1}{3}\), \(\frac{1}{2}\),
\(\frac{2}{3}\), \(\frac{1}{1}\), \(\frac{3}{2}\),
 \(\frac{2}{1}\), \(\frac{3}{1}\) \\
 \(4\) & \(\frac{1}{4}\), \(\frac{1}{3}\),
 \(\frac{1}{2}\), \(\frac{2}{3}\), \(\frac{3}{4}\),
 \(\frac{1}{1}\), \(\frac{4}{3}\), \(\frac{3}{2}\),
 \(\frac{2}{1}\), \(\frac{3}{1}\), \(\frac{4}{1}\) \\
 \(5\) & \(\frac{1}{5}\), \(\frac{1}{4}\),
 \(\frac{1}{3}\), \(\frac{2}{5}\), \(\frac{1}{2}\),
 \(\frac{3}{5}\), \(\frac{2}{3}\), \(\frac{3}{4}\),
 \(\frac{4}{5}\), \(\frac{1}{1}\), \(\frac{5}{4}\),
 \(\frac{4}{3}\), \(\frac{3}{2}\), \(\frac{5}{3}\), 
 \(\frac{2}{1}\), \(\frac{5}{2}\),\\ & \(\frac{3}{1}\), 
 \(\frac{4}{1}\), \(\frac{5}{1}\) \\
\end{longtable}

Similarly, on the line $\Re u = 1/2$, i.e., $B = -A$, we have $m(e + m) = m_0(e_0 + e)$, so that we can write
$(e_0 + e, e + m) = \lambda(r, s)$ and $(m, m_0) = \mu(r, s)$ with coprime $r$ and $s$.
Then $|u|^2 = C/A = -\lambda/\mu$, and one can show $|\lambda + \mu|, |\mu| \le N$.
Conversely, any such ratio is realized by $(r, s) = (1, 0)$, i.e., $W = (\lambda + \mu) + 3\mu u(u - 1)$.
Therefore, $|u|^2 - 1 = -(\lambda + \mu)/\mu \in \{0\} \cup \mathcal{F}_N \cup (-\mathcal{F}_N)$, and
\begin{align}
    \{ (\Im u)^2 \mid \Re u = 1/2 \}
    = \left\{ \frac34 + q \;\middle|\; q \in \{0\} \cup \mathcal{F}_N \cup (-\mathcal{F}_N),\ q > -\frac34 \right\},
\end{align}
i.e., the Farey sequence and its inverse shifted by $3/4$, which corresponds to $u = e^{\pi i/3}$ as shown in Table~\ref{tab:RR_half}.

\begin{longtable}{cp{0.85\linewidth}}
    \caption{$(\Im u)^2$ sequence with $\Re u = 1/2$ for \(-N \leq e_0, e, m, m_0 \leq N\).}
    \label{tab:RR_half}\\ \hline
    $N$ & $(\Im u)^2~(\Re u=1/2)$ \\ \hline
    \endfirsthead
    \hline
    $N$ & $(\Im u)^2~(\Re u=1/2)$ \\ \hline
    \endhead
    \hline
    \endfoot
    \hline
    \endlastfoot
    \(1\) & \(\frac{3}{4}\), \(\frac{7}{4}\) \\
    \(2\) & \(\frac{1}{4}\), \(\frac{3}{4}\), \(\frac{5}{4}\), \(\frac{7}{4}\), \(\frac{11}{4}\) \\
    \(3\) & \(\frac{1}{12}\), \(\frac{1}{4}\), \(\frac{5}{12}\), \(\frac{3}{4}\), \(\frac{13}{12}\), \(\frac{5}{4}\), \(\frac{17}{12}\), \(\frac{7}{4}\), \(\frac{9}{4}\), \(\frac{11}{4}\), \(\frac{15}{4}\) \\
    \(4\) & \(\frac{1}{12}\), \(\frac{1}{4}\), \(\frac{5}{12}\), \(\frac{1}{2}\), \(\frac{3}{4}\), \(\frac{1}{1}\), \(\frac{13}{12}\), \(\frac{5}{4}\), \(\frac{17}{12}\), \(\frac{3}{2}\), \(\frac{7}{4}\), \(\frac{25}{12}\), \(\frac{9}{4}\), \(\frac{11}{4}\), \(\frac{15}{4}\), \(\frac{19}{4}\) \\
    \(5\) & \(\frac{1}{12}\), \(\frac{3}{20}\), \(\frac{1}{4}\), \(\frac{7}{20}\), \(\frac{5}{12}\), \(\frac{1}{2}\), \(\frac{11}{20}\), \(\frac{3}{4}\), \(\frac{19}{20}\), \(\frac{1}{1}\), \(\frac{13}{12}\), \(\frac{23}{20}\), \(\frac{5}{4}\), \(\frac{27}{20}\), \(\frac{17}{12}\), \(\frac{3}{2}\), \(\frac{31}{20}\), \(\frac{7}{4}\), \(\frac{2}{1}\), \(\frac{25}{12}\), \(\frac{9}{4}\), \(\frac{29}{12}\), \(\frac{11}{4}\), \(\frac{13}{4}\), \(\frac{15}{4}\), \(\frac{19}{4}\), \(\frac{23}{4}\) \\
\end{longtable}

\section{Vacuum conditions and Hodge decomposition}
\label{app:W0}

Here we comment on the meaning of the condition $W=0$ for a generic Calabi-Yau threefold $X$.
The relations between the vacuum conditions and the Hodge decomposition of $G_3$ below are well known \cite{Giddings:2001yu}; we rephrase them in our notation.

Writing $\langle A_3, B_3\rangle \equiv \int_X A_3\wedge B_3$, we have $W = \langle G_3, \Omega\rangle$ with $G_3 = F_3 - sH_3$.
We decompose $G_3 = G^{3,0}+G^{2,1}+G^{1,2}+G^{0,3}$.
Since $D_i\Omega$ form a basis of harmonic $(2,1)$-forms and $\langle A^{p,q},B^{p',q'}\rangle = 0$ unless $(p',q')=(3-p,3-q)$, we find
\begin{equation}
    W = \langle G^{0,3}, \Omega\rangle, \quad
    D_iW = \langle G^{1,2}, D_i\Omega\rangle, \quad
    D_sW = -\frac{\langle \overline{G^{3,0}}, \Omega\rangle}{s-\bar s}.
\end{equation}
Therefore we find 
\begin{equation}
    D_iW = D_sW = 0,\ W = 0 \quad\Longleftrightarrow\quad G_3 = G^{2,1},
    \label{eq:W0_hodge}
\end{equation}
i.e., $G_3$ is a primitive $(2,1)$-form, which is the supersymmetry condition including the K\"ahler moduli \cite{Giddings:2001yu}.

If $H_3=0$, then $G_3 = F_3 \in H^3(X,\mathbb{Z})$ is real, so its Hodge components satisfy $F^{1,2} = \overline{F^{2,1}}$. Together with Eq.~\eqref{eq:W0_hodge}, this implies $F_3=0$, which is the general form of the statement in Appendix~\ref{app:RR_review}.

Eq.~\eqref{eq:W0_hodge} gives $N+2$ complex equations for $N+1$ complex unknowns $(u^i,s)$, so that SUSY vacua with $W=0$ require one complex relation among the fluxes,
while those with $W\neq0$ are isolated for generic fluxes.
For the overall modulus of the $T^6/(\mathbb{Z}_2\times\mathbb{Z}_2')$ model, the $(3,0)$, $(2,1)$, $(1,2)$, $(0,3)$ parts of a 3-form at $u_*$ correspond, through $\langle\,\cdot\,,\Omega(u)\rangle$, to the cubics $(u-u_*)^3$, $(u-u_*)^2(u-\bar u_*)$, $(u-u_*)(u-\bar u_*)^2$, $(u-\bar u_*)^3$.
Then Eq.~\eqref{eq:W0_hodge} and its complex conjugate imply that $P(u)$ and $Q(u)$ are both divisible by $(u-u_*)(u-\bar u_*)$.
This is the origin of the flux relations \eqref{eq:flux_relations} and of $u_* \in \mathbb{Q}(\sqrt{D})$.
For $W\neq0$, no such factorization is required, and $u_*$ does not belong to an imaginary quadratic field in general.

\section{$N_{\rm flux}$ values}
\label{app:Nflux}

Table~\ref{tab:N_flux_degeneracy_orientifold-2} shows the value of $N_{\rm flux}$ obtained by the box truncation \eqref{eq:box} in $T^6/(\mathbb{Z}_2\times \mathbb{Z}'_2)$ orientifold model when ${\rm Re}~u=0$ and $9 \leq N \leq 15$.

\begin{longtable}{ccp{0.8\linewidth}}
    \caption{Values of $N_{\rm flux}$ and their degeneracies for each value of $(\Im u)^2$, among the non-degenerate solutions with $\Re u = 0$.}
    \label{tab:N_flux_degeneracy_orientifold-2}\\ \hline
    $N$ & $(\Im u)^2$ & $N_{\rm flux}$ (degeneracy) \\ \hline
    \endfirsthead
    \hline
    $N$ & $(\Im u)^2$ & $N_{\rm flux}$ (degeneracy) \\ \hline
    \endhead
    \hline
    \endlastfoot
    10 & \(\frac{3}{10}\) & \(120_{(20)}\), \(240_{(4)}\) \\
    10 & \(\frac{1}{3}\) & \(12_{(164)}\), \(24_{(160)}\), \(36_{(156)}\),
    \(48_{(152)}\), \(60_{(148)}\), \(72_{(144)}\), \(84_{(140)}\),
    \(96_{(136)}\), \(108_{(132)}\), \(120_{(128)}\), \(132_{(40)}\),
    \(144_{(36)}\), \(156_{(32)}\), \(168_{(28)}\), \(180_{(24)}\),
    \(192_{(20)}\), \(204_{(16)}\), \(216_{(12)}\), \(228_{(8)}\),
    \(240_{(4)}\) \\
    10 & \(\frac{3}{8}\) & \(96_{(20)}\), \(192_{(4)}\) \\
    10 & \(\frac{3}{7}\) & \(84_{(20)}\), \(168_{(4)}\) \\
    10 & \(\frac{1}{2}\) & \(24_{(52)}\), \(48_{(48)}\), \(72_{(44)}\),
    \(96_{(12)}\), \(120_{(8)}\), \(144_{(4)}\) \\
    10 & \(\frac{3}{5}\) & \(60_{(36)}\), \(120_{(32)}\), \(180_{(8)}\),
    \(240_{(4)}\) \\
    10 & \(\frac{2}{3}\) & \(24_{(84)}\), \(48_{(80)}\), \(72_{(76)}\),
    \(96_{(72)}\), \(120_{(68)}\), \(144_{(20)}\), \(168_{(16)}\),
    \(192_{(12)}\), \(216_{(8)}\), \(240_{(4)}\) \\
    10 & \(\frac{3}{4}\) & \(48_{(36)}\), \(96_{(32)}\), \(144_{(8)}\),
    \(192_{(4)}\) \\
    10 & \(1\) & \(12_{(116)}\), \(24_{(156)}\), \(36_{(176)}\),
    \(48_{(116)}\), \(60_{(64)}\), \(72_{(152)}\), \(84_{(48)}\),
    \(96_{(44)}\), \(108_{(84)}\), \(120_{(24)}\), \(132_{(16)}\),
    \(144_{(32)}\), \(156_{(8)}\), \(180_{(16)}\), \(216_{(4)}\) \\
    10 & \(\frac{4}{3}\) & \(48_{(36)}\), \(96_{(32)}\), \(144_{(8)}\),
    \(192_{(4)}\) \\
    10 & \(\frac{3}{2}\) & \(24_{(84)}\), \(48_{(80)}\), \(72_{(76)}\),
    \(96_{(72)}\), \(120_{(68)}\), \(144_{(20)}\), \(168_{(16)}\),
    \(192_{(12)}\), \(216_{(8)}\), \(240_{(4)}\) \\
    10 & \(\frac{5}{3}\) & \(60_{(36)}\), \(120_{(32)}\), \(180_{(8)}\),
    \(240_{(4)}\) \\
    10 & \(2\) & \(24_{(52)}\), \(48_{(48)}\), \(72_{(44)}\), \(96_{(12)}\),
    \(120_{(8)}\), \(144_{(4)}\) \\
    10 & \(\frac{7}{3}\) & \(84_{(20)}\), \(168_{(4)}\) \\
    10 & \(\frac{8}{3}\) & \(96_{(20)}\), \(192_{(4)}\) \\
    10 & \(3\) & \(12_{(164)}\), \(24_{(160)}\), \(36_{(156)}\),
    \(48_{(152)}\), \(60_{(148)}\), \(72_{(144)}\), \(84_{(140)}\),
    \(96_{(136)}\), \(108_{(132)}\), \(120_{(128)}\), \(132_{(40)}\),
    \(144_{(36)}\), \(156_{(32)}\), \(168_{(28)}\), \(180_{(24)}\),
    \(192_{(20)}\), \(204_{(16)}\), \(216_{(12)}\), \(228_{(8)}\),
    \(240_{(4)}\) \\
    10 & \(\frac{10}{3}\) & \(120_{(20)}\), \(240_{(4)}\) \\
    11 & \(\frac{3}{11}\) & \(132_{(20)}\), \(264_{(4)}\) \\
    11 & \(\frac{3}{10}\) & \(120_{(20)}\), \(240_{(4)}\) \\
    11 & \(\frac{1}{3}\) & \(12_{(180)}\), \(24_{(176)}\), \(36_{(172)}\),
    \(48_{(168)}\), \(60_{(164)}\), \(72_{(160)}\), \(84_{(156)}\),
    \(96_{(152)}\), \(108_{(148)}\), \(120_{(144)}\), \(132_{(140)}\),
    \(144_{(44)}\), \(156_{(40)}\), \(168_{(36)}\), \(180_{(32)}\),
    \(192_{(28)}\), \(204_{(24)}\), \(216_{(20)}\), \(228_{(16)}\),
    \(240_{(12)}\), \(252_{(8)}\), \(264_{(4)}\) \\
    11 & \(\frac{3}{8}\) & \(96_{(20)}\), \(192_{(4)}\) \\
    11 & \(\frac{3}{7}\) & \(84_{(20)}\), \(168_{(4)}\) \\
    11 & \(\frac{1}{2}\) & \(24_{(52)}\), \(48_{(48)}\), \(72_{(44)}\),
    \(96_{(12)}\), \(120_{(8)}\), \(144_{(4)}\) \\
    11 & \(\frac{3}{5}\) & \(60_{(36)}\), \(120_{(32)}\), \(180_{(8)}\),
    \(240_{(4)}\) \\
    11 & \(\frac{2}{3}\) & \(24_{(84)}\), \(48_{(80)}\), \(72_{(76)}\),
    \(96_{(72)}\), \(120_{(68)}\), \(144_{(20)}\), \(168_{(16)}\),
    \(192_{(12)}\), \(216_{(8)}\), \(240_{(4)}\) \\
    11 & \(\frac{3}{4}\) & \(48_{(36)}\), \(96_{(32)}\), \(144_{(8)}\),
    \(192_{(4)}\) \\
    11 & \(1\) & \(12_{(116)}\), \(24_{(156)}\), \(36_{(176)}\),
    \(48_{(116)}\), \(60_{(64)}\), \(72_{(152)}\), \(84_{(48)}\),
    \(96_{(44)}\), \(108_{(84)}\), \(120_{(24)}\), \(132_{(16)}\),
    \(144_{(32)}\), \(156_{(8)}\), \(180_{(16)}\), \(216_{(4)}\) \\
    11 & \(\frac{4}{3}\) & \(48_{(36)}\), \(96_{(32)}\), \(144_{(8)}\),
    \(192_{(4)}\) \\
    11 & \(\frac{3}{2}\) & \(24_{(84)}\), \(48_{(80)}\), \(72_{(76)}\),
    \(96_{(72)}\), \(120_{(68)}\), \(144_{(20)}\), \(168_{(16)}\),
    \(192_{(12)}\), \(216_{(8)}\), \(240_{(4)}\) \\
    11 & \(\frac{5}{3}\) & \(60_{(36)}\), \(120_{(32)}\), \(180_{(8)}\),
    \(240_{(4)}\) \\
    11 & \(2\) & \(24_{(52)}\), \(48_{(48)}\), \(72_{(44)}\), \(96_{(12)}\),
    \(120_{(8)}\), \(144_{(4)}\) \\
    11 & \(\frac{7}{3}\) & \(84_{(20)}\), \(168_{(4)}\) \\
    11 & \(\frac{8}{3}\) & \(96_{(20)}\), \(192_{(4)}\) \\
    11 & \(3\) & \(12_{(180)}\), \(24_{(176)}\), \(36_{(172)}\),
    \(48_{(168)}\), \(60_{(164)}\), \(72_{(160)}\), \(84_{(156)}\),
    \(96_{(152)}\), \(108_{(148)}\), \(120_{(144)}\), \(132_{(140)}\),
    \(144_{(44)}\), \(156_{(40)}\), \(168_{(36)}\), \(180_{(32)}\),
    \(192_{(28)}\), \(204_{(24)}\), \(216_{(20)}\), \(228_{(16)}\),
    \(240_{(12)}\), \(252_{(8)}\), \(264_{(4)}\) \\
    11 & \(\frac{10}{3}\) & \(120_{(20)}\), \(240_{(4)}\) \\
    11 & \(\frac{11}{3}\) & \(132_{(20)}\), \(264_{(4)}\) \\
    12 & \(\frac{1}{4}\) & \(48_{(52)}\), \(96_{(48)}\), \(144_{(44)}\),
    \(192_{(12)}\), \(240_{(8)}\), \(288_{(4)}\) \\
    12 & \(\frac{3}{11}\) & \(132_{(20)}\), \(264_{(4)}\) \\
    12 & \(\frac{3}{10}\) & \(120_{(20)}\), \(240_{(4)}\) \\
    12 & \(\frac{1}{3}\) & \(12_{(196)}\), \(24_{(192)}\), \(36_{(188)}\),
    \(48_{(184)}\), \(60_{(180)}\), \(72_{(176)}\), \(84_{(172)}\),
    \(96_{(168)}\), \(108_{(164)}\), \(120_{(160)}\), \(132_{(156)}\),
    \(144_{(152)}\), \(156_{(48)}\), \(168_{(44)}\), \(180_{(40)}\),
    \(192_{(36)}\), \(204_{(32)}\), \(216_{(28)}\), \(228_{(24)}\),
    \(240_{(20)}\), \(252_{(16)}\), \(264_{(12)}\), \(276_{(8)}\),
    \(288_{(4)}\) \\
    12 & \(\frac{3}{8}\) & \(96_{(20)}\), \(192_{(4)}\) \\
    12 & \(\frac{3}{7}\) & \(84_{(20)}\), \(168_{(4)}\) \\
    12 & \(\frac{1}{2}\) & \(24_{(100)}\), \(48_{(172)}\), \(72_{(92)}\),
    \(96_{(160)}\), \(120_{(48)}\), \(144_{(104)}\), \(168_{(32)}\),
    \(192_{(84)}\), \(216_{(16)}\), \(240_{(32)}\), \(264_{(8)}\),
    \(288_{(20)}\), \(336_{(8)}\), \(384_{(4)}\) \\
    12 & \(\frac{3}{5}\) & \(60_{(36)}\), \(120_{(32)}\), \(180_{(8)}\),
    \(240_{(4)}\) \\
    12 & \(\frac{2}{3}\) & \(24_{(100)}\), \(48_{(96)}\), \(72_{(92)}\),
    \(96_{(88)}\), \(120_{(84)}\), \(144_{(80)}\), \(168_{(24)}\),
    \(192_{(20)}\), \(216_{(16)}\), \(240_{(12)}\), \(264_{(8)}\),
    \(288_{(4)}\) \\
    12 & \(\frac{3}{4}\) & \(48_{(52)}\), \(96_{(48)}\), \(144_{(44)}\),
    \(192_{(12)}\), \(240_{(8)}\), \(288_{(4)}\) \\
    12 & \(1\) & \(12_{(180)}\), \(24_{(284)}\), \(36_{(240)}\),
    \(48_{(364)}\), \(60_{(128)}\), \(72_{(280)}\), \(84_{(104)}\),
    \(96_{(276)}\), \(108_{(148)}\), \(120_{(136)}\), \(132_{(64)}\),
    \(144_{(240)}\), \(156_{(56)}\), \(168_{(80)}\), \(180_{(56)}\),
    \(192_{(132)}\), \(204_{(24)}\), \(216_{(52)}\), \(228_{(16)}\),
    \(240_{(56)}\), \(252_{(16)}\), \(264_{(16)}\), \(288_{(32)}\),
    \(300_{(8)}\), \(336_{(16)}\), \(384_{(4)}\) \\
    12 & \(\frac{4}{3}\) & \(48_{(52)}\), \(96_{(48)}\), \(144_{(44)}\),
    \(192_{(12)}\), \(240_{(8)}\), \(288_{(4)}\) \\
    12 & \(\frac{3}{2}\) & \(24_{(100)}\), \(48_{(96)}\), \(72_{(92)}\),
    \(96_{(88)}\), \(120_{(84)}\), \(144_{(80)}\), \(168_{(24)}\),
    \(192_{(20)}\), \(216_{(16)}\), \(240_{(12)}\), \(264_{(8)}\),
    \(288_{(4)}\) \\
    12 & \(\frac{5}{3}\) & \(60_{(36)}\), \(120_{(32)}\), \(180_{(8)}\),
    \(240_{(4)}\) \\
    12 & \(2\) & \(24_{(100)}\), \(48_{(172)}\), \(72_{(92)}\),
    \(96_{(160)}\), \(120_{(48)}\), \(144_{(104)}\), \(168_{(32)}\),
    \(192_{(84)}\), \(216_{(16)}\), \(240_{(32)}\), \(264_{(8)}\),
    \(288_{(20)}\), \(336_{(8)}\), \(384_{(4)}\) \\
    12 & \(\frac{7}{3}\) & \(84_{(20)}\), \(168_{(4)}\) \\
    12 & \(\frac{8}{3}\) & \(96_{(20)}\), \(192_{(4)}\) \\
    12 & \(3\) & \(12_{(196)}\), \(24_{(192)}\), \(36_{(188)}\),
    \(48_{(184)}\), \(60_{(180)}\), \(72_{(176)}\), \(84_{(172)}\),
    \(96_{(168)}\), \(108_{(164)}\), \(120_{(160)}\), \(132_{(156)}\),
    \(144_{(152)}\), \(156_{(48)}\), \(168_{(44)}\), \(180_{(40)}\),
    \(192_{(36)}\), \(204_{(32)}\), \(216_{(28)}\), \(228_{(24)}\),
    \(240_{(20)}\), \(252_{(16)}\), \(264_{(12)}\), \(276_{(8)}\),
    \(288_{(4)}\) \\
    12 & \(\frac{10}{3}\) & \(120_{(20)}\), \(240_{(4)}\) \\
    12 & \(\frac{11}{3}\) & \(132_{(20)}\), \(264_{(4)}\) \\
    12 & \(4\) & \(48_{(52)}\), \(96_{(48)}\), \(144_{(44)}\),
    \(192_{(12)}\), \(240_{(8)}\), \(288_{(4)}\) \\
    13 & \(\frac{3}{13}\) & \(156_{(20)}\), \(312_{(4)}\) \\
    13 & \(\frac{1}{4}\) & \(48_{(52)}\), \(96_{(48)}\), \(144_{(44)}\),
    \(192_{(12)}\), \(240_{(8)}\), \(288_{(4)}\) \\
    13 & \(\frac{3}{11}\) & \(132_{(20)}\), \(264_{(4)}\) \\
    13 & \(\frac{3}{10}\) & \(120_{(20)}\), \(240_{(4)}\) \\
    13 & \(\frac{1}{3}\) & \(12_{(212)}\), \(24_{(208)}\), \(36_{(204)}\),
    \(48_{(200)}\), \(60_{(196)}\), \(72_{(192)}\), \(84_{(188)}\),
    \(96_{(184)}\), \(108_{(180)}\), \(120_{(176)}\), \(132_{(172)}\),
    \(144_{(168)}\), \(156_{(164)}\), \(168_{(52)}\), \(180_{(48)}\),
    \(192_{(44)}\), \(204_{(40)}\), \(216_{(36)}\), \(228_{(32)}\),
    \(240_{(28)}\), \(252_{(24)}\), \(264_{(20)}\), \(276_{(16)}\),
    \(288_{(12)}\), \(300_{(8)}\), \(312_{(4)}\) \\
    13 & \(\frac{3}{8}\) & \(96_{(20)}\), \(192_{(4)}\) \\
    13 & \(\frac{3}{7}\) & \(84_{(20)}\), \(168_{(4)}\) \\
    13 & \(\frac{1}{2}\) & \(24_{(100)}\), \(48_{(172)}\), \(72_{(92)}\),
    \(96_{(160)}\), \(120_{(48)}\), \(144_{(104)}\), \(168_{(32)}\),
    \(192_{(84)}\), \(216_{(16)}\), \(240_{(32)}\), \(264_{(8)}\),
    \(288_{(20)}\), \(336_{(8)}\), \(384_{(4)}\) \\
    13 & \(\frac{3}{5}\) & \(60_{(36)}\), \(120_{(32)}\), \(180_{(8)}\),
    \(240_{(4)}\) \\
    13 & \(\frac{2}{3}\) & \(24_{(100)}\), \(48_{(96)}\), \(72_{(92)}\),
    \(96_{(88)}\), \(120_{(84)}\), \(144_{(80)}\), \(168_{(24)}\),
    \(192_{(20)}\), \(216_{(16)}\), \(240_{(12)}\), \(264_{(8)}\),
    \(288_{(4)}\) \\
    13 & \(\frac{3}{4}\) & \(48_{(52)}\), \(96_{(48)}\), \(144_{(44)}\),
    \(192_{(12)}\), \(240_{(8)}\), \(288_{(4)}\) \\
    13 & \(1\) & \(12_{(180)}\), \(24_{(284)}\), \(36_{(240)}\),
    \(48_{(364)}\), \(60_{(128)}\), \(72_{(280)}\), \(84_{(104)}\),
    \(96_{(276)}\), \(108_{(148)}\), \(120_{(136)}\), \(132_{(64)}\),
    \(144_{(240)}\), \(156_{(56)}\), \(168_{(80)}\), \(180_{(56)}\),
    \(192_{(132)}\), \(204_{(24)}\), \(216_{(52)}\), \(228_{(16)}\),
    \(240_{(56)}\), \(252_{(16)}\), \(264_{(16)}\), \(288_{(32)}\),
    \(300_{(8)}\), \(336_{(16)}\), \(384_{(4)}\) \\
    13 & \(\frac{4}{3}\) & \(48_{(52)}\), \(96_{(48)}\), \(144_{(44)}\),
    \(192_{(12)}\), \(240_{(8)}\), \(288_{(4)}\) \\
    13 & \(\frac{3}{2}\) & \(24_{(100)}\), \(48_{(96)}\), \(72_{(92)}\),
    \(96_{(88)}\), \(120_{(84)}\), \(144_{(80)}\), \(168_{(24)}\),
    \(192_{(20)}\), \(216_{(16)}\), \(240_{(12)}\), \(264_{(8)}\),
    \(288_{(4)}\) \\
    13 & \(\frac{5}{3}\) & \(60_{(36)}\), \(120_{(32)}\), \(180_{(8)}\),
    \(240_{(4)}\) \\
    13 & \(2\) & \(24_{(100)}\), \(48_{(172)}\), \(72_{(92)}\),
    \(96_{(160)}\), \(120_{(48)}\), \(144_{(104)}\), \(168_{(32)}\),
    \(192_{(84)}\), \(216_{(16)}\), \(240_{(32)}\), \(264_{(8)}\),
    \(288_{(20)}\), \(336_{(8)}\), \(384_{(4)}\) \\
    13 & \(\frac{7}{3}\) & \(84_{(20)}\), \(168_{(4)}\) \\
    13 & \(\frac{8}{3}\) & \(96_{(20)}\), \(192_{(4)}\) \\
    13 & \(3\) & \(12_{(212)}\), \(24_{(208)}\), \(36_{(204)}\),
    \(48_{(200)}\), \(60_{(196)}\), \(72_{(192)}\), \(84_{(188)}\),
    \(96_{(184)}\), \(108_{(180)}\), \(120_{(176)}\), \(132_{(172)}\),
    \(144_{(168)}\), \(156_{(164)}\), \(168_{(52)}\), \(180_{(48)}\),
    \(192_{(44)}\), \(204_{(40)}\), \(216_{(36)}\), \(228_{(32)}\),
    \(240_{(28)}\), \(252_{(24)}\), \(264_{(20)}\), \(276_{(16)}\),
    \(288_{(12)}\), \(300_{(8)}\), \(312_{(4)}\) \\
    13 & \(\frac{10}{3}\) & \(120_{(20)}\), \(240_{(4)}\) \\
    13 & \(\frac{11}{3}\) & \(132_{(20)}\), \(264_{(4)}\) \\
    13 & \(4\) & \(48_{(52)}\), \(96_{(48)}\), \(144_{(44)}\),
    \(192_{(12)}\), \(240_{(8)}\), \(288_{(4)}\) \\
    13 & \(\frac{13}{3}\) & \(156_{(20)}\), \(312_{(4)}\) \\
    14 & \(\frac{3}{14}\) & \(168_{(20)}\), \(336_{(4)}\) \\
    14 & \(\frac{3}{13}\) & \(156_{(20)}\), \(312_{(4)}\) \\
    14 & \(\frac{1}{4}\) & \(48_{(52)}\), \(96_{(48)}\), \(144_{(44)}\),
    \(192_{(12)}\), \(240_{(8)}\), \(288_{(4)}\) \\
    14 & \(\frac{3}{11}\) & \(132_{(20)}\), \(264_{(4)}\) \\
    14 & \(\frac{3}{10}\) & \(120_{(20)}\), \(240_{(4)}\) \\
    14 & \(\frac{1}{3}\) & \(12_{(228)}\), \(24_{(224)}\), \(36_{(220)}\),
    \(48_{(216)}\), \(60_{(212)}\), \(72_{(208)}\), \(84_{(204)}\),
    \(96_{(200)}\), \(108_{(196)}\), \(120_{(192)}\), \(132_{(188)}\),
    \(144_{(184)}\), \(156_{(180)}\), \(168_{(176)}\), \(180_{(56)}\),
    \(192_{(52)}\), \(204_{(48)}\), \(216_{(44)}\), \(228_{(40)}\),
    \(240_{(36)}\), \(252_{(32)}\), \(264_{(28)}\), \(276_{(24)}\),
    \(288_{(20)}\), \(300_{(16)}\), \(312_{(12)}\), \(324_{(8)}\),
    \(336_{(4)}\) \\
    14 & \(\frac{3}{8}\) & \(96_{(20)}\), \(192_{(4)}\) \\
    14 & \(\frac{3}{7}\) & \(84_{(36)}\), \(168_{(32)}\), \(252_{(8)}\),
    \(336_{(4)}\) \\
    14 & \(\frac{1}{2}\) & \(24_{(100)}\), \(48_{(172)}\), \(72_{(92)}\),
    \(96_{(160)}\), \(120_{(48)}\), \(144_{(104)}\), \(168_{(32)}\),
    \(192_{(84)}\), \(216_{(16)}\), \(240_{(32)}\), \(264_{(8)}\),
    \(288_{(20)}\), \(336_{(8)}\), \(384_{(4)}\) \\
    14 & \(\frac{3}{5}\) & \(60_{(36)}\), \(120_{(32)}\), \(180_{(8)}\),
    \(240_{(4)}\) \\
    14 & \(\frac{2}{3}\) & \(24_{(116)}\), \(48_{(112)}\), \(72_{(108)}\),
    \(96_{(104)}\), \(120_{(100)}\), \(144_{(96)}\), \(168_{(92)}\),
    \(192_{(28)}\), \(216_{(24)}\), \(240_{(20)}\), \(264_{(16)}\),
    \(288_{(12)}\), \(312_{(8)}\), \(336_{(4)}\) \\
    14 & \(\frac{3}{4}\) & \(48_{(52)}\), \(96_{(48)}\), \(144_{(44)}\),
    \(192_{(12)}\), \(240_{(8)}\), \(288_{(4)}\) \\
    14 & \(1\) & \(12_{(180)}\), \(24_{(284)}\), \(36_{(240)}\),
    \(48_{(364)}\), \(60_{(128)}\), \(72_{(280)}\), \(84_{(104)}\),
    \(96_{(276)}\), \(108_{(148)}\), \(120_{(136)}\), \(132_{(64)}\),
    \(144_{(240)}\), \(156_{(56)}\), \(168_{(80)}\), \(180_{(56)}\),
    \(192_{(132)}\), \(204_{(24)}\), \(216_{(52)}\), \(228_{(16)}\),
    \(240_{(56)}\), \(252_{(16)}\), \(264_{(16)}\), \(288_{(32)}\),
    \(300_{(8)}\), \(336_{(16)}\), \(384_{(4)}\) \\
    14 & \(\frac{4}{3}\) & \(48_{(52)}\), \(96_{(48)}\), \(144_{(44)}\),
    \(192_{(12)}\), \(240_{(8)}\), \(288_{(4)}\) \\
    14 & \(\frac{3}{2}\) & \(24_{(116)}\), \(48_{(112)}\), \(72_{(108)}\),
    \(96_{(104)}\), \(120_{(100)}\), \(144_{(96)}\), \(168_{(92)}\),
    \(192_{(28)}\), \(216_{(24)}\), \(240_{(20)}\), \(264_{(16)}\),
    \(288_{(12)}\), \(312_{(8)}\), \(336_{(4)}\) \\
    14 & \(\frac{5}{3}\) & \(60_{(36)}\), \(120_{(32)}\), \(180_{(8)}\),
    \(240_{(4)}\) \\
    14 & \(2\) & \(24_{(100)}\), \(48_{(172)}\), \(72_{(92)}\),
    \(96_{(160)}\), \(120_{(48)}\), \(144_{(104)}\), \(168_{(32)}\),
    \(192_{(84)}\), \(216_{(16)}\), \(240_{(32)}\), \(264_{(8)}\),
    \(288_{(20)}\), \(336_{(8)}\), \(384_{(4)}\) \\
    14 & \(\frac{7}{3}\) & \(84_{(36)}\), \(168_{(32)}\), \(252_{(8)}\),
    \(336_{(4)}\) \\
    14 & \(\frac{8}{3}\) & \(96_{(20)}\), \(192_{(4)}\) \\
    14 & \(3\) & \(12_{(228)}\), \(24_{(224)}\), \(36_{(220)}\),
    \(48_{(216)}\), \(60_{(212)}\), \(72_{(208)}\), \(84_{(204)}\),
    \(96_{(200)}\), \(108_{(196)}\), \(120_{(192)}\), \(132_{(188)}\),
    \(144_{(184)}\), \(156_{(180)}\), \(168_{(176)}\), \(180_{(56)}\),
    \(192_{(52)}\), \(204_{(48)}\), \(216_{(44)}\), \(228_{(40)}\),
    \(240_{(36)}\), \(252_{(32)}\), \(264_{(28)}\), \(276_{(24)}\),
    \(288_{(20)}\), \(300_{(16)}\), \(312_{(12)}\), \(324_{(8)}\),
    \(336_{(4)}\) \\
    14 & \(\frac{10}{3}\) & \(120_{(20)}\), \(240_{(4)}\) \\
    14 & \(\frac{11}{3}\) & \(132_{(20)}\), \(264_{(4)}\) \\
    14 & \(4\) & \(48_{(52)}\), \(96_{(48)}\), \(144_{(44)}\),
    \(192_{(12)}\), \(240_{(8)}\), \(288_{(4)}\) \\
    14 & \(\frac{13}{3}\) & \(156_{(20)}\), \(312_{(4)}\) \\
    14 & \(\frac{14}{3}\) & \(168_{(20)}\), \(336_{(4)}\) \\
    15 & \(\frac{1}{5}\) & \(60_{(52)}\), \(120_{(48)}\), \(180_{(44)}\),
    \(240_{(12)}\), \(300_{(8)}\), \(360_{(4)}\) \\
    15 & \(\frac{3}{14}\) & \(168_{(20)}\), \(336_{(4)}\) \\
    15 & \(\frac{3}{13}\) & \(156_{(20)}\), \(312_{(4)}\) \\
    15 & \(\frac{1}{4}\) & \(48_{(52)}\), \(96_{(48)}\), \(144_{(44)}\),
    \(192_{(12)}\), \(240_{(8)}\), \(288_{(4)}\) \\
    15 & \(\frac{3}{11}\) & \(132_{(20)}\), \(264_{(4)}\) \\
    15 & \(\frac{3}{10}\) & \(120_{(20)}\), \(240_{(4)}\) \\
    15 & \(\frac{1}{3}\) & \(12_{(244)}\), \(24_{(240)}\), \(36_{(236)}\),
    \(48_{(232)}\), \(60_{(228)}\), \(72_{(224)}\), \(84_{(220)}\),
    \(96_{(216)}\), \(108_{(212)}\), \(120_{(208)}\), \(132_{(204)}\),
    \(144_{(200)}\), \(156_{(196)}\), \(168_{(192)}\), \(180_{(188)}\),
    \(192_{(60)}\), \(204_{(56)}\), \(216_{(52)}\), \(228_{(48)}\),
    \(240_{(44)}\), \(252_{(40)}\), \(264_{(36)}\), \(276_{(32)}\),
    \(288_{(28)}\), \(300_{(24)}\), \(312_{(20)}\), \(324_{(16)}\),
    \(336_{(12)}\), \(348_{(8)}\), \(360_{(4)}\) \\
    15 & \(\frac{3}{8}\) & \(96_{(20)}\), \(192_{(4)}\) \\
    15 & \(\frac{2}{5}\) & \(120_{(36)}\), \(240_{(32)}\), \(360_{(8)}\),
    \(480_{(4)}\) \\
    15 & \(\frac{3}{7}\) & \(84_{(36)}\), \(168_{(32)}\), \(252_{(8)}\),
    \(336_{(4)}\) \\
    15 & \(\frac{1}{2}\) & \(24_{(132)}\), \(48_{(204)}\), \(72_{(124)}\),
    \(96_{(192)}\), \(120_{(116)}\), \(144_{(136)}\), \(168_{(56)}\),
    \(192_{(116)}\), \(216_{(40)}\), \(240_{(96)}\), \(264_{(24)}\),
    \(288_{(36)}\), \(312_{(16)}\), \(336_{(24)}\), \(360_{(8)}\),
    \(384_{(12)}\), \(432_{(8)}\), \(480_{(4)}\) \\
    15 & \(\frac{3}{5}\) & \(60_{(52)}\), \(120_{(48)}\), \(180_{(44)}\),
    \(240_{(12)}\), \(300_{(8)}\), \(360_{(4)}\) \\
    15 & \(\frac{2}{3}\) & \(24_{(116)}\), \(48_{(112)}\), \(72_{(108)}\),
    \(96_{(104)}\), \(120_{(100)}\), \(144_{(96)}\), \(168_{(92)}\),
    \(192_{(28)}\), \(216_{(24)}\), \(240_{(20)}\), \(264_{(16)}\),
    \(288_{(12)}\), \(312_{(8)}\), \(336_{(4)}\) \\
    15 & \(\frac{3}{4}\) & \(48_{(52)}\), \(96_{(48)}\), \(144_{(44)}\),
    \(192_{(12)}\), \(240_{(8)}\), \(288_{(4)}\) \\
    15 & \(\frac{4}{5}\) & \(240_{(20)}\), \(480_{(4)}\) \\
    15 & \(1\) & \(12_{(308)}\), \(24_{(412)}\), \(36_{(368)}\),
    \(48_{(492)}\), \(60_{(408)}\), \(72_{(408)}\), \(84_{(232)}\),
    \(96_{(404)}\), \(108_{(268)}\), \(120_{(400)}\), \(132_{(192)}\),
    \(144_{(368)}\), \(156_{(168)}\), \(168_{(192)}\), \(180_{(304)}\),
    \(192_{(252)}\), \(204_{(136)}\), \(216_{(148)}\), \(228_{(112)}\),
    \(240_{(288)}\), \(252_{(104)}\), \(264_{(96)}\), \(276_{(80)}\),
    \(288_{(104)}\), \(300_{(156)}\), \(312_{(56)}\), \(324_{(48)}\),
    \(336_{(64)}\), \(348_{(40)}\), \(360_{(64)}\), \(372_{(32)}\),
    \(384_{(36)}\), \(396_{(16)}\), \(408_{(8)}\), \(420_{(48)}\),
    \(432_{(16)}\), \(444_{(16)}\), \(480_{(32)}\), \(492_{(8)}\),
    \(540_{(16)}\), \(600_{(4)}\) \\
    15 & \(\frac{5}{4}\) & \(240_{(20)}\), \(480_{(4)}\) \\
    15 & \(\frac{4}{3}\) & \(48_{(52)}\), \(96_{(48)}\), \(144_{(44)}\),
    \(192_{(12)}\), \(240_{(8)}\), \(288_{(4)}\) \\
    15 & \(\frac{3}{2}\) & \(24_{(116)}\), \(48_{(112)}\), \(72_{(108)}\),
    \(96_{(104)}\), \(120_{(100)}\), \(144_{(96)}\), \(168_{(92)}\),
    \(192_{(28)}\), \(216_{(24)}\), \(240_{(20)}\), \(264_{(16)}\),
    \(288_{(12)}\), \(312_{(8)}\), \(336_{(4)}\) \\
    15 & \(\frac{5}{3}\) & \(60_{(52)}\), \(120_{(48)}\), \(180_{(44)}\),
    \(240_{(12)}\), \(300_{(8)}\), \(360_{(4)}\) \\
    15 & \(2\) & \(24_{(132)}\), \(48_{(204)}\), \(72_{(124)}\),
    \(96_{(192)}\), \(120_{(116)}\), \(144_{(136)}\), \(168_{(56)}\),
    \(192_{(116)}\), \(216_{(40)}\), \(240_{(96)}\), \(264_{(24)}\),
    \(288_{(36)}\), \(312_{(16)}\), \(336_{(24)}\), \(360_{(8)}\),
    \(384_{(12)}\), \(432_{(8)}\), \(480_{(4)}\) \\
    15 & \(\frac{7}{3}\) & \(84_{(36)}\), \(168_{(32)}\), \(252_{(8)}\),
    \(336_{(4)}\) \\
    15 & \(\frac{5}{2}\) & \(120_{(36)}\), \(240_{(32)}\), \(360_{(8)}\),
    \(480_{(4)}\) \\
    15 & \(\frac{8}{3}\) & \(96_{(20)}\), \(192_{(4)}\) \\
    15 & \(3\) & \(12_{(244)}\), \(24_{(240)}\), \(36_{(236)}\),
    \(48_{(232)}\), \(60_{(228)}\), \(72_{(224)}\), \(84_{(220)}\),
    \(96_{(216)}\), \(108_{(212)}\), \(120_{(208)}\), \(132_{(204)}\),
    \(144_{(200)}\), \(156_{(196)}\), \(168_{(192)}\), \(180_{(188)}\),
    \(192_{(60)}\), \(204_{(56)}\), \(216_{(52)}\), \(228_{(48)}\),
    \(240_{(44)}\), \(252_{(40)}\), \(264_{(36)}\), \(276_{(32)}\),
    \(288_{(28)}\), \(300_{(24)}\), \(312_{(20)}\), \(324_{(16)}\),
    \(336_{(12)}\), \(348_{(8)}\), \(360_{(4)}\) \\
    15 & \(\frac{10}{3}\) & \(120_{(20)}\), \(240_{(4)}\) \\
    15 & \(\frac{11}{3}\) & \(132_{(20)}\), \(264_{(4)}\) \\
    15 & \(4\) & \(48_{(52)}\), \(96_{(48)}\), \(144_{(44)}\),
    \(192_{(12)}\), \(240_{(8)}\), \(288_{(4)}\) \\
    15 & \(\frac{13}{3}\) & \(156_{(20)}\), \(312_{(4)}\) \\
    15 & \(\frac{14}{3}\) & \(168_{(20)}\), \(336_{(4)}\) \\
    15 & \(5\) & \(60_{(52)}\), \(120_{(48)}\), \(180_{(44)}\),
    \(240_{(12)}\), \(300_{(8)}\), \(360_{(4)}\) \\
\end{longtable}


\section{Additional remarks on Hecke correspondence}
\label{app:hecke}
\subsection{Relation between $\Gamma_0(p)$ and the Hecke correspondence}
The congruence subgroup $\Gamma_0(p)$ is defined by
\begin{align}
    \Gamma_0(p) = \Bigg\{ 
    \begin{pmatrix}
        a & b\\
        c & d
    \end{pmatrix}
    \in \Gamma = {\rm SL}(2,\mathbb{Z})\ \Big|\ c \equiv 0\pmod p
    \Bigg\}.
\end{align}
The coset decomposition of $\Gamma = {\rm SL}(2,\mathbb{Z})$ with respect to $\Gamma_0(p)$ is given by
\begin{align}
    \Gamma = \Gamma_0(p) \sqcup \Gamma_0(p)S \sqcup \Gamma_0(p)ST\sqcup \Gamma_0(p)ST^2 \sqcup \cdots \Gamma_0(p)ST^{p-1} ,
\end{align}
\begin{align}
    S=
    \begin{pmatrix}
        0 & 1 \\ -1 &0
    \end{pmatrix}, \qquad 
    T=\begin{pmatrix}
        1 & 1 \\ 0 & 1
    \end{pmatrix}.
\end{align}
One can show that the cosets of $\Gamma_0(p)$ in $\Gamma$ are in one-to-one correspondence with the branches of the Hecke correspondence. 

To describe this correspondence, let $\alpha$ be the $2\times2$ matrix given by
\begin{align}
    \alpha = 
    \begin{pmatrix}
        p & 0\\
        0 & 1
    \end{pmatrix}.
\end{align}
Note that $\alpha$ does not belong to $\Gamma$, since $\det\alpha = p \neq 1$.

To see this correspondence intuitively, first consider a coset representative $\gamma = ST^k$. Applying $\gamma$, then $\alpha$, and finally $S$ to $u$ gives the branch $u \mapsto (u+k)/p$. For the identity representative, applying $\alpha$ alone gives the remaining branch $u \mapsto pu$.
\begin{align}
    u \xrightarrow{ST^k} -\frac{1}{u+k} \xrightarrow{\alpha} -\frac{p}{u+k}\xrightarrow{S} \frac{u+k}{p},
\end{align}
where $k = 0,1,...,p-1$. To establish this one-to-one correspondence, it suffices to show that, for generic $u\in\mathbb{H}$ and any $\gamma_1, \gamma_2 \in\Gamma$,
\begin{align}
    [\alpha\gamma_1u] = [\alpha\gamma_2u] \Leftrightarrow \Gamma_0(p)\gamma_1 = \Gamma_0(p)\gamma_2.
\end{align}
To prove the forward implication, suppose that $[\alpha\gamma_1u] = [\alpha\gamma_2u]$. We show that $\Gamma_0(p)\gamma_1 = \Gamma_0(p)\gamma_2$. By definition, there exists $g\in\Gamma$ such that
\begin{align}
    \alpha\gamma_2 = g\alpha\gamma_1.
\end{align}
Solving for $g$ and writing
\begin{align}
    \gamma_2\gamma^{-1}_1 = 
    \begin{pmatrix}
        a & b\\
        c & d
    \end{pmatrix},
\end{align}
we obtain
\begin{align}
    g = \alpha\gamma_2\gamma^{-1}_1\alpha^{-1} = 
    \begin{pmatrix}
        a & pb\\
        c/p & d
    \end{pmatrix}.
\end{align}
Since $g\in \Gamma$, its lower-left entry $c/p$ is an integer. Hence $p\mid c$, so $\gamma_2\gamma^{-1}_1\in \Gamma_0(p)$. It follows that $\Gamma_0(p)\gamma_1 = \Gamma_0(p)\gamma_2$.

Conversely, suppose that $\Gamma_0(p)\gamma_1 = \Gamma_0(p)\gamma_2$. Then there exists $h\in\Gamma_0(p)$ such that $\gamma_2 = h\gamma_1$. Substituting $\gamma_2 = h\gamma_1$, we obtain
\begin{align}
    [\alpha\gamma_2u] = [\alpha h\gamma_1u] = [(\alpha h\alpha^{-1})\alpha\gamma_1u].
\end{align}
Since $h\in\Gamma_0(p)$, we have $\alpha h\alpha^{-1}\in\Gamma$. Hence $[\alpha\gamma_2u] = [\alpha\gamma_1u]$ for every $u\in\mathbb{H}$, so $\gamma_1$ and $\gamma_2$ determine the same branch of the Hecke correspondence.

\subsection{The full Hecke orbit of a CM point}

It is well known that two elliptic curves with complex multiplication are isogenous over $\mathbb{C}$ if and only if they have the same CM field~\cite{Shimura1971}. In this subsection, we give an elementary and constructive proof of the corresponding statement in terms of Hecke correspondence.

Let $u_0$ be a CM point and $K = \mathbb{Q}(u_0)$ be the imaginary
quadratic field to which $u_0$ belongs.
First, we note that the $p$-Hecke correspondence preserves
the imaginary quadratic field.
Indeed, for each branch of the $p$-Hecke correspondence, we have
\begin{align}
    \mathbb{Q}(pu) = \mathbb{Q}(u), \quad
    \mathbb{Q}\left(\frac{u+b}{p}\right) = \mathbb{Q}(u),
    \quad b = 0,1,\ldots,p-1.
\end{align}
Since the $SL(2,\mathbb{Z})$ transformation mapping a point to
the fundamental domain and its inverse are both M\"obius
transformations with rational coefficients,
they also preserve the imaginary quadratic field.

We now consider successive applications of Hecke correspondences,
allowing the prime $p$ to vary at each step.
In this case, we can obtain all points in the fundamental domain
belonging to the same imaginary quadratic field $K$ as $u_0$.
Here, we allow the discriminant $D$ to change at intermediate steps.
Let $\mathcal{O}_{\mathrm{all}}([u_0])$ denote the set of points
obtained from $[u_0]$ by finitely many applications of Hecke
correspondences for arbitrary primes.
Then, the statement to be shown is
\begin{align}
    \mathcal{O}_{\mathrm{all}}([u_0])
    = \{ [v]\ |\ v \in K\cap\mathbb{H} \},
    \quad
    \mathbb{H} = \{ z\in\mathbb{C}\ |\ \mathrm{Im}\,z > 0 \}.
    \label{eq:hecke_orbit_all}
\end{align}
Here, $[v]$ denotes the equivalence class of $v$ under
$SL(2,\mathbb{Z})$, and equivalent points on the boundary of
the fundamental domain are identified with each other.

To prove Eq.~\eqref{eq:hecke_orbit_all}, let us consider
an arbitrary point $v\in K\cap\mathbb{H}$.
In the following, we work with representatives in $\mathbb{H}$
without mapping them to the fundamental domain at each step.
Since $1$ and $u_0$ form a basis of $K$ over $\mathbb{Q}$,
$v$ can be written as
\begin{align}
    v = r+tu_0, \quad r,t\in\mathbb{Q}.
\end{align}
Since $\mathrm{Im}\,v = t\,\mathrm{Im}\,u_0 > 0$,
we have $t>0$.
Hence, by taking a common denominator of $r$ and $t$, we obtain
\begin{align}
    v = \frac{au_0+b}{m},
    \quad a,m\in\mathbb{Z}_{>0}, \quad b\in\mathbb{Z}.
    \label{eq:hecke_general_point}
\end{align}
Since the integer translation $v\mapsto v+n$ with $n\in\mathbb{Z}$
is a modular transformation, we can take $0\leq b<m$
without loss of generality.

First, we consider the prime factorization of $a$.
By successively applying the branch $[w]\mapsto[pw]$
of the $p$-Hecke correspondence for each prime factor $p$ of $a$,
counted with multiplicity, we obtain $[au_0]$ from $[u_0]$.

Next, for $m>1$, we consider the prime factorization of $m$
given by
\begin{align}
    m = q_1q_2\cdots q_\ell,
\end{align}
where $q_1,q_2,\ldots,q_\ell$ are not necessarily distinct.
Since $0\leq b<m$, by successively dividing $b$ and
the resulting quotients by $q_1,q_2,\ldots,q_\ell$,
respectively, we can write
\begin{align}
    b &= b_1+q_1b_2+q_1q_2b_3+\cdots
    +q_1\cdots q_{\ell-1}b_\ell,
    \notag\\
    &\hspace{10mm} 0\leq b_j<q_j,
    \quad j=1,2,\ldots,\ell,
    \label{eq:hecke_b_expansion}
\end{align}
where $b_j$ is the remainder at the $j$-th step.
Thus, starting from $w_0=au_0$, we successively apply
the following transformations.
\begin{align}
    w_j = \frac{w_{j-1}+b_j}{q_j},
    \quad j=1,2,\ldots,\ell.
    \label{eq:hecke_successive}
\end{align}
Since $0\leq b_j<q_j$, each transformation in
Eq.~\eqref{eq:hecke_successive} corresponds to a branch of
the $q_j$-Hecke correspondence.
Using Eq.~\eqref{eq:hecke_b_expansion}, we obtain
\begin{align}
    w_\ell
    &= \frac{au_0+b_1+q_1b_2+\cdots
    +q_1\cdots q_{\ell-1}b_\ell}
    {q_1q_2\cdots q_\ell}
    \notag\\
    &= \frac{au_0+b}{m}
    = v.
\end{align}
For $m=1$, we have $[v]=[au_0]$,
and hence only the first procedure is required.

Thus, any point $[v]$ with $v\in K\cap\mathbb{H}$
can be obtained from $[u_0]$ by finitely many applications
of Hecke correspondences.
On the other hand, since both Hecke correspondences and
modular transformations preserve the imaginary quadratic field,
each element of $\mathcal{O}_{\mathrm{all}}([u_0])$
has a representative in $K\cap\mathbb{H}$.
Hence, we obtain Eq.~\eqref{eq:hecke_orbit_all}.

Note that it is essential to combine Hecke correspondences
for different primes.
For example, by applying the $2$-Hecke and $3$-Hecke
correspondences successively, we obtain
\begin{align}
    [i]\xrightarrow{2}[2i]\xrightarrow{3}[6i].
\end{align}
Since the discriminant of $i$ is $-4$ and the $p$-Hecke
correspondence maps the discriminant $D$ to either
$D$, $p^2D$, or $D/p^2$, the discriminant of any point
in the $p$-Hecke orbit of $[i]$ is of the form
$-4p^{2n}$ with $n\in\mathbb{Z}$.
On the other hand, the discriminant of $6i$ is
$-144=-4\cdot 2^2\cdot 3^2$.
Hence, $[6i]$ does not belong to the $p$-Hecke orbit
of $[i]$ for any fixed prime $p$.
Thus, the union of the $p$-Hecke orbits of $[i]$ over
all primes $p$ is a proper subset of
$\mathcal{O}_{\mathrm{all}}([i])$.

Let us now consider the set of CM points belonging to a fixed
imaginary quadratic field $K$,
\begin{align}
    X_K = \{ [u]\ |\ u\in K\cap\mathbb{H} \}.
    \label{eq:CM_points_K}
\end{align}
For a fixed prime $p$, let $\mathcal{O}_p([u])$ denote
the $p$-Hecke orbit of $[u]$, including $[u]$ itself.

First, we note that each step of the $p$-Hecke correspondence
can be reversed by applying the same correspondence.
Indeed, we have
\begin{align}
    [u] &\xrightarrow{p} [pu]
    \xrightarrow{p} [u], \notag\\
    {[u]} &\xrightarrow{p} \left[\frac{u+b}{p}\right]
    \xrightarrow{p} [u+b] = [u],
    \quad b=0,1,\ldots,p-1.
\end{align}
Here, we have used the fact that the integer translation
$u\mapsto u+b$ is a modular transformation.
Thus, if two $p$-Hecke orbits have a point in common,
any point in one orbit can be obtained from any point
in the other orbit by successive applications of
the $p$-Hecke correspondence.
Hence, any two $p$-Hecke orbits are either identical
or disjoint.

For $[u],[v]\in X_K$, we define the following relation.
\begin{align}
    [u]\sim_p[v]
    \quad\Longleftrightarrow\quad
    [v]\in\mathcal{O}_p([u]).
    \label{eq:hecke_equivalence_relation}
\end{align}
Since the $p$-Hecke correspondence preserves the imaginary
quadratic field and each step can be reversed,
$\sim_p$ defines an equivalence relation on $X_K$.
The corresponding equivalence classes are precisely
the $p$-Hecke orbits.
Therefore, we obtain the following disjoint union decomposition
of $X_K$.
\begin{align}
    X_K
    = \bigsqcup_{\lambda\in X_K/\sim_p}
    \mathcal{O}_p([u_\lambda]),
    \label{eq:hecke_disjoint_union}
\end{align}
where $[u_\lambda]$ is a representative of the equivalence
class $\lambda$.

This decomposition suggests a natural classification of
flux vacua in terms of Hecke orbits.
For a given imaginary quadratic field $K$ and a prime $p$,
we may regard two vacua whose associated CM points belong
to $K$ as equivalent if these points lie in the same
$p$-Hecke orbit.
By varying $p$, we thus obtain a family of classifications
of the vacua associated with $K$.
We leave a systematic study of these classifications,
their dependence on $K$ and $p$, and their physical
implications to future work.

\section{Derivation of the sextic equation using the resultant}
\label{app:Resultant}
We consider two non-holomorphic SUSY vacuum conditions for the complex structure modulus $u$ (\ref{eq:H1}) and (\ref{eq:H2})
\begin{equation}
    H_1(u,\bar{u})=0, \qquad H_2(u,\bar{u})=0.
\end{equation}
To eliminate $\bar{u}$ from these equations and derive a holomorphic polynomial equation depending only on $u$, we use the resultant.
First, we formally treat $u$ and $\bar{u}$ as independent variables and express each equation as a polynomial in $\bar{u}$ as follows,
\begin{align}
    4H_2&=p_3(u)\bar{u}^3+p_2(u)\bar{u}^2+p_1(u)\bar{u}+p_0(u),\\
    2H_1&=q_2(u)\bar{u}^2+q_1(u)\bar{u}+q_0(u).
\end{align}
The coefficients of the respective polynomials are explicitly given by
\begin{align}
    p_3(u)&=a_3+2a_4u, \qquad
    p_2(u)=a_2+3a_3u, \notag\\[0.3em]
    p_1(u)&=4a_1+2a_2u+3a_3u^2+2a_4u^3, \qquad
    p_0(u)=4a_0+4a_1u+a_2u^2+a_3u^3, \notag\\[0.3em]
    q_2(u)&=a_3+2a_4u, \qquad
    q_1(u)=a_2+4a_3u+2a_4u^2, \qquad
    q_0(u)=2a_1+a_2u+a_3u^2.
\end{align}
By constructing the $5 \times 5$ Sylvester matrix from the coefficients of those polynomials, the resultant with respect to $\bar{u}$ is given by
\begin{equation}
    \operatorname{Res}_{\bar{u}}(4H_2,2H_1)
    =
    \begin{vmatrix}
        p_3 & 0   & q_2 & 0   & 0   \\
        p_2 & p_3 & q_1 & q_2 & 0   \\
        p_1 & p_2 & q_0 & q_1 & q_2 \\
        p_0 & p_1 & 0   & q_0 & q_1 \\
        0   & p_0 & 0   & 0   & q_0
    \end{vmatrix}.
\end{equation}
We expand this determinant and simplify and factorize the resulting expression using the following two relations among the coefficients:
\begin{equation}
    p_3=q_2, \qquad p_2=q_1-uq_2.
\end{equation}
By substituting the explicit expressions for the coefficients and collecting terms according to the powers of $u$, the cancellation of higher-order terms leads to the following factorization of the resultant:
\begin{equation}
    \text{Res}_{\bar{u}}(4H_2,2H_1)=-8(a_3+2a_4u)^2P_6(u).
\end{equation}
Therefore, under the condition $a_3+2a_4u \neq 0$, we obtain a holomorphic polynomial equation of degree at most six depending only on $u$:
\begin{align}
    A_6u^6+A_5u^5+A_4u^4+A_3u^3+A_2u^2+A_1u+A_0=0,
\end{align}
with the coefficients in Eq.~(\ref{eq:holomoric-6-A}).

\section{Starscapes of quadratic equations and M\"obius transformations}
\label{app:starscapes}

In this section, we present plots of the roots of quadratic equations with integer coefficients and of their images under Möbius transformations by 
integer matrices.

\subsection{Quadratic equations}

\begin{figure}
    \centering
    \includegraphics[width=0.46\linewidth]{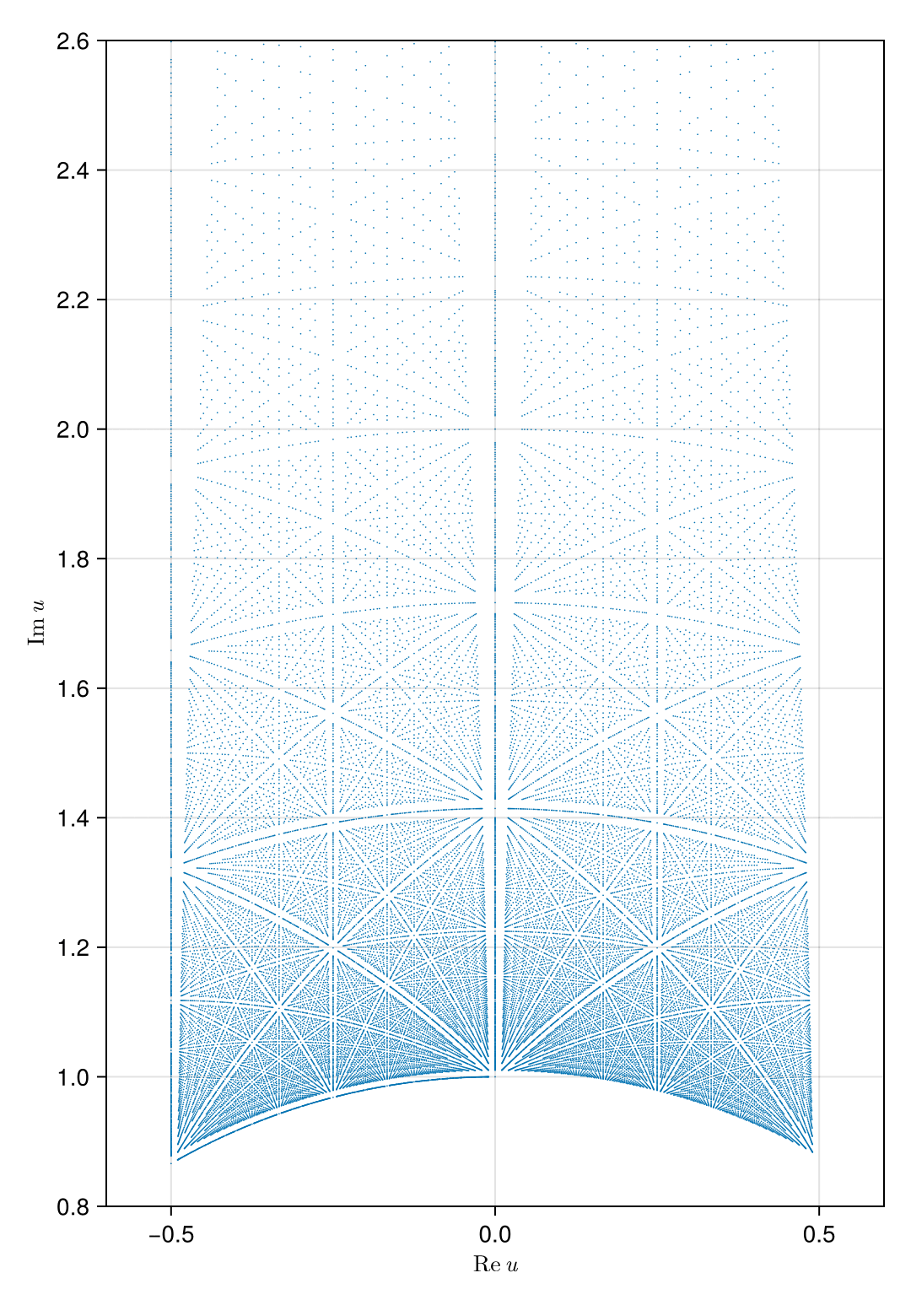}
    \caption{Roots $u$ of the quadratic equations $Au^2 + Bu + C = 0$ with $A, B, C = -50, \dots, +50$, mapped to the fundamental domain of $SL(2,\mathbb{Z})$, $|\mathrm{Re}\,u| \leq 1/2$, $|u| \geq 1$.}
    \label{fig:starscape_roots_fund}
\end{figure}

Consider the quadratic equation with integer coefficients
\begin{align}
    A u^2 + B u + C = 0 , \quad
    A, B, C \in \mathbb{Z} ,
\end{align}
and vary the coefficients in the box
\begin{align}
    A, B, C = -N, \dots, +N .
\end{align}
The roots $u$ in the upper half-plane form a characteristic pattern, and such plots are sometimes called ``algebraic number starscapes'' \cite{Harriss:2022starscapes}.
Since $u$ and its images under $SL(2,\mathbb{Z})$ are equivalent, we map the roots to the fundamental domain of $SL(2,\mathbb{Z})$, which is shown in Fig.~\ref{fig:starscape_roots_fund}.

\begin{figure}
    \centering
    \begin{minipage}{0.46\linewidth}
        \centering
        \includegraphics[width=\linewidth]{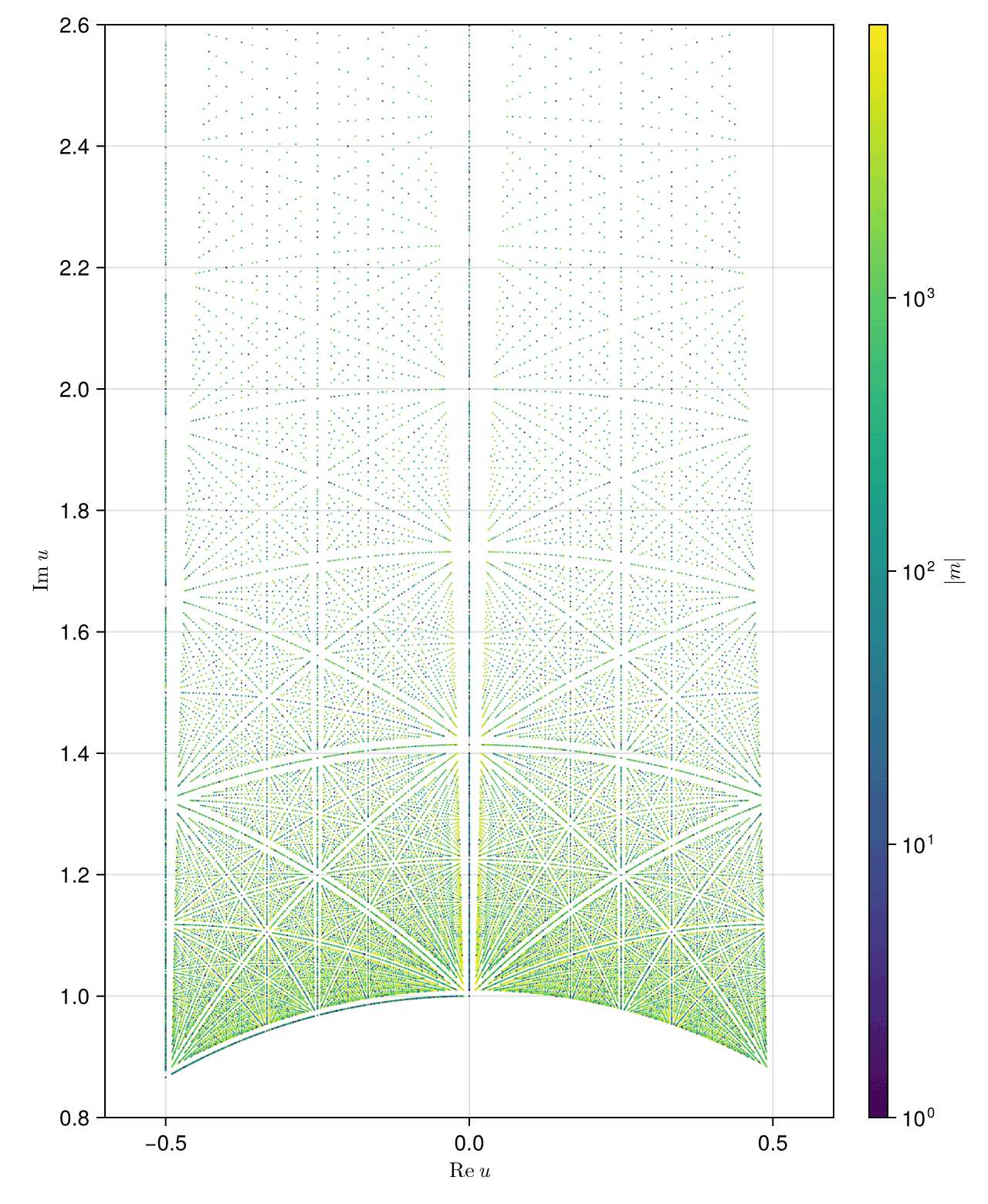}\\
        (a) Colored by $|m|$.
    \end{minipage}
    \hfill
    \begin{minipage}{0.46\linewidth}
        \centering
        \includegraphics[width=\linewidth]{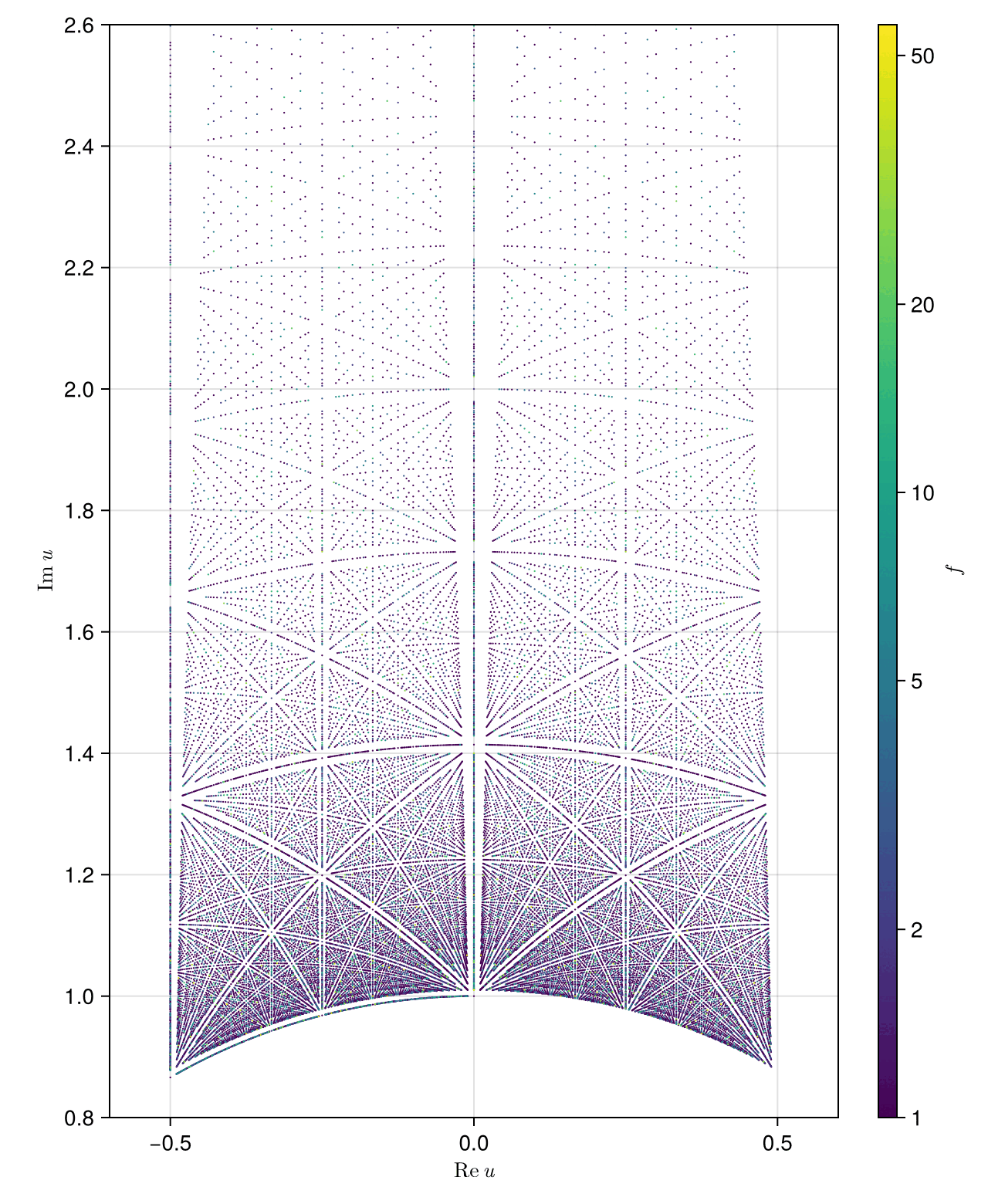}\\
        (b) Colored by the conductor $f$.
    \end{minipage}
    \caption{Points of Fig.~\ref{fig:starscape_roots_fund} colored by (a) $|m|$ of the field $\mathbb{Q}(\sqrt{m})$ and (b) the conductor $f$.}
    \label{fig:starscape_roots_fund_color}
\end{figure}

Each root $u$ belongs to an imaginary quadratic field $\mathbb{Q}(\sqrt{m})$, where $m < 0$ is square-free.
Writing the discriminant as $D = B^2 - 4AC = f^2 d_K$, where $d_K$ is the fundamental discriminant of $\mathbb{Q}(\sqrt{m})$ and $f$ is the conductor, we color the points of Fig.~\ref{fig:starscape_roots_fund} by $|m|$ and by $f$ in Fig.~\ref{fig:starscape_roots_fund_color}.

\subsection{Möbius transformations}

\begin{figure}
    \centering
    \begin{minipage}{0.45\linewidth}
        \centering
        \includegraphics[width=\linewidth]{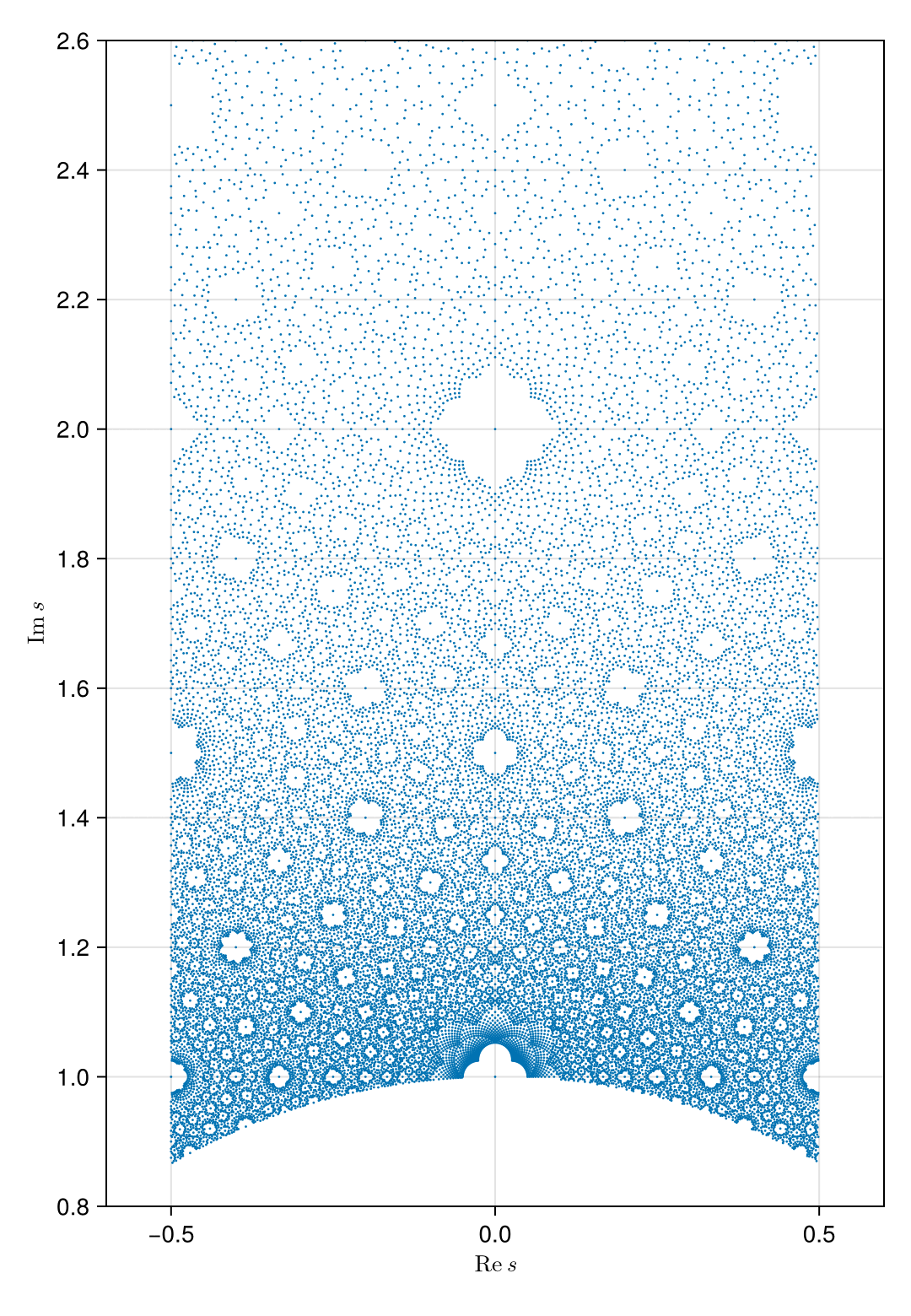}\\
        (a) $u = i$.
    \end{minipage}
    \hfill
    \begin{minipage}{0.45\linewidth}
        \centering
        \includegraphics[width=\linewidth]{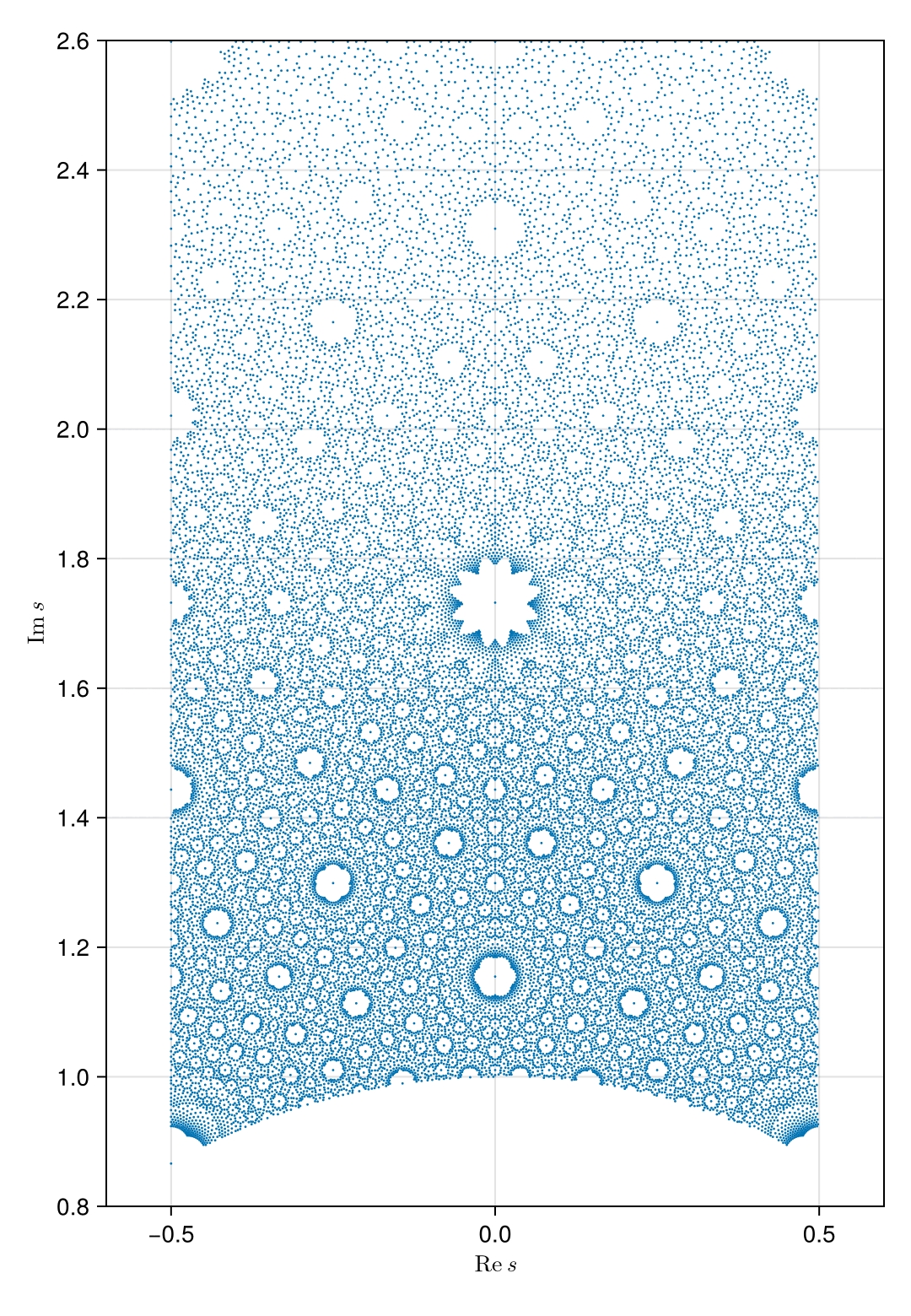}\\
        (b) $u = \omega$.
    \end{minipage}
    \caption{Points $s = \alpha u$ with $a, b, c, d = -20, \dots, +20$ mapped to the fundamental domain for (a) $u = i$ and (b) $u = \omega$.}
    \label{fig:starscape_M2Z_orbit_fund}
\end{figure}

Next, consider the transformation of a point $u$ in the upper half-plane by an integer matrix,
\begin{align}
    s = \alpha u = \frac{au + b}{cu + d} , \qquad
    \alpha = \pmqty{a & b \\ c & d} \in M_2(\mathbb{Z}) .
\end{align}
We fix the base point $u$ and vary the entries of the matrix in the box
\begin{align}
    a, b, c, d = -N, \dots, +N ,
\end{align}
keeping only the matrices with $\det \alpha > 0$, for which $\Im s > 0$.
Figure~\ref{fig:starscape_M2Z_orbit_fund} shows the resulting points $s$ mapped to the fundamental domain for $u = i$ and $u = \omega = e^{2\pi i/3}$.

\begin{figure}
  \centering
  \includegraphics[width=0.85\linewidth]{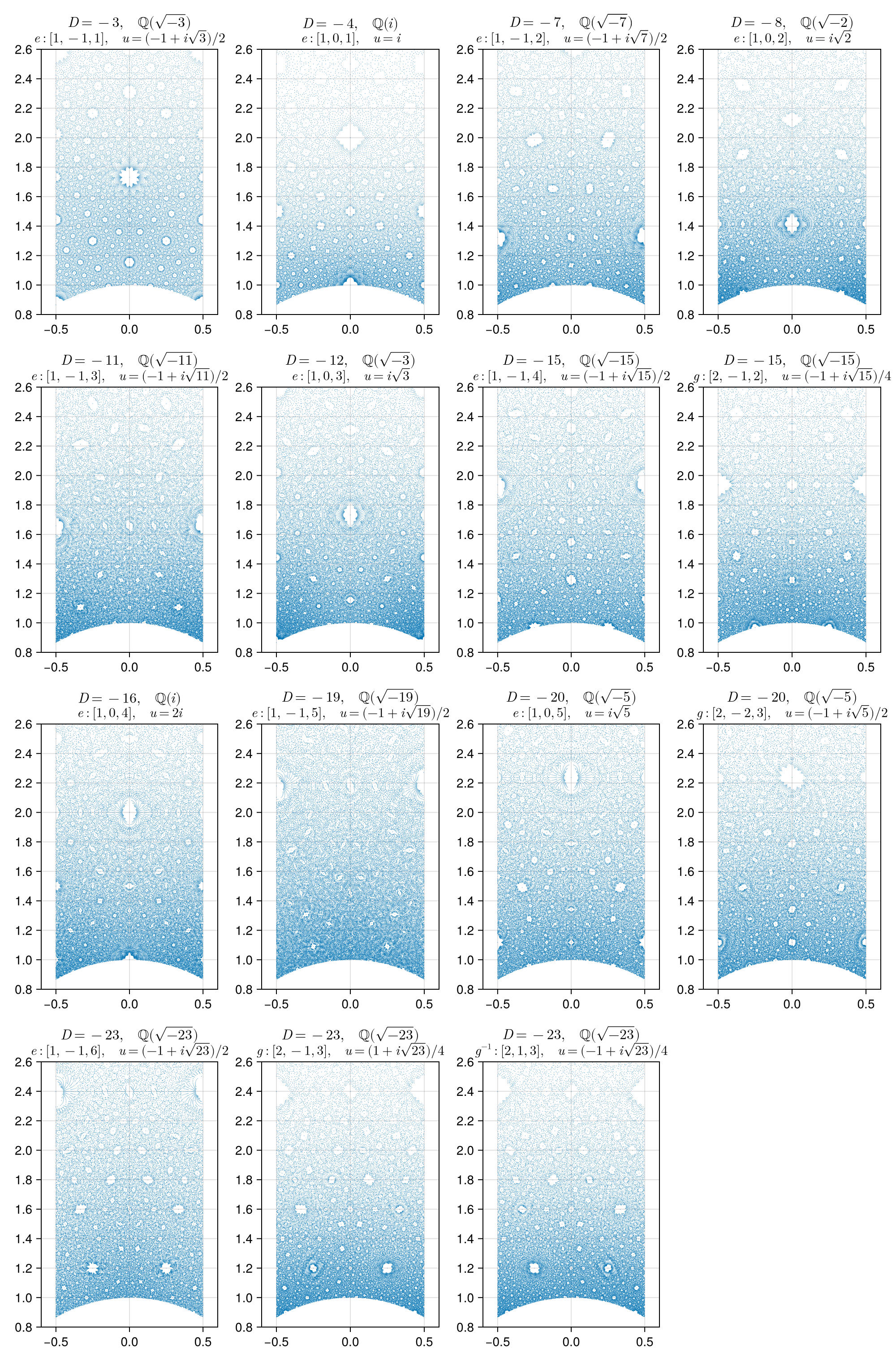}
  \caption{Points $s = \alpha u$ with $a, b, c, d = -20, \dots, +20$ mapped to the fundamental domain. The base point $u$ is taken to be each element $[A,B,C]$ of the class group for $D = -3, \dots, -23$ in Table~\ref{tab:starscape_class_groups} ($e$ is the identity and $g$ is a generator).}
  \label{fig:starscape_M2Z_orbit_fund_CM}
\end{figure}

We also take as the base point $u$ each element $[A,B,C]$ of the class group of discriminant $D$, namely the root in the upper half-plane of $Au^2 + Bu + C = 0$ listed in Table~\ref{tab:starscape_class_groups}.
The resulting points restricted to the fundamental domain are shown in Fig.~\ref{fig:starscape_M2Z_orbit_fund_CM}.

\begin{table}
    \centering
    \caption{Elements $[A,B,C]$ of the class group $\operatorname{Cl}(D)$ of discriminant $D$ and the corresponding roots $u$ in the upper half-plane. Here $e$ denotes the identity and $g$ a generator.}
    \label{tab:starscape_class_groups}
    \begin{tabular}{rccll}
    \hline
    $D$ & $\operatorname{Cl}(D)$ & Field & $[A,B,C]$ & $u$ \\ \hline
    $-3$ & $\mathbb{Z}_1$ & $\mathbb{Q}(\sqrt{-3})$ & $[1,-1,1]$ & $u_e = \frac{1+i\sqrt{3}}{2}$ \\
    $-4$ & $\mathbb{Z}_1$ & $\mathbb{Q}(i)$ & $[1,0,1]$ & $u_e = i$ \\
    $-7$ & $\mathbb{Z}_1$ & $\mathbb{Q}(\sqrt{-7})$ & $[1,-1,2]$ & $u_e = \frac{1+i\sqrt{7}}{2}$ \\
    $-8$ & $\mathbb{Z}_1$ & $\mathbb{Q}(\sqrt{-2})$ & $[1,0,2]$ & $u_e = i\sqrt{2}$ \\
    $-11$ & $\mathbb{Z}_1$ & $\mathbb{Q}(\sqrt{-11})$ & $[1,-1,3]$ & $u_e = \frac{1+i\sqrt{11}}{2}$ \\
    $-12$ & $\mathbb{Z}_1$ & $\mathbb{Q}(\sqrt{-3})$ & $[1,0,3]$ & $u_e = i\sqrt{3}$ \\
    $-15$ & $\mathbb{Z}_2$ & $\mathbb{Q}(\sqrt{-15})$ & $[1,-1,4]$ & $u_e = \frac{1+i\sqrt{15}}{2}$ \\
    & & & $[2,-1,2]$ & $u_g = \frac{1+i\sqrt{15}}{4}$ \\
    $-16$ & $\mathbb{Z}_1$ & $\mathbb{Q}(i)$ & $[1,0,4]$ & $u_e = 2i$ \\
    $-19$ & $\mathbb{Z}_1$ & $\mathbb{Q}(\sqrt{-19})$ & $[1,-1,5]$ & $u_e = \frac{1+i\sqrt{19}}{2}$ \\
    $-20$ & $\mathbb{Z}_2$ & $\mathbb{Q}(\sqrt{-5})$ & $[1,0,5]$ & $u_e = i\sqrt{5}$ \\
    & & & $[2,-2,3]$ & $u_g = \frac{1+i\sqrt{5}}{2}$ \\
    $-23$ & $\mathbb{Z}_3$ & $\mathbb{Q}(\sqrt{-23})$ & $[1,-1,6]$ & $u_e = \frac{1+i\sqrt{23}}{2}$ \\
    & & & $[2,-1,3]$ & $u_g = \frac{1+i\sqrt{23}}{4}$ \\
    & & & $[2,1,3]$ & $u_{g^{-1}} = \frac{-1+i\sqrt{23}}{4}$ \\ \hline
    \end{tabular}
\end{table}

\subsubsection{Determinant cutoff}

\begin{figure}
    \centering
    \begin{minipage}{0.48\linewidth}
        \centering
        \includegraphics[width=\linewidth]{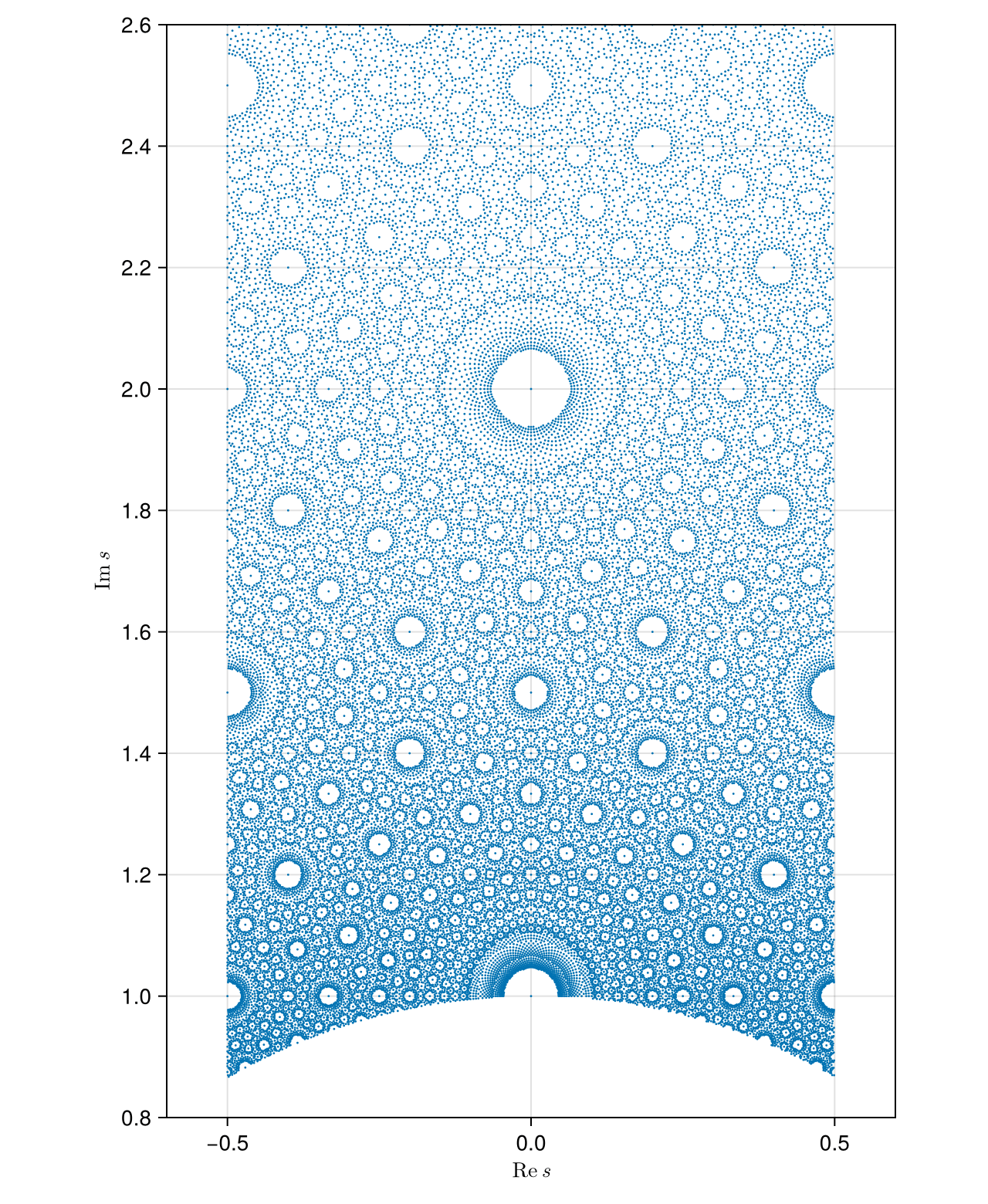}\\
        (a) $u = i$.
    \end{minipage}
    \hfill
    \begin{minipage}{0.48\linewidth}
        \centering
        \includegraphics[width=\linewidth]{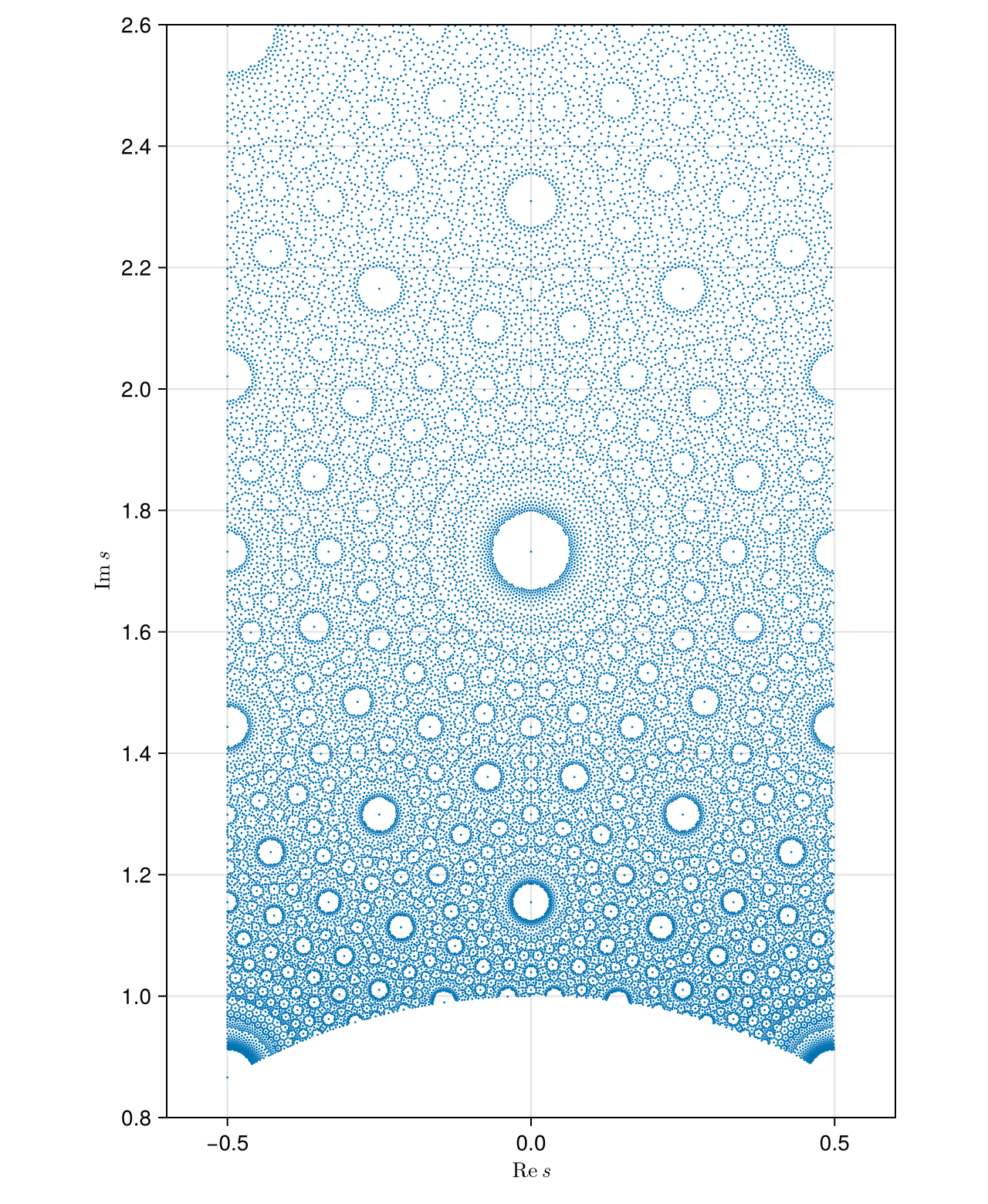}\\
        (b) $u = \omega$.
    \end{minipage}
    \caption{Points $s = \alpha u$ with $1 \leq \det \alpha \leq 500$ mapped to the fundamental domain for (a) $u = i$ and (b) $u = \omega$.}
    \label{fig:starscape_hecke_fund}
\end{figure}

Instead of the entries of the matrix, we now cut off by its determinant:
\begin{align}
    1 \leq \det \alpha \leq N .
\end{align}
Up to $SL(2,\mathbb{Z})$, the matrices with $\det \alpha = n$ are represented by
\begin{align}
    \alpha = \pmqty{a & b \\ 0 & d} , \qquad ad = n , \qquad 0 \leq b < d .
\end{align}
Hence, after mapping to the fundamental domain, there are at most $\sigma_1(n)$ points $s$ for each $n$, and finitely many in total (Hecke points).
Figure~\ref{fig:starscape_hecke_fund} shows them for $u = i$ and $\omega$.
The color indicates the smallest $n$ at which $s$ appears, and round voids open up around the points with small $n$.

\begin{figure}
    \centering
    \includegraphics[width=0.95\linewidth]{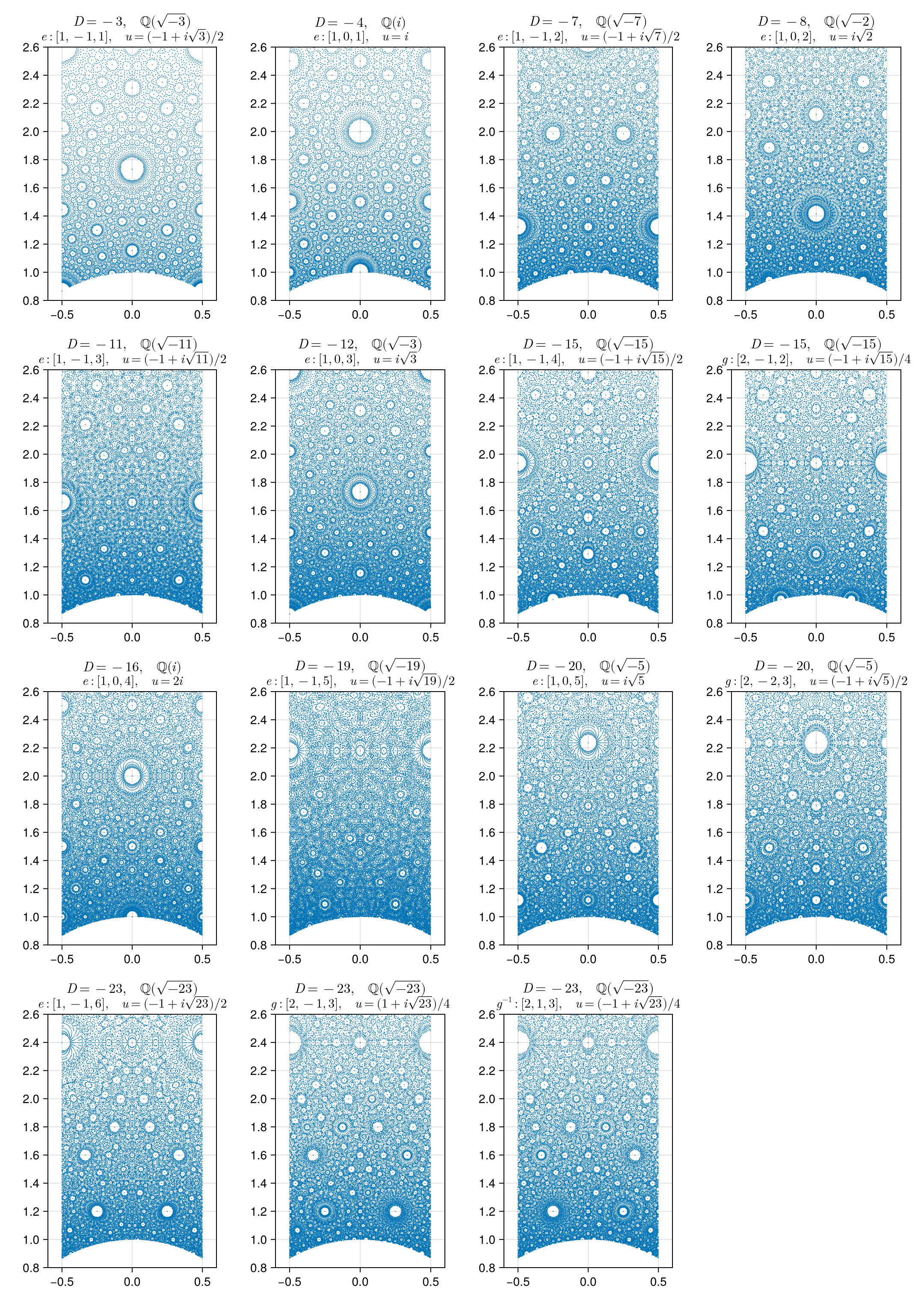}
    \caption{Points $s = \alpha u$ with $1 \leq \det \alpha \leq 300$ mapped to the fundamental domain. The base points $u$ are the same as in Fig.~\ref{fig:starscape_M2Z_orbit_fund_CM}.}
    \label{fig:starscape_hecke_fund_CM}
\end{figure}

Taking as the base point $u$ each element of the class groups in Table~\ref{tab:starscape_class_groups}, we obtain Fig.~\ref{fig:starscape_hecke_fund_CM}.
The other elements of the same $D$ appear at $n = 2$, and large voids open up around them.

\bibliography{references}{}

@article{Furuta:2026dch,
    author = {Furuta, Yukiya and Kobayashi, Tatsuo and Kori, Tomoyasu and Miyamoto, Shuhei and Nishida, Ryusei and Otsuka, Hajime},
    title = {{Note on arithmetic structure of modulus vacua in flux compactifications}},
    eprint = {2608.24054},
    archivePrefix = {arXiv},
    primaryClass = {hep-th},
    reportNumber = {EPHOU-26-10, KYUSHU-HET-370},
    doi = {10.1007/JHEP10(2026)160},
    journal = {JHEP},
    volume = {10},
    pages = {160},
    year = {2026},
}

@article{Gukov:1999ya,
    author = "Gukov, Sergei and Vafa, Cumrun and Witten, Edward",
    title = "{CFT's from Calabi-Yau four folds}",
    eprint = "hep-th/9906070",
    archivePrefix = "arXiv",
    reportNumber = "HUTP-99-A034, IASSNS-HEP-99-52, PUPT-1864",
    doi = "10.1016/S0550-3213(00)00373-4",
    journal = "Nucl. Phys. B",
    volume = "584",
    pages = "69--108",
    year = "2000",
    note = "[Erratum: Nucl.Phys.B 608, 477--478 (2001)]"
}

@article{Denef:2004ze,
    author = "Denef, Frederik and Douglas, Michael R.",
    title = "{Distributions of flux vacua}",
    eprint = "hep-th/0404116",
    archivePrefix = "arXiv",
    doi = "10.1088/1126-6708/2004/05/072",
    journal = "JHEP",
    volume = "05",
    pages = "072",
    year = "2004"
}

@article{Ishiguro:2020tmo,
    author = "Ishiguro, Keiya and Kobayashi, Tatsuo and Otsuka, Hajime",
    title = "{Landscape of Modular Symmetric Flavor Models}",
    eprint = "2011.09154",
    archivePrefix = "arXiv",
    primaryClass = "hep-ph",
    reportNumber = "EPHOU-20-012, KEK-TH-2275, WU-HEP-20-11",
    doi = "10.1007/JHEP03(2021)161",
    journal = "JHEP",
    volume = "03",
    pages = "161",
    year = "2021"
}

@article{Kobayashi:2020uaj,
    author = "Kobayashi, Tatsuo and Otsuka, Hajime",
    title = "{Challenge for spontaneous $CP$ violation in Type IIB orientifolds with fluxes}",
    eprint = "2004.04518",
    archivePrefix = "arXiv",
    primaryClass = "hep-th",
    reportNumber = "EPHOU-20-004, KEK-TH-2206",
    doi = "10.1103/PhysRevD.102.026004",
    journal = "Phys. Rev. D",
    volume = "102",
    number = "2",
    pages = "026004",
    year = "2020"
}

@article{Ishiguro:2020nuf,
    author = "Ishiguro, Keiya and Kobayashi, Tatsuo and Otsuka, Hajime",
    title = "{Spontaneous CP violation and symplectic modular symmetry in Calabi-Yau compactifications}",
    eprint = "2010.10782",
    archivePrefix = "arXiv",
    primaryClass = "hep-th",
    reportNumber = "EPHOU-20-011, KEK-TH-2265, WU-HEP-20-10",
    doi = "10.1016/j.nuclphysb.2021.115598",
    journal = "Nucl. Phys. B",
    volume = "973",
    pages = "115598",
    year = "2021"
}

@inbook{Feruglio:2017spp,
    author = "Feruglio, Ferruccio",
    editor = "Levy, Aharon and Forte, Stefano and Ridolfi, Giovanni",
    title = "{Are neutrino masses modular forms?}",
    booktitle = "{From My Vast Repertoire ...}: {Guido Altarelli's Legacy}",
    eprint = "1706.08749",
    archivePrefix = "arXiv",
    primaryClass = "hep-ph",
    reportNumber = "DFPD-2017-TH-09",
    doi = "10.1142/9789813238053_0012",
    pages = "227--266",
    year = "2019"
}

@article{Kobayashi:2018vbk,
    author = "Kobayashi, Tatsuo and Tanaka, Kentaro and Tatsuishi, Takuya H.",
    title = "{Neutrino mixing from finite modular groups}",
    eprint = "1803.10391",
    archivePrefix = "arXiv",
    primaryClass = "hep-ph",
    reportNumber = "HPHOU-18-002",
    doi = "10.1103/PhysRevD.98.016004",
    journal = "Phys. Rev. D",
    volume = "98",
    number = "1",
    pages = "016004",
    year = "2018"
}

@article{Penedo:2018nmg,
    author = "Penedo, J. T. and Petcov, S. T.",
    title = "{Lepton Masses and Mixing from Modular $S_4$ Symmetry}",
    eprint = "1806.11040",
    archivePrefix = "arXiv",
    primaryClass = "hep-ph",
    reportNumber = "SISSA 25/2018/FISI, IPMU18-0121, SISSA-25-2018-FISI",
    doi = "10.1016/j.nuclphysb.2018.12.016",
    journal = "Nucl. Phys. B",
    volume = "939",
    pages = "292--307",
    year = "2019"
}

@article{Criado:2018thu,
    author = "Criado, Juan Carlos and Feruglio, Ferruccio",
    title = "{Modular Invariance Faces Precision Neutrino Data}",
    eprint = "1807.01125",
    archivePrefix = "arXiv",
    primaryClass = "hep-ph",
    doi = "10.21468/SciPostPhys.5.5.042",
    journal = "SciPost Phys.",
    volume = "5",
    number = "5",
    pages = "042",
    year = "2018"
}

@article{Kobayashi:2018scp,
    author = "Kobayashi, Tatsuo and Omoto, Naoya and Shimizu, Yusuke and Takagi, Kenta and Tanimoto, Morimitsu and Tatsuishi, Takuya H.",
    title = "{Modular A$_{4}$ invariance and neutrino mixing}",
    eprint = "1808.03012",
    archivePrefix = "arXiv",
    primaryClass = "hep-ph",
    reportNumber = "EPHOU-18-009, HUPD1807",
    doi = "10.1007/JHEP11(2018)196",
    journal = "JHEP",
    volume = "11",
    pages = "196",
    year = "2018"
}

@article{Kobayashi:2018wkl,
    author = "Kobayashi, Tatsuo and Shimizu, Yusuke and Takagi, Kenta and Tanimoto, Morimitsu and Tatsuishi, Takuya H. and Uchida, Hikaru",
    title = "{Finite modular subgroups for fermion mass matrices and baryon/lepton number violation}",
    eprint = "1812.11072",
    archivePrefix = "arXiv",
    primaryClass = "hep-ph",
    reportNumber = "EPHOU-18-017, HUPD1810",
    doi = "10.1016/j.physletb.2019.05.034",
    journal = "Phys. Lett. B",
    volume = "794",
    pages = "114--121",
    year = "2019"
}

@article{Novichkov:2018ovf,
    author = "Novichkov, P. P. and Penedo, J. T. and Petcov, S. T. and Titov, A. V.",
    title = "{Modular S$_{4}$ models of lepton masses and mixing}",
    eprint = "1811.04933",
    archivePrefix = "arXiv",
    primaryClass = "hep-ph",
    reportNumber = "SISSA 47/2018/FISI, IPMU18-0187, IPPP/18/98",
    doi = "10.1007/JHEP04(2019)005",
    journal = "JHEP",
    volume = "04",
    pages = "005",
    year = "2019"
}

@article{Novichkov:2018nkm,
    author = "Novichkov, P. P. and Penedo, J. T. and Petcov, S. T. and Titov, A. V.",
    title = "{Modular A$_{5}$ symmetry for flavour model building}",
    eprint = "1812.02158",
    archivePrefix = "arXiv",
    primaryClass = "hep-ph",
    reportNumber = "SISSA 54/2018/FISI, IPMU18-0202, IPPP/18/105",
    doi = "10.1007/JHEP04(2019)174",
    journal = "JHEP",
    volume = "04",
    pages = "174",
    year = "2019"
}

@article{deAnda:2018ecu,
    author = "de Anda, Francisco J. and King, Stephen F. and Perdomo, Elena",
    title = "{$SU(5)$ grand unified theory with $A_4$ modular symmetry}",
    eprint = "1812.05620",
    archivePrefix = "arXiv",
    primaryClass = "hep-ph",
    doi = "10.1103/PhysRevD.101.015028",
    journal = "Phys. Rev. D",
    volume = "101",
    number = "1",
    pages = "015028",
    year = "2020"
}

@article{Okada:2018yrn,
    author = "Okada, Hiroshi and Tanimoto, Morimitsu",
    title = "{CP violation of quarks in $A_4$ modular invariance}",
    eprint = "1812.09677",
    archivePrefix = "arXiv",
    primaryClass = "hep-ph",
    reportNumber = "APCTP Pre2018-20",
    doi = "10.1016/j.physletb.2019.02.028",
    journal = "Phys. Lett. B",
    volume = "791",
    pages = "54--61",
    year = "2019"
}

@article{Novichkov:2018yse,
    author = "Novichkov, P. P. and Petcov, S. T. and Tanimoto, M.",
    title = "{Trimaximal Neutrino Mixing from Modular A4 Invariance with Residual Symmetries}",
    eprint = "1812.11289",
    archivePrefix = "arXiv",
    primaryClass = "hep-ph",
    reportNumber = "SISSA 57/2018/FISI, IPMU18-0209",
    doi = "10.1016/j.physletb.2019.04.043",
    journal = "Phys. Lett. B",
    volume = "793",
    pages = "247--258",
    year = "2019"
}

@article{Kobayashi:2023zzc,
    author = "Kobayashi, Tatsuo and Tanimoto, Morimitsu",
    editor = {Buchalla, Gerhard and L{\"u}st, Dieter and Xing, Zhi-zhong},
    title = "{Modular flavor symmetric models}",
    eprint = "2307.03384",
    archivePrefix = "arXiv",
    primaryClass = "hep-ph",
    doi = "10.1142/S0217751X24410124",
    journal = "Int. J. Mod. Phys. A",
    volume = "39",
    number = "09n10",
    pages = "2441012",
    year = "2024"
}

@article{Ding:2023htn,
    author = "Ding, Gui-Jun and King, Stephen F.",
    title = "{Neutrino mass and mixing with modular symmetry}",
    eprint = "2311.09282",
    archivePrefix = "arXiv",
    primaryClass = "hep-ph",
    doi = "10.1088/1361-6633/ad52a3",
    journal = "Rept. Prog. Phys.",
    volume = "87",
    number = "8",
    pages = "084201",
    year = "2024"
}

@article{DeWolfe:2004ns,
    author = "DeWolfe, Oliver and Giryavets, Alexander and Kachru, Shamit and Taylor, Washington",
    title = "{Enumerating flux vacua with enhanced symmetries}",
    eprint = "hep-th/0411061",
    archivePrefix = "arXiv",
    reportNumber = "SLAC-PUB-10801, MIT-CTP-3545, PUPT-2142, SU-ITP-04-40",
    doi = "10.1088/1126-6708/2005/02/037",
    journal = "JHEP",
    volume = "02",
    pages = "037",
    year = "2005"
}

@article{Grana:2005jc,
    author = "Grana, Mariana",
    title = "{Flux compactifications in string theory: A Comprehensive review}",
    eprint = "hep-th/0509003",
    archivePrefix = "arXiv",
    reportNumber = "LPTENS-05-26, CPHT-RR-049-0805",
    doi = "10.1016/j.physrep.2005.10.008",
    journal = "Phys. Rept.",
    volume = "423",
    pages = "91--158",
    year = "2006"
}

@article{Douglas:2006es,
    author = "Douglas, Michael R. and Kachru, Shamit",
    title = "{Flux compactification}",
    eprint = "hep-th/0610102",
    archivePrefix = "arXiv",
    reportNumber = "SLAC-PUB-12131",
    doi = "10.1103/RevModPhys.79.733",
    journal = "Rev. Mod. Phys.",
    volume = "79",
    pages = "733--796",
    year = "2007"
}

@article{Giddings:2001yu,
    author = "Giddings, Steven B. and Kachru, Shamit and Polchinski, Joseph",
    title = "{Hierarchies from fluxes in string compactifications}",
    eprint = "hep-th/0105097",
    archivePrefix = "arXiv",
    reportNumber = "SLAC-PUB-8807, NSF-ITP-01-37, SU-ITP-01-16",
    doi = "10.1103/PhysRevD.66.106006",
    journal = "Phys. Rev. D",
    volume = "66",
    pages = "106006",
    year = "2002"
}

@article{Ashok:2003gk,
    author = "Ashok, Sujay and Douglas, Michael R.",
    title = "{Counting flux vacua}",
    eprint = "hep-th/0307049",
    archivePrefix = "arXiv",
    reportNumber = "RUNHETC-2003-21",
    doi = "10.1088/1126-6708/2004/01/060",
    journal = "JHEP",
    volume = "01",
    pages = "060",
    year = "2004"
}

@article{Douglas:2003um,
    author = "Douglas, Michael R.",
    title = "{The Statistics of string / M theory vacua}",
    eprint = "hep-th/0303194",
    archivePrefix = "arXiv",
    reportNumber = "RUNHETC-2003-09",
    doi = "10.1088/1126-6708/2003/05/046",
    journal = "JHEP",
    volume = "05",
    pages = "046",
    year = "2003"
}

@article{Kachru:2003aw,
    author = "Kachru, Shamit and Kallosh, Renata and Linde, Andrei D. and Trivedi, Sandip P.",
    title = "{De Sitter vacua in string theory}",
    eprint = "hep-th/0301240",
    archivePrefix = "arXiv",
    reportNumber = "SLAC-PUB-9630, SU-ITP-03-01, TIFR-TH-03-03",
    doi = "10.1103/PhysRevD.68.046005",
    journal = "Phys. Rev. D",
    volume = "68",
    pages = "046005",
    year = "2003"
}

@article{Becker:2002nn,
    author = "Becker, Katrin and Becker, Melanie and Haack, Michael and Louis, Jan",
    title = "{Supersymmetry breaking and alpha-prime corrections to flux induced potentials}",
    eprint = "hep-th/0204254",
    archivePrefix = "arXiv",
    reportNumber = "CALT-68-2379, UMD-PP-02-042, ROM2F-2002-10",
    doi = "10.1088/1126-6708/2002/06/060",
    journal = "JHEP",
    volume = "06",
    pages = "060",
    year = "2002"
}

@article{Balasubramanian:2004uy,
    author = "Balasubramanian, Vijay and Berglund, Per",
    title = "{Stringy corrections to Kahler potentials, SUSY breaking, and the cosmological constant problem}",
    eprint = "hep-th/0408054",
    archivePrefix = "arXiv",
    reportNumber = "UPR-1086-T, UNH-04-06",
    doi = "10.1088/1126-6708/2004/11/085",
    journal = "JHEP",
    volume = "11",
    pages = "085",
    year = "2004"
}

@article{Balasubramanian:2005zx,
    author = "Balasubramanian, Vijay and Berglund, Per and Conlon, Joseph P. and Quevedo, Fernando",
    title = "{Systematics of moduli stabilisation in Calabi-Yau flux compactifications}",
    eprint = "hep-th/0502058",
    archivePrefix = "arXiv",
    reportNumber = "DAMTP-2005-10, UNH-05-01, UPR-1109-T",
    doi = "10.1088/1126-6708/2005/03/007",
    journal = "JHEP",
    volume = "03",
    pages = "007",
    year = "2005"
}

@book{Ibanez:2012zz,
    author = "Ibanez, Luis E. and Uranga, Angel M.",
    title = "{String theory and particle physics: An introduction to string phenomenology}",
    isbn = "978-0-521-51752-2, 978-1-139-22742-1",
    publisher = "Cambridge University Press",
    month = "2",
    year = "2012"
}

@book{Green:1987mn,
    author = "Green, Michael B. and Schwarz, J. H. and Witten, Edward",
    title = "{SUPERSTRING THEORY. VOL. 2: LOOP AMPLITUDES, ANOMALIES AND PHENOMENOLOGY}",
    isbn = "978-0-521-35753-1",
    month = "7",
    year = "1988"
}

@inproceedings{Strominger:1985ku,
    author = "Strominger, Andrew",
    title = "{TOPOLOGY OF SUPERSTRING COMPACTIFICATION}",
    booktitle = "{Workshop on Unified String Theories}",
    reportNumber = "NSF-ITP-85-109",
    month = "8",
    year = "1985"
}

@article{Dine:1992ya,
    author = "Dine, Michael and Leigh, Robert G. and MacIntire, Douglas A.",
    title = "{Of CP and other gauge symmetries in string theory}",
    eprint = "hep-th/9205011",
    archivePrefix = "arXiv",
    reportNumber = "SCIPP-92-16",
    doi = "10.1103/PhysRevLett.69.2030",
    journal = "Phys. Rev. Lett.",
    volume = "69",
    pages = "2030--2032",
    year = "1992"
}

@article{Choi:1992xp,
    author = "Choi, Ki-woon and Kaplan, David B. and Nelson, Ann E.",
    title = "{Is CP a gauge symmetry?}",
    eprint = "hep-ph/9205202",
    archivePrefix = "arXiv",
    reportNumber = "UCSD-PTH-92-11",
    doi = "10.1016/0550-3213(93)90082-Z",
    journal = "Nucl. Phys. B",
    volume = "391",
    pages = "515--530",
    year = "1993"
}

@article{Ferrara:1989qb,
    author = "Ferrara, S. and Lüst, D. and Theisen, S.",
    title = "{Target Space Modular Invariance and Low-Energy Couplings in Orbifold Compactifications}",
    reportNumber = "CERN-TH-5545-89, UCLA-89-TEP-42",
    doi = "10.1016/0370-2693(89)90631-X",
    journal = "Phys. Lett. B",
    volume = "233",
    pages = "147--152",
    year = "1989"
}

@article{Lerche:1989cs,
    author = "Lerche, W. and Lust, D. and Warner, N. P.",
    title = "{Duality Symmetries in $N=2$ Landau-ginzburg Models}",
    reportNumber = "CERN-TH-5504/89, CALT 68-1575",
    doi = "10.1016/0370-2693(89)90686-2",
    journal = "Phys. Lett. B",
    volume = "231",
    pages = "417--424",
    year = "1989"
}

@article{Lauer:1989ax,
    author = "Lauer, J. and Mas, J. and Nilles, Hans Peter",
    title = "{Duality and the Role of Nonperturbative Effects on the World Sheet}",
    reportNumber = "MPI-PAE/PTh-19/89, TUM-TH-102/89",
    doi = "10.1016/0370-2693(89)91190-8",
    journal = "Phys. Lett. B",
    volume = "226",
    pages = "251--256",
    year = "1989"
}

@article{Lauer:1990tm,
    author = "Lauer, J. and Mas, J. and Nilles, Hans Peter",
    title = "{Twisted sector representations of discrete background symmetries for two-dimensional orbifolds}",
    reportNumber = "MPI-PAE-PTH-59-89, TUM-107-89",
    doi = "10.1016/0550-3213(91)90095-F",
    journal = "Nucl. Phys. B",
    volume = "351",
    pages = "353--424",
    year = "1991"
}

@article{Kobayashi:2018rad,
    author = "Kobayashi, Tatsuo and Nagamoto, Satoshi and Takada, Shintaro and Tamba, Shio and Tatsuishi, Takuya H.",
    title = "{Modular symmetry and non-Abelian discrete flavor symmetries in string compactification}",
    eprint = "1804.06644",
    archivePrefix = "arXiv",
    primaryClass = "hep-th",
    reportNumber = "EPHOU-18-003",
    doi = "10.1103/PhysRevD.97.116002",
    journal = "Phys. Rev. D",
    volume = "97",
    number = "11",
    pages = "116002",
    year = "2018"
}

@article{Kobayashi:2018bff,
    author = "Kobayashi, Tatsuo and Tamba, Shio",
    title = "{Modular forms of finite modular subgroups from magnetized D-brane models}",
    eprint = "1811.11384",
    archivePrefix = "arXiv",
    primaryClass = "hep-th",
    reportNumber = "EPHOU-18-014",
    doi = "10.1103/PhysRevD.99.046001",
    journal = "Phys. Rev. D",
    volume = "99",
    number = "4",
    pages = "046001",
    year = "2019"
}

@article{Kikuchi:2021ogn,
    author = "Kikuchi, Shota and Kobayashi, Tatsuo and Uchida, Hikaru",
    title = "{Modular flavor symmetries of three-generation modes on magnetized toroidal orbifolds}",
    eprint = "2101.00826",
    archivePrefix = "arXiv",
    primaryClass = "hep-th",
    reportNumber = "EPHOU-21-001",
    doi = "10.1103/PhysRevD.104.065008",
    journal = "Phys. Rev. D",
    volume = "104",
    number = "6",
    pages = "065008",
    year = "2021"
}

@article{Ohki:2020bpo,
    author = "Ohki, Hiroshi and Uemura, Shohei and Watanabe, Risa",
    title = "{Modular flavor symmetry on a magnetized torus}",
    eprint = "2003.04174",
    archivePrefix = "arXiv",
    primaryClass = "hep-th",
    doi = "10.1103/PhysRevD.102.085008",
    journal = "Phys. Rev. D",
    volume = "102",
    number = "8",
    pages = "085008",
    year = "2020"
}

@article{Kikuchi:2020frp,
    author = "Kikuchi, Shota and Kobayashi, Tatsuo and Takada, Shintaro and Tatsuishi, Takuya H. and Uchida, Hikaru",
    title = "{Revisiting modular symmetry in magnetized torus and orbifold compactifications}",
    eprint = "2005.12642",
    archivePrefix = "arXiv",
    primaryClass = "hep-th",
    reportNumber = "EPHOU-20-005",
    doi = "10.1103/PhysRevD.102.105010",
    journal = "Phys. Rev. D",
    volume = "102",
    number = "10",
    pages = "105010",
    year = "2020"
}

@article{Kikuchi:2020nxn,
    author = "Kikuchi, Shota and Kobayashi, Tatsuo and Otsuka, Hajime and Takada, Shintaro and Uchida, Hikaru",
    title = "{Modular symmetry by orbifolding magnetized $T^2\times T^2$: realization of double cover of $\Gamma_N$}",
    eprint = "2007.06188",
    archivePrefix = "arXiv",
    primaryClass = "hep-th",
    reportNumber = "EPHOU-20-008, KEK-TH-2239",
    doi = "10.1007/JHEP11(2020)101",
    journal = "JHEP",
    volume = "11",
    pages = "101",
    year = "2020"
}

@article{Almumin:2021fbk,
    author = "Almumin, Yahya and Chen, Mu-Chun and Knapp-P\'erez, V\'\i{}ctor and Ramos-S\'anchez, Sa\'ul and Ratz, Michael and Shukla, Shreya",
    title = "{Metaplectic Flavor Symmetries from Magnetized Tori}",
    eprint = "2102.11286",
    archivePrefix = "arXiv",
    primaryClass = "hep-th",
    reportNumber = "UCI-TR-2021-08",
    doi = "10.1007/JHEP05(2021)078",
    journal = "JHEP",
    volume = "05",
    pages = "078",
    year = "2021"
}

@article{Abe:2006xi,
    author = "Abe, Hiroyuki and Higaki, Tetsutaro and Kobayashi, Tatsuo",
    title = "{Remark on integrating out heavy moduli in flux compactification}",
    eprint = "hep-th/0606095",
    archivePrefix = "arXiv",
    reportNumber = "YITP-06-26, TU-771, KUNS-2028",
    doi = "10.1103/PhysRevD.74.045012",
    journal = "Phys. Rev. D",
    volume = "74",
    pages = "045012",
    year = "2006"
}

@inproceedings{McAllister:2025qwq,
    author = "McAllister, Liam and Schachner, Andreas",
    title = "{TASI Lectures on de Sitter Vacua}",
    eprint = "2512.17095",
    archivePrefix = "arXiv",
    primaryClass = "hep-th",
    month = "12",
    year = "2025"
}

@article{McAllister:2024lnt,
    author = "McAllister, Liam and Moritz, Jakob and Nally, Richard and Schachner, Andreas",
    title = "{Candidate de Sitter vacua}",
    eprint = "2406.13751",
    archivePrefix = "arXiv",
    primaryClass = "hep-th",
    reportNumber = "CERN-TH-2024-090",
    doi = "10.1103/PhysRevD.111.086015",
    journal = "Phys. Rev. D",
    volume = "111",
    number = "8",
    pages = "086015",
    year = "2025"
}

@article{Cole:2019enn,
    author = "Cole, Alex and Schachner, Andreas and Shiu, Gary",
    title = "{Searching the Landscape of Flux Vacua with Genetic Algorithms}",
    eprint = "1907.10072",
    archivePrefix = "arXiv",
    primaryClass = "hep-th",
    reportNumber = "MAD-TH-19-05",
    doi = "10.1007/JHEP11(2019)045",
    journal = "JHEP",
    volume = "11",
    pages = "045",
    year = "2019"
}

@inproceedings{Cole:2021nnt,
    author = "Cole, Alex and Krippendorf, Sven and Schachner, Andreas and Shiu, Gary",
    title = "{Probing the Structure of String Theory Vacua with Genetic Algorithms and Reinforcement Learning}",
    booktitle = "{35th Conference on Neural Information Processing Systems}",
    eprint = "2111.11466",
    archivePrefix = "arXiv",
    primaryClass = "hep-th",
    month = "11",
    year = "2021"
}

@article{Dubey:2023dvu,
    author = "Dubey, Abhishek and Krippendorf, Sven and Schachner, Andreas",
    title = "{JAXVacua {\textemdash} a framework for sampling string vacua}",
    eprint = "2306.06160",
    archivePrefix = "arXiv",
    primaryClass = "hep-th",
    doi = "10.1007/JHEP12(2023)146",
    journal = "JHEP",
    volume = "12",
    pages = "146",
    year = "2023"
}

@article{Ebelt:2023clh,
    author = "Ebelt, Julian and Krippendorf, Sven and Schachner, Andreas",
    title = "{W0{\_}sample = np.random.normal(0,1)?}",
    eprint = "2307.15749",
    archivePrefix = "arXiv",
    primaryClass = "hep-th",
    doi = "10.1016/j.physletb.2024.138786",
    journal = "Phys. Lett. B",
    volume = "855",
    pages = "138786",
    year = "2024"
}

@article{Chauhan:2025rdj,
    author = "Chauhan, Aman and Cicoli, Michele and Krippendorf, Sven and Maharana, Anshuman and Piantadosi, Pellegrino and Schachner, Andreas",
    title = "{Deep observations of the Type IIB flux landscape}",
    eprint = "2501.03984",
    archivePrefix = "arXiv",
    primaryClass = "hep-th",
    doi = "10.1007/JHEP07(2025)271",
    journal = "JHEP",
    volume = "07",
    pages = "271",
    year = "2025"
}

@article{Grana:2000jj,
    author = "Grana, Mariana and Polchinski, Joseph",
    title = "{Supersymmetric three form flux perturbations on AdS(5)}",
    eprint = "hep-th/0009211",
    archivePrefix = "arXiv",
    reportNumber = "NSF-ITP-00-111",
    doi = "10.1103/PhysRevD.63.026001",
    journal = "Phys. Rev. D",
    volume = "63",
    pages = "026001",
    year = "2001"
}

@article{Dasgupta:1999ss,
    author = "Dasgupta, Keshav and Rajesh, Govindan and Sethi, Savdeep",
    title = "{M theory, orientifolds and G - flux}",
    eprint = "hep-th/9908088",
    archivePrefix = "arXiv",
    reportNumber = "IASSNS-HEP-99-75, NSF-ITP-99-095",
    doi = "10.1088/1126-6708/1999/08/023",
    journal = "JHEP",
    volume = "08",
    pages = "023",
    year = "1999"
}

@article{Becker:1996gj,
    author = "Becker, Katrin and Becker, Melanie",
    title = "{M theory on eight manifolds}",
    eprint = "hep-th/9605053",
    archivePrefix = "arXiv",
    reportNumber = "NSF-ITP-96-19",
    doi = "10.1016/0550-3213(96)00367-7",
    journal = "Nucl. Phys. B",
    volume = "477",
    pages = "155--167",
    year = "1996"
}

@unpublished{CICY,
    author = {\url{https://www-thphys.physics.ox.ac.uk/projects/CalabiYau/cicylist/cicylist.txt}},
    title = "",
    note = ""
}

@article{Harriss:2022starscapes,
    author = {Harriss, Edmund and Stange, Katherine E. and Trettel, Steve},
    title = {Algebraic Number Starscapes},
    journal = {Experimental Mathematics},
    volume = {31},
    number = {4},
    pages = {1098--1149},
    year = {2022},
    doi = {10.1080/10586458.2022.2102094},
    eprint = {2008.07655},
    archivePrefix = {arXiv},
    primaryClass = {math.NT},
}

@article{Kobayashi:2020oji,
    author = "Kobayashi, Tatsuo and Otsuka, Hajime",
    title = "{Common origin of the strong CP and CKM phases in string compactifications}",
    eprint = "2002.06931",
    archivePrefix = "arXiv",
    primaryClass = "hep-ph",
    reportNumber = "EPHOU-20-0002, KEK-TH-2191",
    doi = "10.1016/j.physletb.2020.135554",
    journal = "Phys. Lett. B",
    volume = "807",
    pages = "135554",
    year = "2020"
}

@article{Dixon:1990pc,
    author = "Dixon, Lance J. and Kaplunovsky, Vadim and Louis, Jan",
    title = "{Moduli dependence of string loop corrections to gauge coupling constants}",
    reportNumber = "SLAC-PUB-5138, UTTG-36-89",
    doi = "10.1016/0550-3213(91)90490-O",
    journal = "Nucl. Phys. B",
    volume = "355",
    pages = "649--688",
    year = "1991"
}

@article{Tanimoto:2024nwm,
    author = "Tanimoto, Morimitsu and Yanagida, Tsutomu T.",
    title = "{Prediction of the CP Phase $\delta_{CP}$ in the Neutrino Oscillation and an Axion-less Solution to the Strong CP Problem}",
    eprint = "2410.01224",
    archivePrefix = "arXiv",
    primaryClass = "hep-ph",
    doi = "10.1093/ptep/ptae177",
    journal = "PTEP",
    volume = "2025",
    number = "3",
    pages = "033B01",
    year = "2025"
}

@article{Tanimoto:2025fnj,
    author = "Tanimoto, Morimitsu and Yanagida, Tsutomu T.",
    title = "{Axionless Solution to the Strong CP Problem{\textemdash}Two-Zeros Textures of the Quark and Lepton Mass Matrices and Neutrino CP Violation}",
    eprint = "2504.06599",
    archivePrefix = "arXiv",
    primaryClass = "hep-ph",
    doi = "10.1093/ptep/ptaf131",
    journal = "PTEP",
    volume = "2025",
    number = "10",
    pages = "103B04",
    year = "2025"
}

@article{Liang:2025dkm,
    author = "Liang, Qiuyue and Yanagida, Tsutomu T.",
    title = "{Non-invertible symmetry as an axion-less solution to the strong CP problem}",
    eprint = "2505.05142",
    archivePrefix = "arXiv",
    primaryClass = "hep-ph",
    doi = "10.1016/j.physletb.2025.139706",
    journal = "Phys. Lett. B",
    volume = "868",
    pages = "139706",
    year = "2025"
}

@article{Kobayashi:2025thd,
    author = "Kobayashi, Tatsuo and Otsuka, Hajime and Yanagida, Tsutomu T.",
    title = "{Noninvertible symmetry as a solution to the strong CP problem in a GUT-inspired standard model}",
    eprint = "2508.12287",
    archivePrefix = "arXiv",
    primaryClass = "hep-ph",
    reportNumber = "EPHOU-25-014, KYUSHU-HET-334",
    doi = "10.1103/vbd5-5cp3",
    journal = "Phys. Rev. D",
    volume = "113",
    number = "5",
    pages = "055016",
    year = "2026"
}

@article{Kobayashi:2025rpx,
    author = "Kobayashi, Tatsuo and Otsuka, Hajime and Tanimoto, Morimitsu and Yanagida, Tsutomu T.",
    title = "{GUT-motivated noninvertible symmetry as a solution to the strong CP problem and the neutrino CP-violating phase}",
    eprint = "2510.01680",
    archivePrefix = "arXiv",
    primaryClass = "hep-ph",
    reportNumber = "EPHOU-25-018, KYUSHU-HET-340",
    doi = "10.1103/f7bw-qlgs",
    journal = "Phys. Rev. D",
    volume = "113",
    number = "9",
    pages = "095034",
    year = "2026"
}

@book{Shimura1971,
    author    = {Shimura, Goro},
    title     = {Introduction to the Arithmetic Theory of Automorphic Functions},
    series    = {Publications of the Mathematical Society of Japan},
    volume    = {11},
    publisher = {Iwanami Shoten and Princeton University Press},
    address   = {Tokyo and Princeton, NJ},
    year      = {1971}
}
\bibliographystyle{JHEP}
\end{document}